\documentclass[11pt]{article}
\usepackage[T1]{fontenc}
\usepackage{lmodern,microtype,amsmath,amssymb,amsthm,mathtools}
\usepackage[a4paper,hmargin=0.9in,vmargin=0.88in]{geometry}
\usepackage{xcolor,tikz}
\definecolor{ink}{HTML}{144C59}
\usepackage[colorlinks=true,allcolors=blue]{hyperref}
\hypersetup{bookmarksopen=true,bookmarksopenlevel=1,bookmarksnumbered=true,
pdfauthor={Andreas Galanis, Daniel \v{S}tefankovi\v{c}, Xusheng Zhang},
pdftitle={Simulated annealing and non-reconstruction for general spin systems on random regular graphs}}
\usepackage{enumitem}
\setlist{itemsep=3pt,topsep=5pt}
\setlist[enumerate,1]{leftmargin=*,label=\textup{(\roman*)},ref=\textup{(\roman*)}}
\newcommand{\E}{\mathbb{E}}
\newcommand{\Prb}{\mathbb{P}}
\newcommand{\one}{\mathbf1}
\newcommand{\emm}{\mathrm e}
\newcommand{\rec}{\mathrm{rec}}
\newcommand{\pl}{\mathrm{pl}}
\newcommand{\refmu}{\pi}
\newcommand{\cavmarg}{\phi}
\newcommand{\spinmarg}{\alpha}
\newcommand{\matM}{\mathcal M}
\newcommand{\matP}{\mathcal P}
\newcommand{\matJ}{\mathcal J}
\newcommand{\matK}{\mathcal K}
\newcommand{\matQ}{\mathcal Q}
\newcommand{\matT}{\mathcal T}
\newcommand{\current}{\mathsf J}
\newcommand{\flowcoef}[2]{J_{#1}(#2)}
\newcommand{\outgoing}{\mathsf{Out}}
\newcommand{\incoming}{\mathsf{In}}
\newcommand{\flow}{\operatorname{Flow}}
\newcommand{\conditionlabel}[1]{\textnormal{\small\bfseries #1}}
\newcommand{\conditionref}[2]{{\hypersetup{linkcolor=blue!25!black}\hyperref[#1]{\conditionlabel{#2}}}}
\newcommand{\REC}{\conditionref{cond:rec}{REC}}
\newcommand{\MAX}{\conditionref{cond:max}{MAX}}
\newcommand{\SUP}{\conditionref{cond:sup}{SUP}}
\newcommand{\alg}{\hyperref[alg:sampler]{\mathcal A}}
\newcommand{\TV}{\mathrm{TV}}
\newcommand{\Var}{\operatorname{Var}}
\newcommand{\Cov}{\operatorname{Cov}}
\newcommand{\rv}[1]{\boldsymbol{#1}}
\newcommand{\rG}{\rv{G}}
\newcommand{\rPair}{\widehat{\rG}}
\newcommand{\rsigma}{\rv{\sigma}}
\newcommand{\rtau}{\rv{\tau}}
\newcommand{\rY}{\rv{Y}}
\newcommand{\rW}{\rv{W}}
\newcommand{\rU}{\rv{U}}
\newcommand{\rS}{\rv{S}}
\newcommand{\cG}{\mathcal G}
\newcommand{\exc}{\mathtt{exc}}
\newcommand{\HH}{\mathcal H}
\newcommand{\eig}{\psi}
\newcommand{\calE}{\mathcal E}

\newcommand{\graphset}{\cG_n^{\mathrm{good}}}

\newcommand{\TT}{\mathbb T}
\newcommand{\Id}{\mathrm{Id}}
\newcommand{\tr}{\operatorname{tr}}
\newcommand{\missingarg}{\circ}
\newcommand{\ip}[2]{\langle #1,#2\rangle_{\spinmarg}}
\newcommand{\norm}[1]{\lVert #1\rVert}
\newcommand{\bad}{\mathsf{Bad}}

\newcommand{\pairs}{\mathcal X}
\newcommand{\pairK}{\mathcal L}
\newcommand{\pairP}{\mathcal T}
\newcommand{\pairmarg}{\omega}
\newcommand{\pairmu}{\nu_t}
\newcommand{\pairavg}[1]{\pairmu^{#1,\missingarg}}
\newcommand{\rootfactor}{\Delta}
\newcommand{\chord}{\mathcal C}
\newcommand{\delset}{\mathcal D}
\newcommand{\badexit}{\mathcal B}
\newcommand{\broadcast}{\mathsf B}
\newcommand{\Ev}{\mathrm{ev}}
\newcommand{\Od}{\mathrm{od}}
\newcommand{\oddproj}{\Pi_{\Od}}
\newcommand{\swap}{\mathsf S}
\newcommand{\treeset}{\mathcal F_h(G)}
\newcommand{\sroot}{\rv S}

\newtheorem{theorem}{Theorem}[section]
\newtheorem{proposition}[theorem]{Proposition}
\newtheorem{lemma}[theorem]{Lemma}
\newtheorem{corollary}[theorem]{Corollary}
\theoremstyle{definition}
\newtheorem{definition}[theorem]{Definition}
\newtheorem*{definitionstar}{Definition}
\newtheorem*{algorithm}{Algorithm}

\theoremstyle{plain}
\newtheorem*{restateenv}{\restatedname}
\newcommand{\proofanchor}[1]{\leavevmode\phantomsection\label{proof:#1}}
\newcommand{\proofloc}[3]{\hyperref[proof:#1]{#2~\ref*{#3}}}
\newcommand{\again}[3]{\begingroup\def\restatedname{#1~\ref{#2}}\begin{restateenv}\proofanchor{#2}#3\end{restateenv}\endgroup}
\numberwithin{equation}{section}

\newcommand{\normalStatement}{%
Assume \REC, \MAX\ and \SUP. Set $L=\log n$ and $t_N=1-n^{-2}$.
Whp over $\rG\sim\cG_{n,d}$,
\[
 \inf_{0\le t\le1}Z_{\rG}(t)\ge \frac1{\log L},\qquad
 Z_{\rG}(t_N)\le\frac{\log L}{\emm^2} .
\]%
}

\title{Simulated annealing and non-reconstruction\\for general spin systems on random regular graphs}
\author{Andreas Galanis\thanks{Department of Computer Science, University of Oxford.
  Email: \texttt{andreas.galanis@cs.ox.ac.uk}.}
  \and Daniel \v{S}tefankovi\v{c}\thanks{Department of Computer Science, University of Rochester.
  Email: \texttt{stefanko@cs.rochester.edu}.}
  \and Xusheng Zhang\thanks{Department of Computer Science, Durham University.
  Email: \texttt{xusheng.zhang@durham.ac.uk}.}}
\date{21 December 2026}
\begin{document}
\maketitle
\vspace{-9mm}
\begin{NoHyper}
\let\thefootnote\relax\footnotetext{For the purpose of Open Access, the authors have applied a CC BY copyright licence to any Author Accepted Manuscript version arising from this submission. All data is provided in full in the results section of this paper.}
\end{NoHyper}
\begin{abstract}
We develop a new sampling framework for general spin systems in
the non-reconstruction regime. Our main new applications are efficient
samplers for the antiferromagnetic Ising and Potts models on random
$d$-regular graphs at all inverse temperatures in the non-reconstruction regime of the $d$-regular tree (excluding criticality).
For independent sets and proper colourings, we recover the ranges
attained by the best known search algorithms, up to lower-order terms. More generally, the algorithm applies to any spin model that exhibits non-reconstruction on the $d$-regular tree with some mild first-moment and support conditions.

The algorithm is a surprisingly simple simulated annealing algorithm, achieving total variation error $n^{-\omega(1)}$ in time $n^{2}(\log n)^{O(1)}$. We interpolate between a product distribution and the target Gibbs distribution, where at each step we perform a single local update of a randomly chosen vertex; the local update consists of resampling the spins in a small ball around a
uniformly random vertex, conditional on the remaining spins.

The key ingredient for the analysis is a variant of the weak Poincar\'e inequality
tailored to annealing. We bound the covariance of any observable with the energy
in terms of its local gradients. For each ball, the gradient is the
observable minus its conditional mean given the spins outside the
ball. Intuitively, a bottleneck can be harmless for
annealing if the equilibrium mass on either side changes sufficiently
slowly along the interpolation. This lets us analyse the sampler
without proving rapid mixing.

To prove the inequality, we decompose the energy difference between
two independent samples into terms indexed by rooted trees. To estimate
each term, we average over the spins surrounding the tree. By non-reconstruction,
distant spins on the regular tree typically reveal little about the
root spin.
Beyond the uniqueness threshold, the number of terms can grow faster
than their magnitudes decay. We exploit cancellations between terms
of opposite signs and use the spectrum of the random graph to bound
their sum.
\end{abstract}

\section{Introduction}\label{sec:introduction}

We consider the problem of sampling from Gibbs distributions. Our
running examples are the Ising and Potts antiferromagnets. Given a
graph $G=(V,E)$, an integer $q\ge2$ and an inverse temperature
$\beta\ge0$, the Gibbs distribution on assignments $\sigma:V\to[q]$ is
given by $\mu_G(\sigma)=\emm^{-\beta H(\sigma)}/Z_G$, where $H(\sigma)$ counts the monochromatic edges under $\sigma$ and
the normalising factor $Z_G=\sum_{\tau:V\to[q]}\emm^{-\beta H(\tau)}$ is the partition function. The case $q=2$ gives the Ising model.
At $\beta=0$ the spins are independent and uniform, while in the
limit $\beta\to\infty$ we obtain the uniform distribution on proper
$q$-colourings whenever these exist. How far can we increase $\beta$
and still sample efficiently?

The complexity of sampling is intimately connected to the decay of
correlations in the Gibbs distribution. For the Ising antiferromagnet
on graphs of maximum degree $d\ge3$, the transition from efficient
sampling to computational hardness coincides with the \emph{uniqueness}
threshold on the infinite $d$-regular tree.
To see what uniqueness means, root this tree at $\varrho$ and fix
the spins at distance $h$ from $\varrho$. How much can we bias the
spin at the root by our choice of these spins? For Ising, even the
\emph{worst} choice gives a bias that vanishes as $h\to\infty$
precisely for $\beta\le\beta_c(d)$, where~\cite{SST,GSV}
$\beta_c(d)=\log\frac{d}{d-2}$; note that $\beta_c(d)\sim\frac{2}{d}$ for $d$ large.

The algorithmic consequences of uniqueness and non-uniqueness have
been studied extensively on graphs of bounded degree. For the Ising
antiferromagnet, work on spectral independence and entropy
factorisation~\cite{ALO,CLVcon,CLVent,CFYZ} has led to optimal
$O(n\log n)$ mixing bounds for Glauber dynamics below $\beta_c(d)$.
Even at the threshold the mixing time is polynomial~\cite{CCYZ,CJMYZ}.
Below $\beta_c(d)$, both correlation decay~\cite{SST} and
zero-freeness of the partition function~\cite{Barvinok,PR,LSS,ShaoSun}
give deterministic approximation algorithms for $Z_G$.
Above $\beta_c(d)$, approximate counting and sampling are
NP-hard~\cite{SlySun,GSV}. For the Potts antiferromagnet and proper
colourings, see also~\cite{BCF,SS} for recent progress on sampling
near uniqueness and~\cite{GSVpotts,GGHSV} for hardness results
in the non-uniqueness regime.

For random $d$-regular graphs the picture is more subtle. A typical
vertex has a tree neighbourhood, yet for large $d$ efficient
sampling is possible well beyond the tree uniqueness threshold.
For example, the spectral algorithm of Koehler, Lee and
Risteski~\cite{KLR} gives a polynomial-time sampler for
$\beta<1/(2\sqrt{d-1})$ (see also~\cite{AKV,MS}). In fact, for
Ising it is conjectured that one can sample efficiently as long
as the influence of a \emph{typical} boundary on the root
vanishes~\cite{BHLLR}.

To make this precise, let $\TT_h$ be the ball of radius $h$ around
$\varrho$. Sample $\rsigma$ from the Ising Gibbs distribution
$\mu_{\TT_h}$ with free boundary conditions and reveal just the
spins at distance $h$. Does the
resulting bias at the root tend to zero in probability as
$h\to\infty$? This weaker form of
correlation decay is known as \emph{non-reconstruction}~\cite{EKPS,MosSurvey}.
For Ising, the reconstruction threshold is~\cite{EKPS,Martin}
\[
 \beta_{\rec}(d)=\log\frac{\sqrt{d-1}+1}{\sqrt{d-1}-1}
                \sim\frac{2}{\sqrt d}.
\]
Thus the two thresholds differ by a factor of order $\sqrt d$.
Throughout the gap, a suitable choice of distant spins can bias the
root even though a typical boundary reveals vanishingly little about
it. The bound of~\cite{KLR} reaches asymptotically one quarter of
the reconstruction threshold, which also marks the onset of replica
symmetry breaking on the random graph~\cite{CLMS}.

Efficient sampling throughout non-reconstruction has proved elusive.
For the Ising antiferromagnet, recent algorithms for approximating
the partition function reach the reconstruction
threshold~\cite{BHLLR,CWZ}. The usual reduction from sampling to
counting~\cite{JVV} requires approximating the partition function
with some spins fixed, which these results do not cover. For the Potts antiferromagnet, Blanca et al.~\cite[Theorem~8]{BGGSVY} gave a
sampler in the interior of the tree uniqueness regime. Recent results
on Glauber dynamics extend beyond uniqueness~\cite{CW,Schiller} but
leave a gap to reconstruction. A further difficulty is that the
reconstruction threshold is known explicitly only in certain
cases~\cite{MSS,Three,SlyPotts}.

There has been more progress for two problems of particular
combinatorial interest. Galanis and Zhang~\cite{GZer} gave a sampler
for proper colourings of $G(n,d/n)$ that inserts edges one at a time,
updating the colouring locally. They subsequently extended this approach
to random $d$-regular graphs~\cite{GZreg}. For sufficiently large $d$,
their algorithm samples independent sets throughout non-reconstruction
and also applies to proper colourings. For both problems the ranges
match those attained by the best known search algorithms up to
lower-order terms. The analysis of edge insertion for general spin
systems requires an additional decay condition, leaving open the
question for the Ising and Potts antiferromagnets.

\paragraph{Our results.}
We give a single sampling algorithm for the Ising and Potts
antiferromagnets on random $d$-regular graphs at all inverse
temperatures strictly below the reconstruction threshold on the
$d$-regular tree (Theorems~\ref{th:ising} and~\ref{th:potts}).
For every fixed $d\ge3$, the algorithm achieves total variation error
$n^{-\omega(1)}$ in time $n^2(\log n)^{O(1)}$ with high probability
over the graph. The same algorithm recovers the range for proper
colourings and extends the independent-set result of Galanis and
Zhang~\cite{GZreg} to every $d\ge3$ (Corollary~\ref{cor:colourings}
and Theorem~\ref{th:hc}). For sufficiently large $d$, their
edge-insertion algorithm is faster for independent sets.

We keep the graph fixed and introduce the interactions gradually
by simulated annealing. Huang, Mohanty, Rajaraman and
Wu~\cite{HMRW} showed how to use weak Poincar\'e inequalities to
analyse simulated annealing for spherical spin glasses. Galanis and
\v Stefankovi\v c~\cite{GS} gave a combinatorial approach to proving
such inequalities by studying disagreements between two independent
samples from the same phase.

A weak Poincar\'e inequality controls the variance of an observable
in terms of how much local updates change it. For annealing, it
suffices to control how fast its expectation changes as we vary the
interaction. This rate of change is, up to sign, the covariance
of the observable with the energy. We bound this covariance directly
in terms of the local updates. Section~\ref{sec:overview} explains
this refinement and the role of non-reconstruction in the proof.

Our approach applies to general spin systems. For Ising and Potts,
symmetry suggests starting with independent uniform spins. For
independent sets, what should the initial occupation probability be?
In each case we use the marginal at the root of the $d$-regular tree.
We next explain how to choose the distribution on the tree and state
our general result.

\subsection{General spin systems}\label{sec:general}

We follow the notation of Galanis and Zhang~\cite[Section~1.1]{GZreg}.
Fix integers $d\ge3$ and $q\ge2$. On a graph $G=(V,E)$ a
configuration $\sigma\in[q]^V$ assigns a spin $\sigma_v$ to each
vertex $v$. The interaction is specified by a symmetric non-negative
$q\times q$ matrix $\matM$. An edge whose endpoints have spins
$i,j$ contributes a factor $\matM_{ij}$, so the Gibbs distribution is
\begin{equation}\label{eq:general-gibbs}
 \mu_G(\sigma)=\frac{w_G(\sigma)}{Z_G}
 \quad\mbox{with}\quad w_G(\sigma)=\prod_{uv\in E}\matM_{\sigma_u,\sigma_v},
\end{equation}
where $Z_G=\sum_{\sigma\in[q]^V}w_G(\sigma)$ is the partition function.
We use $\mu_G$ when $Z_G>0$ and write $\Omega(G)$ for its support.
An entry $\matM_{ij}=0$ forbids spins $i,j$ on adjacent vertices.
On a $d$-regular graph, a common vector of vertex weights can be
included by multiplying each edge factor by the $d$th root of the
weight at each endpoint.

We use bold symbols for random variables and write $\rG\sim\cG_{n,d}$
for a uniformly random simple $d$-regular graph on $[n]$. We say that
an event holds with high probability (whp) if its probability tends to
one as $n\to\infty$ with $dn$ even.

To choose the initial spin distribution, we use the function $\Phi$
governing the first moment of $Z_{\rG}$. Set $D=d-1$ and $p=d/(d-1)$.
Under our hypotheses, we have~\cite[Section~5.1]{GSVYnorm}
\begin{equation}\label{eq:freeenergy}
 \frac1n\log\E_{\rG\sim\cG_{n,d}}[Z_{\rG}]
 \ \longrightarrow\
 \max_{x\in\mathbb R_{\ge0}^q;\ \|x\|_1=1}\Phi(x) \mbox{ where }
 \Phi(x):=\frac d2\log\frac{x^{\mathsf T}\matM x}{\|x\|_p^2},
\end{equation}
with $\|x\|_p=(\sum_i|x_i|^p)^{1/p}$ and $\log0=-\infty$.
Logarithms are natural unless a base is indicated.
Fix a positive critical point $\cavmarg$ of $\Phi$ on the probability
simplex. Since $\Phi$ is invariant under scaling, the Lagrange
multiplier for $\sum_i x_i=1$ vanishes. Differentiating gives
$(\matM\cavmarg)_i/(\cavmarg^{\mathsf T}\matM\cavmarg)
=\cavmarg(i)^{p-1}/\|\cavmarg\|_p^p$, or equivalently
\begin{equation}\label{eq:cavity-fixed-point}
 \cavmarg(i)\propto\bigg(\sum_j\matM_{ij}\cavmarg(j)\bigg)^{d-1}.
\end{equation}

\paragraph{From the leaves to the root.}
Let $\TT$ be the infinite $d$-regular tree rooted at $\varrho$.
For $h\ge1$, let $\TT_h$ be the ball of radius $h$ about $\varrho$
and $\partial\TT_h$ its set of leaves. On $\TT_h$ multiply the
weight in~\eqref{eq:general-gibbs} by $\cavmarg(j)$ for each leaf
of spin $j$. Why choose these weights?

Suppose $h\ge2$ and fix spin $i$ at a vertex $u$ at level $h-1$.
Summing over the spin of a child of $u$ gives
$\sum_j\matM_{ij}\cavmarg(j)$. By~\eqref{eq:cavity-fixed-point}
the $d-1$ children together contribute a factor proportional to
$\cavmarg(i)$. Hence the marginal on $\TT_{h-1}$ is again given
by~\eqref{eq:general-gibbs} with leaf weights $\cavmarg$.
In particular, after deleting the edge to its parent, each non-root
vertex has marginal $\cavmarg$ in its own subtree. This is the
\emph{cavity marginal}.

At the root we have $d$ children. Their combined contribution for
spin $i$ is $(\sum_j\matM_{ij}\cavmarg(j))^d$, which is proportional
to $\cavmarg(i)^{d/(d-1)}$ by~\eqref{eq:cavity-fixed-point}.
Given spin $i$ at a parent, each child independently takes spin $j$
with weight $\matM_{ij}\cavmarg(j)$. The root distribution $\spinmarg$
and the broadcasting matrix $\matP$ are therefore
\begin{equation}\label{eq:general-tree-data}
 \spinmarg(i)=\frac{\cavmarg(i)^{d/(d-1)}}{\sum_j\cavmarg(j)^{d/(d-1)}},
 \qquad
 \matP_{ij}=\frac{\matM_{ij}\cavmarg(j)}{\sum_k\matM_{ik}\cavmarg(k)}.
\end{equation}

\paragraph{From the root to the leaves.}
Sample $\rsigma_\varrho\sim\spinmarg$. Given $\rsigma_v=i$ at a
vertex $v$, sample the spins of its children independently from
$\matP_{i,\cdot}$. This rule works for every $h$ and defines the
\emph{broadcast distribution} $\refmu$ on $\TT$. Since
$\spinmarg(i)\matP_{ij}=\cavmarg(i)\matM_{ij}\cavmarg(j)/
(\cavmarg^{\mathsf T}\matM\cavmarg)$ is symmetric in $i,j$,
$\matP$ is reversible and every vertex has marginal $\spinmarg$.
Write $1,\vartheta_2,\ldots,\vartheta_q$ for the real eigenvalues
of $\matP$ and set $\theta=\max_{a\ge2}|\vartheta_a|$.

On a finite subtree $H$ of $\TT$, compare the broadcast with
independent spins of distribution $\spinmarg$. For a parent of spin
$i$ and a child of spin $j$, the broadcast replaces the factor
$\spinmarg(j)$ by $\matP_{ij}$. Multiplying these ratios over the
edges gives the restriction of $\refmu$ to $H$,
\begin{equation}\label{eq:centred-model}
 \refmu_H(\sigma)\ \propto\
       \prod_{v\in V(H)}\spinmarg(\sigma_v)
       \prod_{uv\in E(H)}\matK_{\sigma_u,\sigma_v},
 \qquad \matK_{ij}=\frac{\matP_{ij}}{\spinmarg(j)}
 \quad(i,j\in[q]).
\end{equation}
The matrix $\matK$ is symmetric and $\matK\spinmarg=\one$.
We use~\eqref{eq:centred-model} to define the broadcast distribution
$\refmu_H$ on any finite graph $H$ with positive partition function.
On an arbitrary $H$, $\refmu_H$ can differ from the Gibbs distribution
$\mu_H$ of~\eqref{eq:general-gibbs}. For a $d$-regular graph $G$ we
have $\refmu_G=\mu_G$.\footnote{\label{fn:scaling}To see this, note that
$\matK_{ij}=\emm^{-2\Phi(\cavmarg)/d}\,
       \matM_{ij}\big(\spinmarg(i)\spinmarg(j)\big)^{-1/d}$.
Each vertex occurs in exactly $d$ edge factors, so all the factors
$\spinmarg(\sigma_v)$ in~\eqref{eq:centred-model} cancel.}

We measure the influence of the leaves on the root in total variation.
For distributions $\mu,\nu$ on the same finite set, write
$\|\mu-\nu\|_{\TV}=\frac12\sum_{\sigma}|\mu(\sigma)-\nu(\sigma)|$.

\begin{definitionstar}
Let $\rsigma\sim\refmu$ on the $d$-regular tree $\TT$ rooted at
$\varrho$. We say that the broadcast distribution $\refmu$ is
\emph{non-reconstructible} if
\begin{equation}\label{eq:non-reconstruction}
 \E_{\rsigma\sim\refmu}\!\left[
 \big\|\refmu(\rsigma_{\varrho}\in\cdot\mid\rsigma_{\partial\TT_h})
           -\spinmarg\big\|_{\TV}\right]\longrightarrow0
 \quad\mbox{as }h\to\infty .
\end{equation}
By the Kesten--Stigum bound~\cite{KS} (see, e.g.,~\cite[Theorem~4.1]{MosSurvey}), non-reconstruction implies
$(d-1)\theta^2\le1$. We say that $\refmu$
is \emph{strictly non-reconstructible} if~\eqref{eq:non-reconstruction}
holds and $(d-1)\theta^2<1$.
\end{definitionstar}

We consider the following conditions for $(\matM,\cavmarg)$.
\begin{description}[leftmargin=4em,labelwidth=3.5em]
\item[\conditionlabel{REC:}]\phantomsection\label{cond:rec}
The broadcast distribution $\refmu$ is strictly non-reconstructible on the $d$-regular tree.
\item[\conditionlabel{MAX:}]\phantomsection\label{cond:max}
The vector $\cavmarg$ uniquely attains the maximum in~\eqref{eq:freeenergy},
and the Hessian of $\Phi$ at $\cavmarg$ is negative definite on the
tangent space $\{y\in\mathbb R^q:\sum_i y_i=0\}$.
\item[\conditionlabel{SUP:}]\phantomsection\label{cond:sup}
The partition function of a triangle is positive, i.e.,
$\tr(\matP^3)>0$. Equivalently, the support of $\matM$ contains
a loop or a triangle.
\end{description}
In all our applications, \MAX\ holds automatically since the nontrivial
eigenvalues of $\matP$ are nonpositive (see Appendix~\ref{app:tree}).
To see that \REC\ does not imply \MAX\ in general, consider the zero-field
ferromagnetic Ising model with $\cavmarg=(1/2,1/2)$ and
$1/(d-1)<\vartheta_2<1/\sqrt{d-1}$, for which \REC\ holds
by~\cite[Theorem~3.1]{MosSurvey} but \MAX\ would require
$(d-1)\vartheta_2<1$ by~\eqref{eq:path-spectrum}.
Conversely, \MAX\ does not imply \REC, as seen from the zero-field
Ising antiferromagnet with $\vartheta_2<-1/\sqrt{d-1}$, for which
reconstruction follows from the Kesten--Stigum bound.

Condition \SUP\ is necessary for $\mu_{\rG}$ to be defined whp since
the number of triangles in $\rG$ is positive with probability bounded away from zero.

We are now ready to state our main result. An $\varepsilon$-sample
from a distribution $\mu$ is a sample whose distribution is within
$\varepsilon$ of $\mu$ in total variation.

\filbreak
We deduce the following theorem from the algorithmic result in
\proofloc{th:sample}{Section}{sec:algorithm}.
\begin{theorem}\label{th:sample}
Let $d\ge3$ be an integer and suppose that
$(\matM,\cavmarg)$ satisfies \REC, \MAX\ and \SUP.

There is a randomised algorithm with running time $n^2(\log n)^{O(1)}$
such that, whp over $\rG\sim\cG_{n,d}$, its output on input $\rG$
is an $n^{-\omega(1)}$-sample from $\mu_{\rG}$.
\end{theorem}

We give the algorithm in Section~\ref{sec:algorithm} and its
applications in Section~\ref{sec:applications}.

\subsection{The interpolation and the sampling algorithm}\label{sec:algorithm}

Our starting point is the broadcast on the $d$-regular tree $\TT$.
We can easily sample the spins independently from $\spinmarg$.
How should we introduce the correlations between neighbours?
Consider an edge from a parent of spin $i$ to a child. With
probability $t$ we sample the spin of the child from row $i$ of
$\matP$, and with probability $1-t$ we sample it independently
from $\spinmarg$. At $t=0$ the spins are independent and at $t=1$
we recover the original broadcast. Since $\spinmarg$ is stationary
for $\matP$, the marginal at each vertex of $\TT$ stays equal to
$\spinmarg$ throughout.

To implement the same interpolation on a graph, recall
from~\eqref{eq:centred-model} that the interaction between spins
$i,j$ is $\matK_{ij}=\matP_{ij}/\spinmarg(j)$. An edge on which
the child is sampled independently contributes a factor of one.
Thus, for $t\in[0,1]$, the broadcasting and interaction matrices are
\begin{equation}\label{eq:path}
 \matP_t(i,j)=(1-t)\spinmarg(j)+t\matP_{ij},\qquad
 \matK_t(i,j)=\frac{\matP_t(i,j)}{\spinmarg(j)}=1-t+t\matK_{ij}.
\end{equation}
For a finite graph $G=(V,E)$ and $\sigma\in[q]^V$, define
\begin{equation}\label{eq:interp-weights}
 w_{G,t}(\sigma)=\prod_{v\in V}\spinmarg(\sigma_v)
                 \prod_{uv\in E}\matK_t(\sigma_u,\sigma_v),\qquad
 Z_G(t)=\sum_{\sigma\in[q]^V}w_{G,t}(\sigma),\qquad
 \mu_{G,t}(\sigma)=\frac{w_{G,t}(\sigma)}{Z_G(t)} .
\end{equation}
We write $\mu_t=\mu_{G,t}$ when $G$ is clear and use $\mu_t$ whenever
$Z_G(t)>0$. For $t<1$ every configuration has positive weight.
We have $\mu_0=\spinmarg^{\otimes V}$ and $\mu_1=\refmu_G$.
In particular, for a $d$-regular graph $G$ the calculation in
Footnote~\ref{fn:scaling} gives
\begin{equation}\label{eq:normalisation}
          Z_G(1)=\emm^{-n\Phi(\cavmarg)}Z_G,
          \qquad \mu_{G,1}=\mu_G .
\end{equation}

Let $\refmu_t$ be the broadcast distribution on $\TT$ with root
distribution $\spinmarg$ and transition matrix $\matP_t$. On a
$d$-regular graph, distributing the vertex weights in~\eqref{eq:interp-weights}
over the incident edges gives the interaction matrix
$\matM_t(i,j)=(\spinmarg(i)\spinmarg(j))^{1/d}\matK_t(i,j)$.
By Lemma~\ref{lem:path} in Appendix~\ref{sec:properties},
$\cavmarg$ remains a cavity marginal for $\matM_t$ with
broadcast distribution $\refmu_t$. Thus it suffices to check
\REC, \MAX\ and \SUP\ at $t=1$, since each condition is
preserved throughout the interpolation.

\paragraph{How to move from one distribution to the next.}
Suppose we have a sample from $\mu_t$ and wish to obtain a sample
from $\mu_{t'}$ for $t<t'<1$. Weighting each configuration $\sigma$ by
$w_{G,t'}(\sigma)/w_{G,t}(\sigma)$ gives precisely $\mu_{t'}$ after
normalisation. We can then resample the spins in a neighbourhood
conditionally on the remaining spins under $\mu_{t'}$, since this
preserves $\mu_{t'}$.

We use this observation successively along a sequence of values of
$t$. In each step we record the weight ratio and perform just one
local update. At the end we use the product of the ratios in a single
acceptance test. This is the idea of annealed importance
sampling~\cite{Neal}. The main difficulty is to show that truncating
the acceptance probability at one introduces negligible error.

\paragraph{The local update.}
For an integer $r\ge0$, let $B_r(v)$ be the set of vertices at
distance at most $r$ from $v$ in $G$. Set $R'=10R$ and write
$B(v)=B_R(v)$ and $B'(v)=B_{R'}(v)$. For $0\le t<1$ and
a configuration $\sigma$, the transition $\matQ_t(\sigma,\cdot)$ chooses a vertex $v$ uniformly
from $V$ and samples $\rtau$ from $\mu_t$ conditional on
$\rtau_{V\setminus B'(v)}=\sigma_{V\setminus B'(v)}$.
We choose $R$ of order $\log\log n$, so the number of vertices in
each ball is polylogarithmic in $n$. Moreover, whp every such ball
contains at most one cycle. This allows us to perform each update
by dynamic programming. The factor $10$ leaves room for the trees
of depth $R$ used in the proof (see Section~\ref{sec:projection}).

\paragraph{The annealing schedule.}
We decrease $1-t$ geometrically, so even the weight of a spin
pair forbidden at $t=1$ changes by a small relative amount at each
step. We stop at $t_N=1-n^{-2}$ and account for the final change to
$t=1$ in the acceptance test. Write $L=\log n$. Choose a sufficiently
large fixed integer $\kappa$ depending only on $d$ and the model.
For sufficiently large $n$ set
\begin{equation}\label{eq:params}
 \begin{gathered}
 R=\lceil\kappa\log L\rceil,\qquad R'=10R,\qquad
 N=\lceil n^2 L^4\rceil,\\
 t_j=1-\emm^{-2Lj/N}\quad(0\le j\le N),\qquad t_N=1-n^{-2}.
 \end{gathered}
\end{equation}

\phantomsection\label{alg:sampler}
\begin{algorithm}[$\mathcal A$]
On input a simple $d$-regular graph $G=(V,E)$, check that every
$G[B'(v)]$ has at most one cycle. If the check fails, return a
fixed configuration. Otherwise perform at most $\lceil L^2\rceil$
independent trials, stopping at the first acceptance. In each trial
we write $\rsigma_j$ for the configuration after $j$ updates.
\begin{enumerate}[label=\arabic*.]
\item Sample $\rsigma_0$ from the product distribution $\spinmarg^{\otimes V}$ and set $\rW=0$.
\item For $j=1,\ldots,N$, first update $\rW\ \gets\ \rW+\log
       \frac{w_{G,t_j}(\rsigma_{j-1})}
            {w_{G,t_{j-1}}(\rsigma_{j-1})}$, 
and then sample $\rsigma_j\sim\matQ_{t_j}(\rsigma_{j-1},\cdot)$.
\item Accept and return $\rsigma_N$ with probability
$\min\left\{1,\emm^{\rW}
                   \frac{w_{G,1}(\rsigma_N)}{(\log\log n)\,w_{G,t_N}(\rsigma_N)}\right\}$. 
\end{enumerate}
If no trial is accepted, return a fixed configuration.
\end{algorithm}

The final ratio is zero whenever $\rsigma_N$ violates a hard
constraint. The algorithm only uses ratios of configuration
weights, so it does not need the partition functions $Z_G(t)$.
We count arithmetic operations, including elementary functions
and sampling uniformly from $[0,1]$, at unit cost.

We can now state the algorithmic form of Theorem~\ref{th:sample}.
\newcommand{\statethmain}{%
Let $d\ge3$ be an integer and suppose that
$(\matM,\cavmarg)$ satisfies \REC, \MAX\ and \SUP. There exists $\kappa>0$ so that the following holds whp over $\rG\sim\cG_{n,d}$. 

On input $\rG$, the algorithm $\alg$ returns
an $n^{-\omega(1)}$-sample from the Gibbs distribution $\mu_{\rG}$
in time $n^2(\log n)^{O(1)}$.%
}
We give the proof in \proofloc{th:main}{Section}{sec:ais-output}.
\begin{theorem}\label{th:main}
\statethmain
\end{theorem}
\proofanchor{th:sample}Theorem~\ref{th:sample} follows immediately by fixing any such
$\kappa$. The proof also gives the same error in time $n^{2+o(1)}$ for $\kappa=\lceil\log L\rceil$.
This alternative requires no bound on the rate of non-reconstruction.
Neither version takes an accuracy parameter.

\subsection{Applications to the Ising, hard-core and Potts models}\label{sec:applications}

We give the consequences of Theorem~\ref{th:main} for the three
models. Throughout this subsection $d\ge3$ is fixed, $D=d-1$ and
$\TT$ is the infinite $d$-regular tree rooted at $\varrho$.
All model parameters are fixed as $n\to\infty$. In each application
we write $\mu_G$ for the target Gibbs distribution on $G$ and
$\refmu$ for the corresponding broadcast distribution on $\TT$
from~\eqref{eq:general-tree-data}. We take $\kappa$ as in
Theorem~\ref{th:main}.

\paragraph{The Ising antiferromagnet.}
For $\sigma\in\{-1,+1\}^V$, let $H_G(\sigma)$ be the number of
monochromatic edges of $G$. At inverse temperature $\beta\ge0$ the
weight of $\sigma$ is $\emm^{-\beta H_G(\sigma)}$.
Under $\refmu$ the root spin is uniform on $\{-1,+1\}$ and a child
agrees with its parent with probability $1/(1+\emm^\beta)$. The binary broadcast
criterion~\cite{EKPS,Martin} gives the following reconstruction
threshold
\begin{equation}\label{eq:ising-rec}
 \beta_{\rec}(d)=\log\frac{\sqrt{d-1}+1}{\sqrt{d-1}-1}.
\end{equation}

\newcommand{\stateising}{%
Let $d\ge3$ and $0\le\beta<\beta_{\rec}(d)$.
Then whp over $\rG\sim\cG_{n,d}$, conditional on $\rG=G$, algorithm
$\alg$ returns an $n^{-\omega(1)}$-sample from the Gibbs distribution
$\mu_G$ of the zero-field Ising antiferromagnet at inverse temperature $\beta$ in
time $n^2(\log n)^{O(1)}$.%
}
We prove the following theorem in \proofloc{th:ising}{Appendix}{app:ising}.
\begin{theorem}[Antiferromagnetic Ising model]\label{th:ising}
\stateising
\end{theorem}

On graphs of maximum degree $d$, polynomial-time sampling is known
up to the tree uniqueness threshold $\log(d/(d-2))$
(see~\cite[Section~1.2]{CCYZ}). On random $d$-regular graphs,
the spectral algorithm of Koehler, Lee and Risteski~\cite[Theorem~1.1]{KLR}
gives polynomial-time sampling for $\beta<1/(2\sqrt{d-1})$ in our
normalisation, see also~\cite[Section~1]{BHLLR}. For comparison,
$\beta_{\rec}(d)=(2+o_d(1))/\sqrt{d-1}$.

\paragraph{The hard-core model.}
For $\lambda>0$, the hard-core distribution $\mu_G$ assigns weight
$\lambda^{|I|}$ to each independent set $I$ of $G$.
Write $0$ for unoccupied and $1$ for occupied. For a parent $u$
and child $v$ on $\TT$, set $a=\refmu(\rsigma_v=1\mid\rsigma_u=0)$.
A child of an occupied vertex is always unoccupied. The root
occupation probability and the activity satisfy
\begin{equation}\label{eq:hc-parameters}
 \spinmarg(1)=\frac{a}{1+a},\qquad
 \lambda=\frac{a}{(1-a)^d}
 =\frac{\spinmarg(1)(1-\spinmarg(1))^{d-1}}{(1-2\spinmarg(1))^d}.
\end{equation}
By Mossel~\cite[Proposition~12]{Mos01}, see also~\cite[Section~1]{BST},
there is a threshold $\lambda_{\rec}(d)$ such that the broadcast distribution $\refmu$
has non-reconstruction for $\lambda<\lambda_{\rec}(d)$ and
reconstruction for $\lambda>\lambda_{\rec}(d)$. We prove
Theorem~\ref{th:hc} in \proofloc{th:hc}{Appendix}{app:hc}.

\newcommand{\statehc}{%
Let $d\ge3$ and $0<\lambda<\lambda_{\rec}(d)$. Then whp over
$\rG\sim\cG_{n,d}$, conditional on $\rG=G$, algorithm $\alg$ returns
an $n^{-\omega(1)}$-sample from the hard-core distribution $\mu_G$
at activity $\lambda$ in time $n^2(\log n)^{O(1)}$.
}
\begin{theorem}[Hard-core model]\label{th:hc}
\statehc
\end{theorem}

Martin~\cite[Theorem~2]{Martin} showed that $\lambda_{\rec}(d)>\emm-1$
for all $d\ge3$. For large $d$, the lower bound of Bhatnagar, Sly and
Tetali~\cite[Theorem~2]{BST} and the upper bound of Brightwell and
Winkler~\cite{BW} give
\begin{equation}\label{eq:hc-bounds}
 (1-o_d(1))\tfrac{(\log d)^2}{2\log_2\log d}
 \ \le\ \lambda_{\rec}(d)\ \le\ (\emm+o_d(1))(\log d)^2 .
\end{equation}
Here $\log_2$ denotes the logarithm to base two. Using the lower
bound in Theorem~\ref{th:hc} gives the following explicit range.
The proof is in \proofloc{cor:hc-explicit}{Appendix}{app:hc}.

\newcommand{\statehcexplicit}{%
For every fixed $\varepsilon\in(0,1)$ and all sufficiently large
$d$, algorithm $\alg$ in Theorem~\ref{th:hc} applies at every
activity $0<\lambda\le(1-\varepsilon)\frac{(\log d)^2}{2\log_2\log d}$.
For every $d\ge3$ it applies at all $0<\lambda\le\emm-1$.%
}

\begin{corollary}\label{cor:hc-explicit}
\statehcexplicit
\end{corollary}

The bounds in~\eqref{eq:hc-bounds} differ by a factor of order
$\log\log d$ in activity. In terms of the occupation probability
$\spinmarg(1)$, the gap is only $(\log\log\log d+O(1))/d$
(see Appendix~\ref{app:hc}). In particular, at the upper end of
the range in Corollary~\ref{cor:hc-explicit}, whp over $\rG\sim\cG_{n,d}$,
conditional on $\rG=G$, a typical independent set sampled from
$\mu_G$ has density $(1+o_d(1))\log d/d$
(see Appendix~\ref{app:hc} and also~\cite[Theorem~1]{BST}).
For comparison, Chen, Chen, Chen, Yin and Zhang~\cite[Theorem~1.1]{CCCYZ}
proved rapid mixing of Glauber dynamics for
$\lambda<1/(2\sqrt{d-1}-1)$, reaching density
$(1+o_d(1))\log d/(2d)$ for large $d$. On $G(n,d/n)$,
Schiller~\cite[Theorem~1.2]{Schiller} proved rapid mixing of Glauber
dynamics up to activity $\lambda=O(1/\sqrt d)$ for sufficiently large $d$.

\paragraph{The Potts antiferromagnet and proper colourings.}
Let $q\ge3$. The Gibbs distribution $\mu_G$ assigns each $\sigma\in[q]^V$
weight $\emm^{-\beta H_G(\sigma)}$ at inverse temperature $\beta\ge0$,
where again $H_G(\sigma)$ counts the monochromatic edges. At
$\beta=\infty$ we take $\mu_G$ to be uniform on the proper
$q$-colourings of $G$ whenever these exist. Under $\refmu$ the root
colour is uniform on $[q]$. Given parent colour $i$, each child
has distribution $\matP_{i,\cdot}$, with weight $\emm^{-\beta}$ for
$i$ and weight one for each other colour. The nonconstant eigenvalues of $\matP$ are all
$-\theta_q(\beta)$, where
\begin{equation}\label{eq:potts-eigenvalue}
 \theta_q(\beta)=\frac{\emm^\beta-1}{(q-1)\emm^\beta+1},
 \qquad \theta_q(\infty)=\frac{1}{q-1}.
\end{equation}
As for Ising, there is a reconstruction threshold $\beta_{\rec}(d,q)$
by Mossel~\cite[Proposition~12]{Mos01}, see also
Sly~\cite[Section~1.2]{SlyPotts}. We set $\beta_{\rec}(d,q)=\infty$
if there is non-reconstruction at every finite inverse temperature.

\filbreak
We prove monotonicity and the following theorem in
\proofloc{th:potts}{Appendix}{app:potts}.

\newcommand{\statepotts}{%
Let $d,q\ge3$ and $0\le\beta<\beta_{\rec}(d,q)$. Then whp over
$\rG\sim\cG_{n,d}$, conditional on $\rG=G$, algorithm $\alg$ returns
an $n^{-\omega(1)}$-sample from the Gibbs distribution $\mu_G$ of
the $q$-state Potts antiferromagnet at inverse temperature $\beta$
in time $n^2(\log n)^{O(1)}$.

The same conclusion holds for the uniform distribution $\mu_G$ on
proper $q$-colourings of $G$ whenever the colouring broadcast
$\refmu$ on $\TT$ is strictly non-reconstructible.%
}
\begin{theorem}[Antiferromagnetic Potts model and colourings]\label{th:potts}
\statepotts
\end{theorem}

For $(q,d)=(3,5)$ the colouring broadcast is non-reconstructible
by~\cite{Three}, but $(d-1)\theta_3(\infty)^2=1$,
so Theorem~\ref{th:potts} does not cover proper $3$-colourings in this case.

Blanca et al.~\cite[Theorem~8]{BGGSVY} gave a polynomial-time
sampler with error $O(n^{-\delta})$ for some $\delta>0$ in the
interior of the tree uniqueness regime, for $0<\beta<\infty$
with $\emm^{-\beta}>1-q/d$ (see~\cite[Theorem~1.1]{WXY}).
At $\beta=0$ the spins are independent.
For fixed $q$ and large $d$, Chen and Wang~\cite[Corollary~6.8]{CW}
proved rapid mixing for $1-\emm^{-\beta}\le(\tfrac12-\zeta)\log d/d$,
for any fixed $\zeta\in(0,1/2)$. The criterion of
Schiller~\cite[Theorem~3.6]{Schiller} also gives rapid mixing on
random regular graphs for $\beta\le c/\sqrt d$ for an absolute
constant $c>0$, as we explain in Appendix~\ref{app:potts}.

For $q=3$, Sly~\cite[Theorem~1.1]{SlyPotts} showed that the
Kesten--Stigum bound is sharp for large $d$, and
\cite{Three} extends this to all $d$.
Mossel, Sly and Sohn~\cite[Theorem~1.12]{MSS} proved sharpness
for $q=4$ and large $d$. For $q\ge5$ and $d-1>(q-1)^2$,
reconstruction occurs strictly below this bound~\cite[Theorem~1.2]{SlyPotts}.
For general $q$ we use a bound of Gu and Polyanskiy~\cite{GP}.
We prove Corollary~\ref{cor:potts-explicit} in
\proofloc{cor:potts-explicit}{Appendix}{app:potts}.

\newcommand{\statepottsexplicit}{%
Let $d,q\ge3$ and $0\le\beta<\infty$, and recall $\theta_q(\beta)$
from~\eqref{eq:potts-eigenvalue}. Theorem~\ref{th:potts} applies whenever
\[
             (d-1)\theta_q(\beta)^2<\frac{\log q}{q-1}.
\]
For $q=3$, and for $q=4$ with $d$ sufficiently large, the
right-hand side can be replaced by $1$.%
}
\begin{corollary}\label{cor:potts-explicit}
\statepottsexplicit
\end{corollary}

\paragraph{Proper colourings.}
For random $d$-regular graphs, Schiller~\cite[Section~1.2.1]{Schiller}
obtained rapid mixing of Glauber dynamics for $q\ge d+C\sqrt d$
for a constant $C$. For graphs of maximum degree $d$, Shao and
Shi~\cite[Theorem~1]{SS} proved rapid mixing for $q\ge d+2$.
The non-reconstruction bound of Sly~\cite[Theorem~1]{SlyColourings}
yields the following consequence of Theorem~\ref{th:potts}.
It matches the range obtained for $G(n,d/n)$ by Galanis
and Zhang~\cite{GZer}. We give the proof in
\proofloc{cor:colourings}{Appendix}{app:potts}.

\newcommand{\statecolourings}{%
For all sufficiently large $d$ and every integer $q\ge d/\log d$,
Theorem~\ref{th:potts} applies to uniform proper $q$-colourings and
to the $q$-state Potts antiferromagnet at every finite inverse
temperature.%
}
\begin{corollary}\label{cor:colourings}
\statecolourings
\end{corollary}

\subsection{Related work}\label{sec:related}

\paragraph{Weak Poincar\'e inequalities and simulated annealing.}
Huang et al.~\cite{HMRW} used weak Poincar\'e inequalities to analyse
simulated annealing for spherical spin glasses beyond uniqueness.
Galanis and \v Stefankovi\v c~\cite{GS} proved such inequalities within
a phase on random regular graphs by studying the disagreements between
two independent samples from that phase. In their faster sampler
for the zero-field Ising ferromagnet, Feng, Guo and Zhang~\cite[Lemma~14]{FGZ}
use single-edge conditional covariances to bound the covariance of an
increasing function with the number of open edges in the random-cluster
model. He et al.~\cite{HJLWZ} used
discrete optimal transport to analyse annealing for mean-field spin
systems and independent sets on bipartite graphs. Their variational
formula~\cite[Lemma~6.1]{HJLWZ} relates the covariance with the energy
to the Dirichlet form, which for our updates is proportional to the
second moment of the gradient norm. In Theorem~\ref{th:energy} we use
non-reconstruction to bound this covariance in terms of the first moment.

\paragraph{Zero-freeness and approximate counting.}
A recent line of work uses complex zero-free regions of the partition
function to obtain deterministic approximation algorithms via
Barvinok's interpolation method~\cite{Barvinok,PR}. On random
$d$-regular graphs, Bencs, Huang, Lee, Liu and Regts~\cite{BHLLR}
and Chen, Wang and Zhang~\cite{CWZ} obtained polynomial-time
approximation algorithms for the Ising antiferromagnet below the
reconstruction threshold. The results of~\cite{CWZ} also cover the
hard-core model and the Potts antiferromagnet, including proper
colourings, throughout the interior of the replica-symmetric regime.
See also~\cite{Chihaya} for related results on $G(n,d/n)$
and~\cite{BHLLRsk,HLMM,SZ} for recent progress on approximate
counting for mean-field spin glasses.

These counting algorithms do not directly yield samplers. To sample
the spins one at a time by the usual self-reduction~\cite{JVV}, one needs to approximate the partition function with the previously
sampled spins fixed. The guarantees for random regular graphs do not
cover these instances. Our algorithm samples directly throughout
non-reconstruction. For Ising this matches the range of the counting
algorithms, whereas for independent sets and colourings the counting
results extend considerably further.

We use estimates on the partition function only in the analysis.
The argument in Appendix~\ref{sec:partition} is similar in spirit
to~\cite{BHLLR,CWZ}, although we only need positive real weights
along the annealing schedule (with zero weights allowed at $t=1$).
Much of the argument builds on the methods of Coja-Oghlan et
al.~\cite{CKM,CLMS}. We use the
planted distribution to control the overlap of two samples and
combine a restricted second moment with conditioning on short cycles.

\paragraph{Use of AI.}
We used GPT-6.3 extensively in developing and reviewing the proofs. We are working to improve the exposition of some of the more difficult arguments.

\section{The energy estimate}\label{sec:overview}

Consider a set $U$ of configurations. Suppose that, in equilibrium,
one local update is very unlikely to move the configuration from $U$
to $U^c$ or vice versa. This can be an obstacle to rapid mixing.
Why might it cause no difficulty for annealing?

At each step of the algorithm we change the interaction slightly
and then perform one local update. If the update rarely crosses
between $U$ and $U^c$, we would like the change in the interaction
to have very little effect on the equilibrium probability of $U$.
Theorem~\ref{th:energy} gives such a bound. More generally, it relates
the rate of change of the equilibrium expectation of a function
$f$ to the effect of the local updates on $f$.

\subsection{The quantity needed for annealing}

For a distribution $\mu$ on a finite set $\Omega$ and a function
$f\colon\Omega\to\mathbb R$, we write
$\mu[f]=\sum_{\sigma\in\Omega}\mu(\sigma)f(\sigma)$ for the mean of $f$
under $\mu$. We write $f_{\max}=\max_{\sigma\in\Omega}f(\sigma)$
and $f_{\min}=\min_{\sigma\in\Omega}f(\sigma)$.

Fix a graph $G=(V,E)$ with $n=|V|$, a parameter $0\le t<1$ and a function
$f\colon[q]^V\to\mathbb R$. Write $\mu_t=\mu_{G,t}$. Recall that
$\matQ_t$ first chooses a vertex $v$ uniformly from $V$. By an
\emph{update at $v$} we mean that we keep the spins outside
$B'(v)=B_{R'}(v)$ fixed and resample all the spins in this ball
jointly from $\mu_t$ conditional on the fixed spins.

\paragraph{The effect of an update at a given vertex.}
Start from a configuration $\sigma$. If we resample the spins in a set
$A\subseteq V$, what is the expected value of $f$ after the update?
Write $\mu_t^{A,\sigma}$ for the distribution on $[q]^V$ obtained by
conditioning $\mu_t$ on agreement with $\sigma$ outside $A$. Then
\[
 \mu_t^{A,\sigma}[f]=
 \E_{\rtau\sim\mu_t}\!\left[f(\rtau)\,\middle|\,
          \rtau_{V\setminus A}=\sigma_{V\setminus A}\right].
\]
Only the spins of $\sigma$ outside $A$ matter. For fixed $\sigma$,
$\mu_t^{A,\sigma}[f]$ is a number. When we let $\sigma$ vary, we
use a circle in its place to denote the resulting function
\[
 \mu_t^{A,\missingarg}[f]\colon\quad  \sigma\longmapsto\mu_t^{A,\sigma}[f].
\]
For $v\in V$, we define the \emph{local gradient} of $f$ at $v$ by
\begin{equation}\label{eq:local-gradient}
 \nabla_v f=f-\mu_t^{B'(v),\missingarg}[f],\qquad
 (\nabla_v f)(\sigma)=f(\sigma)-\mu_t^{B'(v),\sigma}[f] .
\end{equation}
In other words, $(\nabla_v f)(\sigma)$ is the expected decrease in $f$
when we update at $v$ starting from $\sigma$. For example, suppose that
$f=\one_U$. If $\sigma\in U$, the gradient is the probability of leaving
$U$ in this update. If $\sigma\notin U$, it is minus the probability of
entering $U$. In either case, $|(\nabla_v\one_U)(\sigma)|$ is exactly
the probability of crossing between $U$ and $U^c$.

\paragraph{Combining the local gradients.}
Averaging over the uniform choice of $v$ gives
\[
 f(\sigma)-(\matQ_t f)(\sigma)=\frac1n\sum_{v\in V}(\nabla_v f)(\sigma).
\]
For a general $f$, an update at one vertex may increase $f$ in
expectation while an update at another decreases it. The average
can therefore be small even when individual updates have a large
effect. We keep track of all the local gradients at $\sigma$ by setting
\begin{equation}\label{eq:gradient-norm}
 \nabla f(\sigma)=\big((\nabla_v f)(\sigma)\big)_{v\in V},\qquad
 \|\nabla f(\sigma)\|_2=\left(\sum_{v\in V}|(\nabla_v f)(\sigma)|^2\right)^{1/2}.
\end{equation}
Thus $\|\nabla f(\sigma)\|_2/\sqrt n$ is the root mean square of the
expected decreases as $v$ ranges over $V$.

For example, at $t=0$ consider $f(\sigma)=\one_{\{\sigma_u=i\}}$ for a fixed
vertex $u$ and spin $i$. An update at $v$ resamples the spin at $u$
precisely when $u\in B'(v)$, or equivalently $v\in B'(u)$.
In that case the new spin at $u$ has distribution $\spinmarg$. Hence
\[
 (\nabla_v f)(\sigma)=\one_{\{v\in B'(u)\}}\big(f(\sigma)-\spinmarg(i)\big),
 \qquad
 \|\nabla f(\sigma)\|_2=\sqrt{|B'(u)|}\,\big|f(\sigma)-\spinmarg(i)\big|.
\]
Thus we first fix the configuration $\sigma$ and take the norm over
all $v\in V$. We then average over $\rsigma\sim\mu_t$ to obtain
\[
 \mu_t[\|\nabla f\|_2]=\sum_{\sigma\in[q]^V}\mu_t(\sigma)\|\nabla f(\sigma)\|_2.
\]

\paragraph{The effect of changing the interaction.}
We now turn to the other operation in a step of the algorithm.
Set $t=1-\emm^{-\gamma}$, so that the schedule in~\eqref{eq:params}
takes equal steps in $\gamma$. Define the energy of $\sigma$ by
$\HH_t(\sigma)=-\partial_\gamma\log w_{G,t}(\sigma)$. Differentiating the
edge factors in~\eqref{eq:interp-weights} gives
\begin{equation}\label{eq:energy}
 \HH_t(\sigma)=\sum_{uv\in E}A_t(\sigma_u,\sigma_v),\qquad
 A_t(i,j)=\frac{(1-t)(1-\matK_{ij})}{\matK_t(i,j)} .
\end{equation}
The factor $1-t$ keeps each term bounded even when $\matK_{ij}=0$.
Differentiating the normalising constant gives
$\partial_\gamma\log Z_G(t)=-\mu_t[\HH_t]$, so
\[
 \partial_\gamma\mu_t[f]=-\mu_t[f\HH_t]+\mu_t[f]\mu_t[\HH_t]
                         =-\Cov_{\mu_t}(\HH_t,f).
\]
Our main estimate bounds this rate of change in terms of the
expected Euclidean norm of the gradient.

\filbreak
In \proofloc{th:energy}{Section}{sec:idea-g} we deduce the following
theorem from Proposition~\ref{prop:decomposition}.
\begin{theorem}\label{th:energy}
Let $d\ge3$ and $q\ge2$ be fixed integers and suppose that
$(\matM,\cavmarg)$ satisfies \REC, \MAX\ and \SUP. There are
constants $\kappa_0,C$ depending only on $d$ and the model with
the following property. Set $L=\log n$ and take any deterministic
integer $\kappa=\kappa(n)\in[\kappa_0,\lceil\log L\rceil]$.
With $R,R'$ and $t_0,\ldots,t_N$ as in~\eqref{eq:params}, the
estimate below holds whp over $\rG\sim\cG_{n,d}$.
Condition on $\rG=G=(V,E)$. For every $t\in\{t_0,\ldots,t_N\}$
and every $f\colon[q]^V\to\mathbb R$, we have
\[
 |\Cov_{\mu_t}(\HH_t,f)|
 \le C\sqrt n\,\mu_t[\|\nabla f\|_2]+n^{-\omega(1)}(f_{\max}-f_{\min}).
\]
Here $\mu_t=\mu_{G,t}$, and $\nabla f$ and $\HH_t$ are as
in~\eqref{eq:local-gradient}--\eqref{eq:energy}. The error
bound is uniform in $G,t$ and $f$ on this event.
\end{theorem}

Throughout the main text we work under the hypotheses of
Theorem~\ref{th:energy} unless stated otherwise.

\paragraph{Comparison with weak Poincar\'e inequalities.}
Write $\mu=\mu_t$ and $\matQ=\matQ_t$. The same local gradients
also appear in the Dirichlet form of the update. Indeed,
$\mu^{B'(v),\missingarg}[\nabla_v f]=0$, so
$\mu[f\nabla_v f]=\mu[(\nabla_v f)^2]$. Averaging over $v$ gives
\begin{equation}\label{eq:gradient-dirichlet}
 \calE_{\matQ}(f,f)=\mu[f(f-\matQ f)]
 =\frac1n\sum_{v\in V}\mu[(\nabla_v f)^2]
 =\frac1n\mu[\|\nabla f\|_2^2].
\end{equation}
Thus the Dirichlet form measures the second moment of the gradient
norm, up to a factor of $n$. Theorem~\ref{th:energy} uses its
first moment. We will see below why this distinction matters.

An $(A,b)$ weak Poincar\'e inequality, in the notation of~\cite{GS},
asserts that
\[
 \Var_\mu(f)\le A\calE_{\matQ}(f,f)+b(f_{\max}-f_{\min})^2 .
\]
To compare the two inequalities, return to the event $U$ and set
$f=\one_U$. Write
\[
 \flow_t(U,U^c)=\sum_{\sigma\in U}\mu(\sigma)\matQ(\sigma,U^c)
              =\calE_{\matQ}(\one_U,\one_U).
\]
A weak Poincar\'e inequality bounds $\mu(U)\mu(U^c)$ by
$A\flow_t(U,U^c)+b$. What does Theorem~\ref{th:energy} give?

By the interpretation of the local gradient in~\eqref{eq:local-gradient},
$n^{-1}\sum_v\mu[|\nabla_v\one_U|]$ is the probability that one
update from $\rsigma\sim\mu$ to $\rtau\sim\matQ(\rsigma,\cdot)$
crosses between $U$ and $U^c$. By reversibility
each direction contributes $\flow_t(U,U^c)$. Hence
\[
 \mu[\|\nabla\one_U\|_2]\le\sum_v\mu[|\nabla_v\one_U|]
                      =2n\flow_t(U,U^c).
\]
Applying Theorem~\ref{th:energy} and expanding the covariance gives
\begin{equation}\label{eq:flow}
 \mu(U)\mu(U^c)
   \big|\mu[\HH_t\mid U]-\mu[\HH_t\mid U^c]\big|
 \le 2Cn^{3/2}\flow_t(U,U^c)+n^{-\omega(1)}
\end{equation}
whenever both masses are positive. The left side is
$|\partial_\gamma\mu_t(U)|$. Thus when the flow across a cut
is very small, both sides can still have substantial mass
provided their conditional energy means are sufficiently close.
For example, spin-flip symmetry alone can make the left side
vanish. If $U$ is the event that a specified Ising spin is
positive, then $\mu_t(U)=1/2$ throughout the zero-field
interpolation, so $\Var_\mu(\one_U)=1/4$ and
$\partial_\gamma\mu_t(U)=0$.

For the sampler we will keep the Euclidean norm in
Theorem~\ref{th:energy}. Bounding it by the sum of the absolute
values as above loses a factor of up to $\sqrt n$.

\paragraph{From the energy estimate to the algorithm.}
The reverse run starts at $\rsigma_N\sim\mu_{G,t_N}$ and samples
$\rsigma_{j-1}\sim\matQ_{t_j}(\rsigma_j,\cdot)$ for $j=N,\ldots,1$.
Its density relative to the forward trajectory in one trial of
Algorithm~$\alg$ is $\exp(\rW)/Z_G(t_N)$. Thus the upper tail of $\rW$ under the
reverse run controls the mass lost in the acceptance test.

We estimate an exponential moment of the log density. At each
step, changing the temperature can increase a squared norm.
To first order the increase is a covariance of the energy
with a square $g^2$. Here it matters that in Theorem~\ref{th:energy}
we take the norm of the gradient \emph{before} averaging.
Indeed, $\nabla_v(g^2)$ equals $2g\nabla_v g$ minus the
conditional mean squared change of $g$ in the update at $v$.
For the first term we use Cauchy--Schwarz and~\eqref{eq:gradient-dirichlet}
with $\mu=\mu_t$, obtaining
\[
 \mu\big[|g|\,\|\nabla g\|_2\big]
 \le \sqrt{\mu[g^2]}\sqrt{\mu[\|\nabla g\|_2^2]},
 \qquad \mu[\|\nabla g\|_2^2]=n\calE_{\matQ_t}(g,g).
\]
The first factor is the norm we are estimating. The square of
the second factor, divided by $n$, is at most the decrease in
squared norm due to the block update when $g=\matQ_t f$.
Completing the square then leaves a cost quadratic in the step
size. This is why one update per temperature suffices.
Section~\ref{sec:ais} makes the argument precise, including the
effect of the additive error.

\subsection{The decomposition into local gradients}\label{sec:idea-g}

It is useful to view~\eqref{eq:flow} as a question about routing
mass between configurations. Fix $G$ and $t$, and define
\[
 b_t(\sigma)=-\partial_\gamma\mu_t(\sigma)
    =\mu_t(\sigma)\big(\HH_t(\sigma)-\mu_t[\HH_t]\big).
\]
A configuration with $b_t(\sigma)>0$ loses mass as $\gamma$ increases.
We want to send this mass to configurations gaining mass, using
the transitions of $\matQ_t$. Indeed, the left side
of~\eqref{eq:flow} is exactly $\big|\sum_{\sigma\in U}b_t(\sigma)\big|$,
the net amount that has to cross the cut per unit increase in
$\gamma$.

In the usual canonical paths proof of a Poincar\'e inequality,
one routes $\mu_t(\sigma)\mu_t(\tau)$ between each ordered pair $\sigma,\tau$.
Here we have a single prescribed imbalance $b_t$. We are free to
choose which configurations supply the mass needed at each destination.

\paragraph{What should $g_v$ represent?}
Suppose first that $\HH_t=c+\sum_{v\in V}g_v$ with $c$ constant
and $\mu_t^{B'(v),\missingarg}[g_v]=0$ for every $v$. Then $c=\mu_t[\HH_t]$ and
$b_t(\sigma)=\sum_v\mu_t(\sigma)g_v(\sigma)$. We interpret $\mu_t(\sigma)g_v(\sigma)$ as
the net outflow at $\sigma$ due to updates at $v$. Such an
update can move mass only between configurations agreeing outside
$B'(v)$. For each fixed exterior, the total outflow must therefore
be zero. This is exactly the condition $\mu_t^{B'(v),\missingarg}[g_v]=0$.

The function $g_v$ may depend on spins arbitrarily far from $v$.
The index $v$ specifies the block on which its conditional mean
vanishes. For every $f$ we have
\begin{equation}\label{eq:one-gradient}
 \mu_t[g_v f]
 =\mu_t\big[g_v\big(f-\mu_t^{B'(v),\missingarg}[f]\big)\big]
 =\mu_t[g_v\nabla_v f].
\end{equation}
Indeed, for each fixed exterior, $\mu_t^{B'(v),\missingarg}[f]$ is a constant
and the conditional mean of $g_v$ is zero. We need control of the sum of the squares of the contributions.
A large value at one vertex can be allowed if there are few such
vertices. Indeed, if $\sum_v g_v(\sigma)^2\le C^2 n$ for every $\sigma$,
summing~\eqref{eq:one-gradient} and applying Cauchy--Schwarz at
each $\sigma$ gives Theorem~\ref{th:energy} with no additive error.

\paragraph{The product distribution.}
At $t=0$ take $c=0$ and assign half of
each edge term to each of its endpoints, so that
\[
             g_v(\sigma)=\frac12\sum_{u\sim v}(1-\matK_{\sigma_v,\sigma_u}).
\]
Under $\mu_0=\spinmarg^{\otimes V}$ the spin at $v$ has distribution
$\spinmarg$ even conditional on all other spins.
Since $\sum_i\spinmarg(i)\matK_{i,\sigma_u}=1$, each summand has mean
zero given the spins off $v$, hence also given the spins off $B'(v)$.
Moreover, $g_v$ is bounded by a constant.

\paragraph{What changes when $t>0$?}
Fix the spins off $v$ and consider $A_t(\sigma_v,\sigma_u)$.
Multiplying by the unnormalised weight of $\sigma_v$ under
$\mu_t^{\{v\},\sigma}$ cancels the denominator
$\matK_t(\sigma_v,\sigma_u)$. Summing over $\sigma_v$ gives
\begin{equation}\label{eq:obstruction}
 (1-t)\sum_i\spinmarg(i)(1-\matK_{i,\sigma_u})
                  \prod_{x\sim v,\,x\ne u}\matK_t(i,\sigma_x).
\end{equation}
The other neighbours of $v$ now influence its spin, and the sum
need no longer vanish. We could subtract the conditional mean given
the spins off $v$, but its denominator couples all the neighbours of $v$. In Section~\ref{sec:tree-overview} we give a different
calculation that keeps a separate factor for each edge.

\paragraph{Sending the remaining contribution to the neighbours.}
Sample $\rsigma,\rtau$ independently from $\mu_t$ and write
$\rv z=(\rsigma,\rtau)$ for the resulting pair, with distribution
$\pairmu=\mu_t\otimes\mu_t$. For a fixed pair $z=(\sigma,\tau)$ define
\begin{equation}\label{eq:source}
 a_v(z)=\frac12\sum_{u\sim v}
       \big(A_t(\sigma_v,\sigma_u)-A_t(\tau_v,\tau_u)\big),\qquad
 \sum_v a_v(z)=\HH_t(\sigma)-\HH_t(\tau).
\end{equation}
For fixed $\sigma$, averaging this difference over $\rtau\sim\mu_t$
gives $\HH_t(\sigma)-\mu_t[\HH_t]$. For $A\subseteq V$, write
$\pairmu^{A,z}$ for $\pairmu$ conditioned on agreement with $z$
outside $A$. The two configurations remain independent under this
conditioning. Thus, for any function $h$ of the pair,
\[
 \pairmu^{A,z}=\mu_t^{A,\sigma}\otimes\mu_t^{A,\tau},\qquad
 \pairavg{A}[h]\colon z\longmapsto\pairmu^{A,z}[h].
\]
In particular, if $h(\sigma,\tau)=f(\sigma)$ then $\pairmu^{A,z}[h]=\mu_t^{A,\sigma}[f]$.

Think of $a_v$ as vertex $v$'s contribution to the energy
difference. We redistribute these contributions along the edges of
$G$ without changing their sum. Our aim is to make the conditional
mean of the amount left at $v$ small given the spins of both
configurations outside $B'(v)$.

More precisely, let $\vec E$ contain both orientations of each
edge of $G$. A \emph{current} is a function $\current$ on
$\vec E$ with $\current(v,u)=-\current(u,v)$. The value
$\current(v,u)$ is the net amount sent from $v$ to $u$.
The amount remaining at $v$ is
\begin{equation}\label{eq:divergence}
  b_v=a_v-(\operatorname{div}\current)_v,\qquad
  (\operatorname{div}\current)_v=\sum_{u\sim v}\current(v,u).
\end{equation}
In particular $\sum_v b_v=\HH_t(\sigma)-\HH_t(\tau)$. This current on
$G$ redistributes the terms of the energy. The flow discussed
at the beginning of the subsection moves probability between
configurations.

\newcommand{\decompositionStatement}{%
Assume \MAX, \REC\ and \SUP\ and take $R$ and the schedule
of Theorem~\ref{th:energy}. Whp over $\rG\sim\cG_{n,d}$ the
following holds. Condition on $\rG=G$, fix a scheduled $t$ and
let $\pairmu=\mu_t\otimes\mu_t$. There is an antisymmetric
current $\current=\current(\sigma,\tau)$ on the directed edges of $G$
such that, for $a$ from~\eqref{eq:source} and
$b=a-\operatorname{div}\current$,
\[
   \pairmu\!\left[(\|\current\|_2-C_0\sqrt n)_+
      +\sum_{v\in V}\left|\pairavg{B'(v)}[b_v]\right|\right]
       \le n^{-\omega(1)} .
\]
Here $\|\current\|_2^2=\sum_{vu\in\vec E}\current(v,u)^2$,
$\pairavg{B'(v)}$ conditions on both configurations off $B'(v)$,
and $C_0$ and the error bound are uniform in $G,t$.%
}
We prove the following proposition in \proofloc{prop:decomposition}{Section}{sec:matrix-start}.
\begin{proposition}\label{prop:decomposition}
\decompositionStatement
\end{proposition}

\proofanchor{th:energy}We first deduce Theorem~\ref{th:energy} from
Proposition~\ref{prop:decomposition}.
\begin{proof}
Subtract $f_{\min}$ from $f$. Multiply $\sum_v b_v$ by $f(\sigma)$
and average over $(\rsigma,\rtau)\sim\pairmu$. By conditional expectation,
\[
 \Cov_{\mu_t}(\HH_t,f)
 =\sum_v\pairmu[b_v\nabla_v f(\sigma)]
       +\sum_v\pairmu\big[\pairavg{B'(v)}[b_v]\,f(\sigma)\big].
\]
The second sum is bounded in absolute value by
$n^{-\omega(1)}(f_{\max}-f_{\min})$. For the first sum apply
Cauchy--Schwarz at each pair, observing that
\[
 \|b\|_2\le\|a\|_2+\sqrt d\,\|\current\|_2
      \le C\sqrt n+\sqrt d\,(\|\current\|_2-C_0\sqrt n)_+
\]
since each edge contribution to $a$ is bounded. Use
$\|\nabla f\|_2\le\sqrt n(f_{\max}-f_{\min})$ for the excess.
\end{proof}

In particular, the functions we sought in~\eqref{eq:one-gradient} are
\[
 g_v(\sigma)=\E_{\rtau\sim\mu_t}\!\left[
    b_v(\sigma,\rtau)-\pairmu^{B'(v),(\sigma,\rtau)}[b_v]\right].
\]
Under $\mu_t$ they have conditional mean zero given the spins off $B'(v)$.
The second term in Proposition~\ref{prop:decomposition} bounds the
error in approximating $\HH_t-\mu_t[\HH_t]$ by their sum.

\subsection{How to divide the contribution at a vertex}\label{sec:tree-overview}

To construct the current in Proposition~\ref{prop:decomposition}
we follow one summand of $a_r$ in~\eqref{eq:source}. We first
explain how to send it from $r$ to its neighbours. The same
rule will apply at every later step.

\paragraph{Exchanging the two spins at a vertex.}
An edge contribution $A_t(\sigma_u,\sigma_v)$ need not have mean zero
under $\mu_t$ on a graph with cycles. The difference of its values at $\sigma$
and $\tau$ changes sign when we exchange the two samples.
We will exploit this symmetry locally, by exchanging the
two spins at one vertex.

The pair spin at $v$ is $z_v=(\sigma_v,\tau_v)$. The distribution
$\pairmu=\mu_t\otimes\mu_t$ has vertex weights
$\pairmarg=\spinmarg\otimes\spinmarg$ on $\pairs=[q]^2$ and
interaction $\pairK(a,b)=\matK_t(a_1,b_1)\matK_t(a_2,b_2)$.
Set $\pairP=\matP_t\otimes\matP_t$, so
$\pairP(a,b)=\pairmarg(b)\pairK(a,b)$. On a rooted tree $T$
write $\widehat\pi_T=\mu_{T,t}\otimes\mu_{T,t}$ for the pair broadcast
with root distribution $\pairmarg$ and transition matrix $\pairP$.
Here $\mu_{T,t}$ uses only the edges of $T$ in~\eqref{eq:interp-weights}.
In general $\widehat\pi_T$ differs from the marginal of $\pairmu$ on $T$.

\paragraph{What can we do at one vertex?}
Fix the half difference assigned to $r$ on the edge $e_*=ru$.
Call $r$ the root. Write $w=(v_0,\ldots,v_h)$ for the walk so
far, starting at $v_0=r$ and ending at $v=v_h$. Let $I_w$ be
the input at $v$, initially the assigned half difference. Write
$j_w(e)$ for the contribution we send along $e\ni v$.
Thus if $we$ extends $w$ by the edge $e$, the next input is
$I_{we}=j_w(e)$.

Suppose we visit $v$ for the first time along $v_{h-1}v$. For each
fixed exterior of $v$ we may redistribute the signed mass
$(\pairmu I_w)(z)=\pairmu(z)I_w(z)$ in any way that preserves
its sum over $z_v$. We sum over the old pair spin at $v$ and
redistribute the resulting mass according to $\pairP(z_{v_{h-1}},\cdot)$.
Thus we want
\begin{equation}\label{eq:redistribute}
 \pairmu(z)\sum_{e\ni v}j_w(e)(z)
   =\pairP(z_{v_{h-1}},z_v)\sum_{a\in\pairs}(\pairmu I_w)(z^{v\gets a}),
\end{equation}
where $z^{v\gets a}$ replaces $z_v$ by $a$. At $h=0$ we use
$\pairmarg(z_v)$ instead of $\pairP(z_{v_{h-1}},z_v)$. On a return we
have already summed the old spin, so we simply pass on the
entire input.

Summing~\eqref{eq:redistribute} over $z_v$ shows why this is
useful. Conditioning on the pair spins off $v$, we get
\begin{equation}\label{eq:want}
       \pairavg{\{v\}}\bigg[I_w-\sum_{e\ni v}j_w(e)\bigg]=0 .
\end{equation}
The difference itself is zero on a return. The question is how
to divide the outgoing contribution among the neighbours of $v$.

\paragraph{The signs at a vertex.}
In the mass $\pairmu$ times the initial half difference, the
factor on the distinguished edge $ru$ is
\[
 \rootfactor(a,b)=\tfrac12\pairK(a,b)
       \big(A_t(a_1,b_1)-A_t(a_2,b_2)\big).
\]
Write $\bar b=(b_2,b_1)$ for exchange of a pair spin. Split each
ordinary interaction into
\begin{equation}\label{eq:two-exits}
 \pairK^{\Ev}(a,b)=\frac{\pairK(a,b)+\pairK(a,\bar b)}2,\qquad
 \pairK^{\Od}(a,b)=\frac{\pairK(a,b)-\pairK(a,\bar b)}2.
\end{equation}
Exchange at either end leaves the first factor unchanged and
negates the second. Split $\rootfactor$ in the same way, with
$r$ as first argument. Since $\rootfactor(\bar a,\bar b)
=-\rootfactor(a,b)$, the signs at $r$ are reversed.

Expand the product and mark the set $A$ of edges where we use
the odd part. If $s_v=-1$ denotes exchange at $v$ and $s_v=1$
leaves its spin unchanged, the term for $A$ acquires the sign
\[
                 s_r\prod_{uv\in A}s_u s_v .
\]
Thus we give $r$ one additional marked half-edge. At any vertex
with an odd number of marked half-edges, summing the old spin
gives zero. If the number is even and we arrived along a
marked edge, there is another marked edge along which to leave.

\paragraph{Which edge do we follow?}
At each vertex with an even number of marked half-edges, pair
them uniformly at random, independently over the vertices.
Start by entering $r$ along its additional half-edge. Follow
the partner of each incoming half-edge and stop at the first
vertex with an odd number of marked half-edges. No edge can
be used twice. Such a walk is called a \emph{trail}.

To compute $j_w(e)$, collect the terms for which the walk
starts with $w$ and then takes edge $e$, weighting each term
by the probability of the prescribed pairs under the independent
uniform pairings. In particular $j_w(e)=0$ for an edge already
traversed. Sum over the old pair spins at the vertices of $w$
and distribute the resulting mass according to $\widehat\pi_{T_w}$
on the tree $T_w$ of first visits. This tree contains the root
and each edge by which a vertex was first reached. Dividing the resulting signed mass by $\pairmu$ gives
$j_w(e)$.

Why does this give~\eqref{eq:redistribute}? Terms that stop at
$v$ give zero when we sum the old spin there. All other terms
have a next edge. On a first visit, adding $v$ to the tree
amounts to broadcasting from its parent $v_{h-1}$, exactly as on the
right of~\eqref{eq:redistribute}. On a return the tree is unchanged.

Since $I_{we}=j_w(e)$ and every longer trail has a unique
predecessor, summing the differences in~\eqref{eq:want} up to a given length leaves only
the initial inputs and the final outgoing contributions.
A trail has length at most $|E(G)|$, so no outgoing contributions
remain when we sum over all trails. Grouping trails with the
same tree of first visits gives
\[
  \HH_t(\sigma)-\HH_t(\tau)
    =\sum_T\sum_{w:\,T_w=T}
         \left(I_w-\sum_{e\ni v_h}j_w(e)\right).
\]
Here $T$ ranges over rooted trees in $G$. The inner sum counts
each trail $w=(v_0,\ldots,v_h)$ once for each choice of the
distinguished edge $e_*$ at $v_0$. Section~\ref{sec:trees}
gives the formal argument.

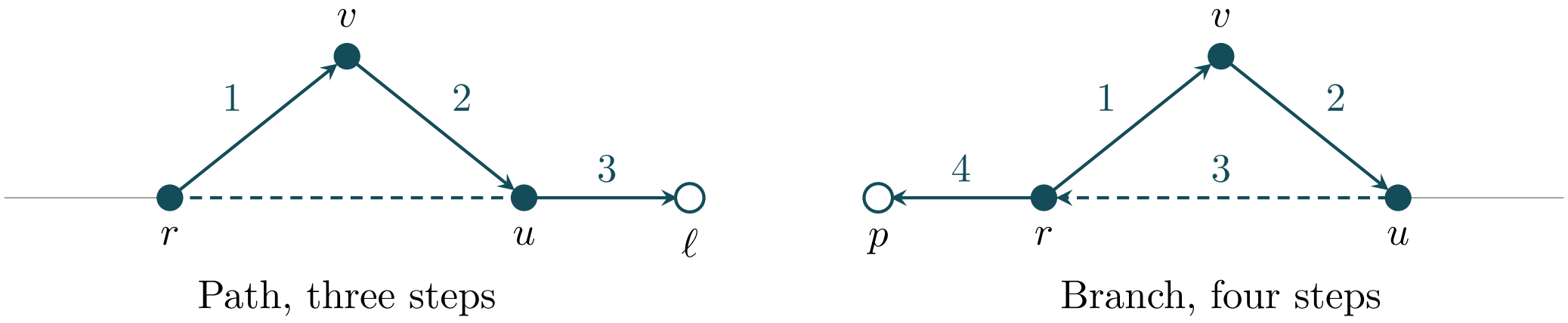
\begin{figure}[ht]
\centering
\begin{tikzpicture}[font=\small,>=stealth,
 a/.style={circle,fill=ink,inner sep=2.35pt},
 b/.style={circle,draw=ink,fill=white,thick,inner sep=2.5pt},
 arr/.style={->,thick,ink,shorten >=3pt,shorten <=2pt}]
\foreach \off/\step in {0/1,7.65/2}{
 \begin{scope}[xshift=\off cm]
 \coordinate (U) at (0,0); \coordinate (V) at (1.55,1.24);
 \coordinate (W) at (3.1,0); \coordinate (R) at (4.55,0);
 \coordinate (P) at (-1.45,0);
 \draw[black!35] (P)--(U) (W)--(R);
 \draw[arr] (U)--node[above left]{$1$}(V);
 \draw[arr] (V)--node[above right]{$2$}(W);
 \ifnum\step=1
   \draw[arr] (W)--node[above]{$3$}(R);
   \draw[ink,thick,densely dashed](U)--(W);
   \node[b,label=below:$\ell$] at(R){};
   \node at(1.55,-.88){Path, three steps};
 \else
   \draw[arr] (U)--node[above]{$4$}(P);
   \draw[arr,densely dashed](W)--node[above]{$3$}(U);
   \node[b,label=below:$p$] at(P){};
   \node at(1.55,-.88){Branch, four steps};
 \fi
 \node[a,label=below:$r$] at(U){};
 \node[a,label=above:$v$] at(V){};
 \node[a,label=below:$u$] at(W){};
 \end{scope}
}
\end{tikzpicture}
\caption{The arrows are numbered in order of traversal. Solid
arrows form the tree of first visits after the last step.
The dashed edge $ru$ is unused on the left and traversed from
$u$ to $r$ on the right. We compute $j_{(r,v,u)}(u\ell)$ on
the left and $j_{(r,v,u,r)}(rp)$ on the right. In each case
the filled vertices form $T_w$. We sum their old spins and
keep the spin at the open vertex fixed.}
\label{fig:join}
\end{figure}

\paragraph{What changes on a graph with cycles?}
Consider the triangle in Figure~\ref{fig:join} with distinguished
edge $ru$. After $r\to v\to u$ we can continue to $\ell$.
We can also return along $ur$ and leave along $rp$. The return
counts as one step and contributes zero to the difference at
$r$. After the step to $p$ the tree of first visits branches at $r$.
There is still only one old spin at each vertex of the triangle.

\paragraph{The weights in the example.}
Keep the spin at the end of the last arrow fixed. Give all
other edges leaving the triangle distinct free endpoints.
Before dividing by $\pairmu$, average their interaction factors
independently over these free spins under $\pairmarg$.
By~\eqref{eq:two-exits},
\[
 \sum_b\pairmarg(b)\pairK^{\Ev}(a,b)=1,\qquad
 \sum_b\pairmarg(b)\pairK^{\Od}(a,b)=0 .
\]
Thus all these other edges must be unmarked.

On the left of Figure~\ref{fig:join}, marking $ru$ would give
three marked half-edges at $r$, so $ru$ is unmarked and each
pair is forced. On the right, the trail uses $ru$. Of the three
pairings at $r$, only one pairs the additional half-edge with $rv$
and $ru$ with $rp$. The respective pairing probabilities are
therefore $1$ and $1/3$.

In both cases the final edge is marked. Its odd factor is the
only one involving the last spin, so averaging that spin under
$\pairmarg$ gives zero. Even on a return we sum over the old
spin at $r$ just once. This distinguishes the construction
from the self-avoiding walk tree~\cite{Weitz}.

\subsection{Where the estimates come from}\label{sec:idea-estimates}

In the triangle example we averaged the other exits over free
endpoints. The graph has interactions beyond those endpoints.
Here is how to recover the calculation approximately.

\paragraph{Averaging a single exit.}
Let $T$ be the tree of first visits. We call the spins that
were summed out on $T$ \emph{auxiliary} and those in the
argument of $j_w(e)$ \emph{actual}. The fresh broadcast supplies
the actual interactions on the tree edges. Dividing by $\pairmu$
leaves reciprocal interactions on the other edges meeting $T$.
For a hard constraint a single such factor can be as large as $n^4$.

Consider an ordinary edge from $u\in T$ to the root $v$ of an
attached tree $H$ of depth $R$ with frontier $F$. Assume that every
edge of $G$ incident to $V(H)\setminus F$ either belongs to $H$ or
is $uv$. Fix the auxiliary and actual pair spins $a,b$ at $u$ and the pair spins $\xi$ on $F$.
Before attaching $uv$, the posterior at $v$ is
$p_\xi(c)=\widehat\pi_H(\rv z_v=c\mid\rv z_F=\xi)$, where the
prior is $\pairmarg$. Under $\pairmu$ on $G$, conditional on
$\rv z_u=b$ and $\rv z_F=\xi$, the probability of $\rv z_v=c$ is
proportional to $p_\xi(c)\pairK(b,c)$. Thus for either numerator
factor $f=\pairK^{\Ev}$ or $f=\pairK^{\Od}$ we have
\[
  \E_{\pairmu}\!\left[\left.\frac{f(a,\rv z_v)}{\pairK(b,\rv z_v)}
         \right|\rv z_u=b,\ \rv z_F=\xi\right]
       =\frac{\sum_c p_\xi(c) f(a,c)}
              {\sum_c p_\xi(c)\pairK(b,c)}.
\]
At $p_\xi=\pairmarg$ this is one for an even edge and zero
for an odd edge, just as in the example. By \REC, for a frontier
sampled under $\widehat\pi_H$, the posterior $p_\xi$ is typically
very close to $\pairmarg$. We need the same estimate when
$\xi=\rv z_F$ for $\rv z\sim\pairmu$ on $G$. It then controls
the ratio above uniformly in $a,b$. Lemma~\ref{lem:pruned}
gives this estimate simultaneously for all the frontiers we use.

\paragraph{Why does the conditional mean remain zero?}
In~\eqref{eq:want} we average the input and the sum of the
outgoing contributions on sets $U^-,U^+$ respectively. If
both sets lie in $B'(v)$, the tower property gives
\[
 \pairavg{B'(v)}\!\left[\pairavg{U^-}[I_w]-\pairavg{U^+}\!\bigg[\sum_{e\ni v}j_w(e)\bigg]\right]
     =\pairavg{B'(v)}\!\left[\pairavg{\{v\}}\!\bigg[I_w-\sum_{e\ni v}j_w(e)\bigg]\right]=0.
\]
Farther away the same components are averaged on both sides.
Their averages commute with $\pairavg{\{v\}}$ by conditional
independence. Thus even for a long trail, the difference has
mean zero given the pair spins outside $B'(v)$. Near chords and exits that
do not lead to separate trees we also average a short distance
along $T$. Section~\ref{sec:projection} verifies the locality
of these changes.

\paragraph{Why average different lengths?}
Consider an internal stretch of a trail away from the
distinguished edge and the proposed departure. Suppose each
vertex is visited only once and all side branches are disjoint
trees whose root posteriors equal the prior. On each traversed
edge of this stretch we use $\pairK^{\Od}$. Summing the old
pair spins with weights $\pairmarg$ propagates the part of a
function that changes sign under exchange. For example, for an
eigenfunction $\psi$ of $\matP_t$ of mean zero under $\spinmarg$ and eigenvalue
$\lambda$, set $D_\psi(a)=\psi(a_2)-\psi(a_1)$. Then
\[
  \sum_b\pairmarg(b)\pairK^{\Od}(a,b)D_\psi(b)
                =\lambda D_\psi(a).
\]
There are $D=d-1$ possible next edges. A spatially constant
coefficient in this direction is multiplied by $D\lambda$ at
each step. By \MAX, $D\lambda<1$ (see~\eqref{eq:path-spectrum}).
The difficulty is that $D\lambda$ can be less than $-1$.
We use the sign
by averaging an idle step of weight $D/d$ and a step along
each available edge of weight $1/d$. The multiplier becomes
\[
                 \frac{D+D\lambda}{d}\ \in [0,1).
\]
Equivalently we send a fraction $1/d$ of each outgoing
contribution, retaining the rest. For example, if $d=3$ and
$\lambda=-0.6$, a full step multiplies the coefficient by $-1.2$.
Sending one third and retaining two thirds changes the multiplier
to $2/3-1.2/3=4/15$. After $m$ such trials the weight for exactly
$h$ moves is $\binom{m}{h}D^{m-h}/d^m$, since there are
$\binom{m}{h}$ choices of the trials at which we move.
Adding the net amounts sent on each edge gives the current
in Proposition~\ref{prop:decomposition}. These weights are used only
in the proof. No change to Algorithm~$\alg$ is needed.

\paragraph{Why sum over the starting vertices?}
Consider an array indexed by directed edges. An entry records
the coefficient with which we arrive along that edge. Summing
over all continuations that do not immediately reverse direction
acts on this array by the nonbacktracking matrix. On constants
its eigenvalue is $D$. On the orthogonal complement its
eigenvalues have modulus at most $\sqrt D+o(1)$ whp, by
Friedman's theorem~\cite{Bordenave} and the relation with the adjacency matrix.
Here the inequality $\sqrt D\,\theta<1$ in \REC\ gives the
contraction. We prove a bound on powers, since the matrix need
not be symmetric. A uniformly small change in the contributions
of the attached trees preserves this bound.

Thus we can fix both the graph and the pair of configurations
once the graph and the tree frontiers satisfy the required
estimates. The constant vector at the start has norm $\sqrt n$.
The matrix estimate bounds the norm of the resulting vector at
all outgoing edges, as needed to bound the current in Proposition~\ref{prop:decomposition}.
In particular, we never have to expand a high power of a sum
over trails. The estimate is deterministic once $G$ and $z$
are fixed. It is important to perform the sum before taking
absolute values.

\paragraph{What about returns?}
If two branches growing off the trail meet, we must average
them together. How can we tell where this happens without
fixing the entire trail? Grow a breadth-first forest from
the visited vertices. An untraversed edge joining two trees gives
a short walk between their roots, leaving and arriving along
edges outside the two turns. We call this a link. An extra
edge within one tree can similarly link a visit to itself.
We also link repeated visits to a vertex, which must use the
same spin.

Each link can be tested from its two visits alone. The difficulty
is ruling out further links. For example, if a link joins two
stretches with separate weights $\Psi_A,\Psi_B$, start with
$\Psi_A\Psi_B$ and add $\Psi_{A\cup B}-\Psi_A\Psi_B$ when
the link is present. Section~\ref{sec:trail-dependence} uses
inclusion--exclusion to make the same calculation for any
number of links. This leaves the intervening moves free to
be summed by matrix multiplication.

Matrix multiplication also counts walks that reuse an edge.
In Section~\ref{sec:exclude-edges} we split the trials into short
blocks. Repeating an edge within a block forces a walk around
the unique cycle in the neighbourhood. Between blocks we count
the stretches they share. A common stretch of $k$ edges gives
$k$ common edges but only $k-1$ common turns, even when the two
walks traverse it in opposite directions.

\paragraph{Organisation.}
Section~\ref{sec:ais} proves Theorem~\ref{th:main} from the energy
estimate. Sections~\ref{sec:trees}--\ref{sec:local} construct and
average the contributions of trails. Sections~\ref{sec:ordinary}
and~\ref{sec:joint} bound their sum, proving
Proposition~\ref{prop:decomposition}. Appendices~\ref{sec:partition}--\ref{app:trail-geometry}
give the partition function estimates, the tree estimates, the
proofs of the applications and the geometric arguments for trails.
Appendix~\ref{app:covariance} shows that the covariance matrix of
spin indicators has bounded operator norm, with exponential decay
between sets of vertices as their distance increases.

\filbreak
\section{Sampling from the energy estimate}\label{sec:ais}

The acceptance test in Step~3 of Algorithm~$\alg$ can discard weight when
$\rW$ is large. We first identify the distribution under which
to estimate this loss. We will use the following bounds on the
normalising constants. We give the proof in
\proofloc{lem:normal}{Appendix}{sec:cycle-conditioning}.

\begin{lemma}\label{lem:normal}
\normalStatement
\end{lemma}

\subsection{The forward and reverse trajectories}

Fix a graph $G=(V,E)$ satisfying Theorem~\ref{th:energy} and
Lemma~\ref{lem:normal}. Write $\mu^{(j)}=\mu_{G,t_j}$ for the
equilibrium distribution at step $j$ and $Q_j=\matQ_{t_j}$ for
the update at that step. For $0\le m\le N$ define the forward
and reverse distributions on trajectories $(\sigma_m,\ldots,\sigma_N)$ by
\begin{align*}
 F_m(\sigma_m,\ldots,\sigma_N)
   &=\mu^{(m)}(\sigma_m)\prod_{j=m+1}^N Q_j(\sigma_{j-1},\sigma_j),\\
 F_m^\leftarrow(\sigma_m,\ldots,\sigma_N)
   &=\mu^{(N)}(\sigma_N)\prod_{j=m+1}^N Q_j(\sigma_j,\sigma_{j-1}).
\end{align*}
Thus $F=F_0$ is the distribution of one trial before acceptance.
The reverse run $F^\leftarrow=F_0^\leftarrow$ starts at
$\rsigma_N\sim\mu^{(N)}$ and applies the updates in reverse order.
Its suffix $(\rsigma_m,\ldots,\rsigma_N)$ has distribution $F_m^\leftarrow$.
In the forward direction $F_m$ starts afresh at $\rsigma_m\sim\mu^{(m)}$,
so it need not be the distribution of the suffix under $F$.

For $1\le j\le N$ define $\delta_j(\sigma)=
\log(\mu^{(j)}(\sigma)/\mu^{(j-1)}(\sigma))$ and set
\[
                     \rS_m=\sum_{j=m+1}^N\delta_j(\rsigma_{j-1})
                          \quad (0\le m\le N).
\]
Detailed balance for each $Q_j$ gives
the annealed importance sampling identity~\cite{Neal}
\begin{equation}\label{eq:ais-ratio}
 \frac{dF^\leftarrow_m}{dF_m}=\emm^{\rS_m},
 \qquad \frac{dF^\leftarrow}{dF}=\frac{\emm^{\rW}}{Z_G(t_N)}.
\end{equation}
Indeed, on trajectories of positive probability the ratio of the
reverse to the forward transition probability at step $j$ is
$\mu^{(j)}(\rsigma_{j-1})/\mu^{(j)}(\rsigma_j)$, and
$\rS_0=\rW-\log Z_G(t_N)$.

In particular, for each $\sigma\in[q]^V$ the forward weight is
\[
 \E_F[\emm^{\rW}\one_{\{\rsigma_N=\sigma\}}]
 =Z_G(t_N)\mu^{(N)}(\sigma)=w_{G,t_N}(\sigma).
\]
To control truncation in Step~3 we will bound
$F^\leftarrow(\rS_0\ge1)$ by $n^{-\omega(1)}$.

\subsection{The effect of a single update}

We estimate a truncated exponential moment of $\rS_m$ under $F_m$. A step from
$j-1$ to $j$ contributes a factor
$\emm^{\lambda\delta_j(\rsigma_{j-1})}$ before the update, so we
define
\[
 K_j f=\emm^{\lambda\delta_j}Q_j f,\qquad
 \|f\|_{2,j}^2=\mu^{(j)}[f^2].
\]
We will apply the energy estimate to $(Q_j f)^2$. The reason for
the square is that the update decreases the squared norm by at
least the Dirichlet form. We use this decrease to pay for the
first-order change of the distribution.

Let $b_n=n^{-\omega(1)}$ be a positive uniform upper bound on the
error coefficient in Theorem~\ref{th:energy}. Choose $\lambda$ with
$\lambda/L\to\infty$, $\lambda=o(L^2)$ and
$b_n\emm^{4\lambda}=n^{-\omega(1)}$, for example
$\lambda=\min\{L^{3/2},\frac18\log(1/b_n)\}$.
The choice is only for the proof. Set $h=2L/N$.

\begin{lemma}\label{lem:tilt}
There is a constant $C$ depending only on $d$ and the model such
that for all sufficiently large $n$, each $1\le j\le N$ and every
$f:[q]^V\to\mathbb R$,
\[
 \|K_j f\|_{2,j-1}^2
 \le (1+C\lambda^2 h^2 n^2 )\|f\|_{2,j}^2
       +C\lambda h b_n\|f\|_\infty^2 .
\]
\end{lemma}
\begin{proof}
Fix $j$ and set $\mu=\mu^{(j)}$, $g=Q_j f$ and
$\calE(g)=\mu[g(g-Q_jg)]$. Recall from~\eqref{eq:local-gradient}
that $\nabla_v g=g-\mu^{B'(v),\missingarg}[g]$. Since
$Q_j f=n^{-1}\sum_v\mu^{B'(v),\missingarg}[f]$, the operator
$Q_j$ is an average of orthogonal
projections in $L^2(\mu)$, so its spectrum is in $[0,1]$. Thus
by~\eqref{eq:gradient-dirichlet} and the spectral theorem,
\begin{equation}\label{eq:dissipate}
 n\calE(g)=\sum_v\mu[(\nabla_v g)^2],\qquad
 \mu[g^2]+\calE(g)\le\mu[f^2],
\end{equation}
where the inequality follows from $s^2(2-s)\le1$ on $[0,1]$.
To estimate the gradient of the square, define
$D_v(\sigma)=\mu^{B'(v),\sigma}[(g-g(\sigma))^2]$, the expected squared
change of $g$ starting from $\sigma$ when we update at $v$. Then
\[
 \nabla_v(g^2)=2g\nabla_v g-D_v,\qquad
 \sum_v\mu[D_v]=2n\calE(g).
\]
Use the triangle inequality, $\|(D_v)_v\|_2\le\sum_v D_v$
and Cauchy--Schwarz to obtain
\begin{align*}
 |\Cov_\mu(\HH_{t_j},g^2)|
 &\le C\sqrt n\,\mu\!\left[\left(\sum_v(\nabla_v(g^2))^2\right)^{1/2}\right]
       + b_n\|f\|_\infty^2\\
 &\le 2Cn\|g\|_{2,j}\sqrt{\calE(g)}
       +2Cn^{3/2}\calE(g)+b_n\|f\|_\infty^2 .
\end{align*}

Entrywise $\matK_{t_{j-1}}/\matK_{t_j}=1+(\emm^h-1)A_{t_j}$.
The log of the unnormalised ratio is therefore
$h\HH_{t_j}+O(nh^2)$. Taking the log of the $\mu$-mean of the
ratio gives $h\mu[\HH_{t_j}]+O(n^2h^2)$, since $nh=o(1)$. Thus
\[
 \delta_j=-h(\HH_{t_j}-\mu[\HH_{t_j}])+O(n^2h^2),
 \qquad \|\delta_j\|_\infty=O(nh).
\]
Using $\mu^{(j-1)}=\emm^{-\delta_j}\mu^{(j)}$ and expanding the
exponential now gives
\[
 \|K_j f\|_{2,j-1}^2
 =\mu[\emm^{(2\lambda-1)\delta_j}g^2]
 \le (1+O(\lambda^2 h^2 n^2))\mu[g^2]
       +2\lambda h|\Cov_\mu(\HH_{t_j},g^2)|.
\]
The term with $\sqrt{\calE(g)}$ costs at most
$\calE(g)/2+O(\lambda^2h^2 n^2)\mu[g^2]$ by completing the
square. The other term with $\calE(g)$ costs at most
$\calE(g)/2$, since $\lambda h n^{3/2}=o(1)$.
Apply~\eqref{eq:dissipate}.
\end{proof}

\subsection{The upper tail under the reverse distribution}

Under $F^\leftarrow$ read the trajectory backwards, starting with $\rS_N=0$.
If $\rS_0\ge1$, the first suffix sum to reach or exceed one
lies in $[1,2]$, since each increment is $o(1)$. To bound the
probability of such a crossing we need only consider suffixes
on which $\rS_k\le2$ throughout.
This keeps the additive error in Lemma~\ref{lem:tilt} small.

\begin{lemma}\label{lem:ais-tail}
Suppose the conclusion of Theorem~\ref{th:energy} holds at all
scheduled temperatures on $G$. For the reverse run defined above,
$F^\leftarrow(\rW\ge\log Z_G(t_N)+1)\le n^{-\omega(1)}$.
\end{lemma}
\begin{proof}
For each $0\le m\le N$ define
\[
 f_m(\sigma)=\E_{F_m}\!\left[\emm^{\lambda\rS_m}
        \one_{\{\max_{m\le k\le N}\rS_k\le2\}}\mid\rsigma_m=\sigma\right].
\]
Then $f_N=1$, $0\le f_m\le\emm^{2\lambda}$, and omitting just
the restriction $\rS_m\le2$ gives $f_m\le K_{m+1}f_{m+1}$
for $m<N$. Iterating Lemma~\ref{lem:tilt} gives, uniformly in $m$,
\[
 \|f_m\|_{2,m}^2
 \le \exp(CN\lambda^2 h^2 n^2)
       (1+CN\lambda h b_n\emm^{4\lambda})
 \le \exp(o(\lambda)).
\]
Indeed $N\lambda^2 h^2 n^2=O(\lambda^2/L^2)=o(\lambda)$.

If $\rS_0\ge1$, let $m$ be the largest index with $\rS_m\ge1$.
As $\rS_N=0$ and $\|\delta_j\|_\infty=o(1)$, the maximum over
$k\ge m$ is at most two. Hence
\[
 \{\rS_0\ge1\}\subseteq\bigcup_{m=0}^{N-1}E_m,\qquad
 E_m=\{\rS_m\ge1,\ \max_{m\le k\le N}\rS_k\le2\}.
\]
Each $E_m$ depends only on the suffix $(\rsigma_m,\ldots,\rsigma_N)$.
On $E_m$ we have $\emm^{\rS_m}\le\emm^{1-\lambda}\emm^{\lambda\rS_m}$,
so~\eqref{eq:ais-ratio} gives
\[
 F_m^\leftarrow(E_m)=\E_{F_m}[\emm^{\rS_m}\one_{E_m}]
             \le\emm^{1-\lambda}\mu^{(m)}[f_m].
\]
By the union bound and Cauchy--Schwarz,
\[
 F^\leftarrow(\rS_0\ge1)
 \le\emm^{1-\lambda}\sum_{m=0}^{N-1}\|f_m\|_{2,m}
 \le N\exp(1-\lambda+o(\lambda))=n^{-\omega(1)} .
\]
\end{proof}

\subsection{The output distribution and running time}\label{sec:ais-output}

We are now ready to prove
Theorem~\ref{th:main}. Recall that $F$ is the distribution of one
forward run and $F^\leftarrow$ that of the reverse run.

\again{Theorem}{th:main}{\statethmain}

\begin{proof}
Fix an integer $\kappa\ge\kappa_0$ as in Theorem~\ref{th:energy}.
For all sufficiently large $n$ we have $\kappa\le\lceil\log L\rceil$.
By Lemma~\ref{lem:sparse}, Theorem~\ref{th:energy} and
Lemma~\ref{lem:normal}, whp over $\rG\sim\cG_{n,d}$ the ball check
succeeds and the energy and partition function estimates hold.
Condition on $\rG=G$ with these properties. We analyse one trial
of Algorithm~$\alg$, first ignoring the truncation in Step~3.

\paragraph{The weight of each output.}
Write
\[
 C=\log L=\log\log n,\qquad r_{\rm end}(\sigma)=
 \frac{w_{G,1}(\sigma)}{w_{G,t_N}(\sigma)},\qquad
 \rU=\frac{\emm^{\rW}r_{\rm end}(\rsigma_N)}{C}.
\]
The final ratio changes the forward weight of each
$\sigma\in[q]^V$ from $w_{G,t_N}(\sigma)$ to $w_{G,1}(\sigma)$.
Indeed, by~\eqref{eq:ais-ratio},
\[
 \E_F\!\left[\rU\one_{\{\rsigma_N=\sigma\}}\right]
 =\frac{r_{\rm end}(\sigma)}C Z_G(t_N)F^\leftarrow(\rsigma_N=\sigma)
 =\frac{w_{G,1}(\sigma)}{C}.
\]
These weights sum to $p_*=Z_G(1)/C$ and normalise to $\mu_G$.

\paragraph{The loss from truncation.}
Step~3 accepts with probability $\min\{1,\rU\}$. We chose $C$ so
that truncation can occur only on the upper tail estimated in
Lemma~\ref{lem:ais-tail}. To see this, every edge factor satisfies
$\matK_{t_N}(i,j)\ge t_N\matK_{ij}$, so
$r_{\rm end}(\sigma)\le t_N^{-dn/2}\le\emm$ for all sufficiently large $n$.
Since $Z_G(t_N)\le C/\emm^2$ by Lemma~\ref{lem:normal}, we have
\[
 \rU>1\quad\Longrightarrow\quad
 \emm^{\rW}> C/\emm\ge\emm Z_G(t_N).
\]
Let $\mathcal B=\{\rW>\log Z_G(t_N)+1\}$. The total weight
discarded is therefore
\[
 \Delta=\E_F[(\rU-1)_+]
 \le \frac{\emm}{C}\E_F[\emm^{\rW}\one_{\mathcal B}]
 =\frac{\emm Z_G(t_N)}{C}F^\leftarrow(\mathcal B)
 \le n^{-\omega(1)},
\]
where we used~\eqref{eq:ais-ratio} and Lemma~\ref{lem:ais-tail}.

\paragraph{Accuracy and success probability.}
By Lemma~\ref{lem:normal}, $p_*\ge 1/(\log L)^2$.
Thus a trial succeeds with probability $p=p_*-\Delta\ge p_*/2$.
Let $\mu_{\rm acc}$ be the distribution of $\rsigma_N$ conditional
on acceptance in this trial. For each $\sigma\in[q]^V$,
\[
 p\mu_{\rm acc}(\sigma)
 =\E_F[\min\{1,\rU\}\one_{\{\rsigma_N=\sigma\}}]
 \le \E_F[\rU\one_{\{\rsigma_N=\sigma\}}]=p_*\mu_G(\sigma).
\]
Hence $\mu_G$ is a mixture with weight $p/p_*$ on $\mu_{\rm acc}$, and
\[
 \|\mu_{\rm acc}-\mu_G\|_{\TV}\le 1-p/p_*=\Delta/p_*=n^{-\omega(1)} .
\]
By independence, conditional on at least one trial succeeding, the first
accepted output also has distribution $\mu_{\rm acc}$. The probability that
all $\lceil L^2\rceil$ trials fail is at most
$\exp(-pL^2)=n^{-\omega(1)}$. This bounds the additional error
from returning a fixed configuration on failure.

For hard constraints one can also repeat until acceptance. On these
graphs this returns a positive-weight configuration almost surely
and has the same running time bound in expectation.

\paragraph{Running time.}
Let $B=d^{R'+3}=n^{o(1)}$, an upper bound on the number of half-edges
incident to a ball. Breadth-first search checks the balls in
$O(nB)$ operations. Given the current configuration $\sigma$ and the
vertex $v$ chosen uniformly from $V$ at step $j$, we sample the new
configuration from $\mu_{G,t_j}^{B'(v),\sigma}$. The ball $B'(v)$
is a tree or contains one cycle. Incorporate the interactions with
the fixed exterior spins into the vertex weights. On a tree, compute
subtree weights from the leaves
upwards and sample from the root downwards. For one cycle, first
condition on the spin of a cycle vertex and run the same recursion
on the remaining forest for each possible value of that spin.
Sample the spin with probabilities proportional to its vertex
weight times the corresponding forest partition function, then
sample the forest conditionally. This takes $O_d(q^3 B)$ operations per update. Maintain
the edge counts for each unordered spin pair, changing only counts
on edges meeting the updated ball. The counts give each log weight
increment in $O(q^2)$ operations. The final test takes $O_d(n)$
operations per trial.
There are at most $\lceil L^2\rceil N$ updates. For fixed
$\kappa$ we have $B=O_d(L^{10\kappa\log d})$, so the total
running time is $n^2(\log n)^{O(1)}$. For the alternative choice
$\kappa=\lceil\log L\rceil$, the same proof applies since
Theorem~\ref{th:energy} allows this choice. Now
$B=\exp(O_d((\log L)^2))=n^{o(1)}$, giving time $n^{2+o(1)}$.
\end{proof}

\section{A decomposition indexed by trails}\label{sec:trees}

Fix a simple $d$-regular graph $G=(V,E)$ and $0\le t\le t_N$. Write
$z=(\sigma,\tau)$ and $z_v=(\sigma_v,\tau_v)$. Recall
\[
  \pairmu=\mu_t\otimes\mu_t,\qquad
  \pairs=[q]^2,\qquad \pairmarg=\spinmarg\otimes\spinmarg,\qquad
  \pairK=\matK_t\otimes\matK_t,\qquad
  \pairP(a,b)=\pairmarg(b)\pairK(a,b).
\]
Recall that $\pairavg{U}[g]$ is the conditional mean of $g$ under
$\pairmu$ given the pair spins outside $U$.
We write $\pairmu g$
for the signed mass $(\pairmu g)(z)=\pairmu(z)g(z)$ and
$\pairmu[g]$ for its total mass.

The question is how to decompose the energy difference on a fixed
graph. We will pair edges at each vertex and follow a single trail.
On a first visit to a vertex, we replace its spin using the edge by
which we arrived. On a return we simply continue along the paired
edge. The trail stops at a vertex where the
remaining term vanishes by symmetry.

\subsection{Pairing the odd edges}\label{sec:choice}

Fix a root $r$ and a distinguished edge $e_*=ru$.
Assign half the difference on $e_*$ to $r$. Multiplying by the
pair interaction gives
\begin{equation}\label{eq:root-pair}
 \rootfactor(a,b)=\tfrac12\pairK(a,b)
           \big(A_t(a_1,b_1)-A_t(a_2,b_2)\big)
       =\tfrac{1-t}{2}\big(\matK_{a_2b_2}-\matK_{a_1b_1}\big).
\end{equation}
Set $k_{e_*}=\rootfactor$ with $r$ as first argument and
$k_e=\pairK$ on all other edges, in either order.
For a pair spin $b=(b_1,b_2)$ let $\bar b=(b_2,b_1)$. Define
\begin{equation}\label{eq:edge-family}
 K_e^{\Ev}(a,b)=\frac{k_e(a,b)+k_e(a,\bar b)}2,\qquad
 K_e^{\Od}(a,b)=\frac{k_e(a,b)-k_e(a,\bar b)}2.
\end{equation}
On ordinary edges these factors, written $\pairK^{\Ev}$ and
$\pairK^{\Od}$, are respectively even and odd under exchange at
either endpoint. On $e_*$ the parity at the root is reversed
since $\rootfactor(\bar a,\bar b)=-\rootfactor(a,b)$.

Expand the product of all $k_e$ using
$k_e=K_e^{\Ev}+K_e^{\Od}$. For a set $A\subseteq E$ of edges
on which we use the odd part, define the signed mass
\begin{equation}\label{eq:odd-mass}
 m_A(z)=\frac{\prod_{v\in V}\pairmarg(z_v)}{Z_G(t)^2}
            \prod_{e\in A}K_e^{\Od}(z)
            \prod_{e\in E\setminus A}K_e^{\Ev}(z).
\end{equation}
Here an edge factor at $z$ uses the spins at its endpoints.
At a vertex $v$, exchanging the coordinates of $z_v$ multiplies
$m_A(z)$ by $(-1)^{d_v(A)}$, where
\begin{equation}\label{eq:parity}
                d_v(A)=\deg_A(v)+\one_{\{v=r\}}.
\end{equation}
Thus whenever $d_v(A)$ is odd the sum of $m_A$ over $z_v$ is
zero for every assignment of the other spins.

\paragraph{The pairing rule.}
Give $r$ one additional half-edge, so that the number of
half-edges at $v$ in $A$, including this extra one, is $d_v(A)$.
\begin{enumerate}
\item At each vertex $v$ with $d_v(A)$ even, choose a perfect
matching of its $d_v(A)$ half-edges uniformly at random, independently
over these vertices. Leave all half-edges at vertices with $d_v(A)$ odd unpaired.
\item Enter $r$ along the additional half-edge. Whenever we
arrive at a vertex, leave along the edge paired to the incoming
half-edge. Stop if the incoming half-edge is unpaired.
\end{enumerate}
At an arrival along a previously unused edge, every half-edge
used on an earlier visit to this vertex belongs to a pair
already followed. Thus if the incoming half-edge is paired its
partner is unused. Induction gives a walk using each edge at most once,
called a \emph{trail}. Since the graph is finite, it stops at
a vertex of odd $d_v(A)$.
These random choices occur only in the proof.

\begin{definition}\label{def:trees}
Let $\treeset$ consist of trails $w=(v_0,\ldots,v_h)$ of $h$
edges in $G$, including a choice of distinguished edge $e_*$
at the root $r=v_0$. The distinguished edge need not be traversed.
Write $E(w)$ for the traversed edges and $v=v_h$ for the endpoint.
For this root, distinguished edge and fixed $A\subseteq E$, let
$\chi_w(A)$ be the probability, over the independent uniform
matchings above, that the resulting trail begins with $w$. Define
\begin{equation}\label{eq:trail-mass}
                    m_w=\sum_{A\subseteq E}\chi_w(A)m_A .
\end{equation}
For $h=0$ we have $\chi_w(A)=1$, including when we stop at $r$.
\end{definition}

An extension $we$ appends to $w$ one unused edge $e$ at $v$.
For $e\ni v$ already in $E(w)$ set $\chi_{we}(A)=0$ and $m_{we}=0$.

\subsection{The contribution of one step}\label{sec:one-step}

For $w=(v_0,\ldots,v_h)\in\treeset$ define its
\emph{first-entrance tree} $T_w$ to consist of the root $v_0$
and the edge $v_{j-1}v_j$ for every $j\ge1$ with
$v_j\notin\{v_0,\ldots,v_{j-1}\}$. Thus $T_w$ spans all
vertices visited by $w$. We identify a tree with its vertex set
in subscripts and set operations.

For a rooted tree $T$ in $G$, recall that
$\widehat\pi_T=\mu_{T,t}\otimes\mu_{T,t}$ is the pair broadcast
on $T$ with root distribution $\pairmarg$ and transition matrix
$\pairP$. For a signed mass $m$ on $\pairs^V$, set
\begin{equation}\label{eq:replace}
 \begin{split}
  \widehat\pi_T(z_T)&=\prod_{v\in T}\pairmarg(z_v)
                   \prod_{uv\in E(T)}\pairK(z_u,z_v),\\
  (\broadcast_Tm)(z)&=\widehat\pi_T(z_T)
              \sum_{a\in\pairs^T}m(a,z_{V\setminus T}).
 \end{split}
\end{equation}
This operation keeps the marginal off $T$ and replaces the spins
on $T$ by an independent sample from $\widehat\pi_T$.

\begin{definition}\label{def:coefficient}
For $w=(v_0,\ldots,v_h)\in\treeset$ with endpoint $v=v_h$,
define the contribution sent along $e\ni v$ by
\begin{equation}\label{eq:inout}
              \pairmu j_w(e)=\broadcast_{T_w}m_{we}.
\end{equation}
In particular $j_w(e)=0$ if $e\in E(w)$. For $h\ge1$ the input
at $w$ is $I_w=j_{w'}(v_{h-1}v_h)$, where
$w'=(v_0,\ldots,v_{h-1})$ has the same distinguished edge.
For $h=0$ and $e_*=ru$ the input is
\begin{equation}\label{eq:star}
    I_w=\tfrac12\big(A_t(\sigma_r,\sigma_u)-A_t(\tau_r,\tau_u)\big).
\end{equation}
\end{definition}
At $h=0$ we have $\pairmu I_w=m_w$, since summing
\eqref{eq:odd-mass} over $A$ restores all $k_e$ and we can
use~\eqref{eq:root-pair}. Summing~\eqref{eq:star} over $r,e_*$
gives $\HH_t(\sigma)-\HH_t(\tau)$.

\begin{lemma}\label{lem:identities}
For every $w=(v_0,\ldots,v_h)\in\treeset$ with endpoint $v=v_h$,
\begin{equation}\label{eq:one-zero}
       \pairavg{\{v\}}\bigg[I_w-\sum_{e\ni v}j_w(e)\bigg]=0 .
\end{equation}
If $v\in\{v_0,\ldots,v_{h-1}\}$, the difference itself is zero.
\end{lemma}
\begin{proof}
Set $T=T_w$. In $m_w-\sum_{e\ni v}m_{we}$ only the terms
for which the trail stops at $v$ remain. Indeed, if $d_v(A)$
is even, $\chi_w(A)=\sum_{e\ni v}\chi_{we}(A)$. Every remaining
term is odd under exchange at $v$ by~\eqref{eq:parity}, so it
vanishes on summing over $z_v$. Since $v\in T$, we obtain
\[
 \pairmu\sum_{e\ni v}j_w(e)
    =\broadcast_T\sum_{e\ni v}m_{we}=\broadcast_Tm_w.
\]
For $h\ge1$ the incoming mass is
$\pairmu I_w=\broadcast_{T_{w'}}m_w$. On a return $T_{w'}=T$,
so the two masses agree. On a first visit, $T$ adds the leaf
$v$ to $T_{w'}$, so
$\widehat\pi_T(z_T)=\widehat\pi_{T_{w'}}(z_{T_{w'}})
\pairP(z_{v_{h-1}},z_v)$. This gives~\eqref{eq:redistribute}
and hence equality of the two marginals off $v$. The same holds at $h=0$ since
$\pairmu I_w=m_w$ and the new root spin has distribution $\pairmarg$.
This proves~\eqref{eq:one-zero}.
\end{proof}

\subsection{The local factors}\label{sec:static}

We now compute $j_w(e)$ using only edges meeting $T=T_w$.
Write $E^*(T)$ for these edges, $\chord_T=E(G[T])\setminus E(T)$
for the \emph{chords} of $T$ and $\partial T$ for the \emph{exits},
edges with just one endpoint in $T$.

Fix $w=(v_0,\ldots,v_h)\in\treeset$ and an unused edge $e$
at $v_h$. For $u\in T$ set $\ell_u=|\{0\le j\le h:v_j=u\}|$.
This counts the departures from $u$ in $we$, including the
departure along $e$ at $v_h$. For $A\supseteq E(w)\cup\{e\}$
the pairing rule gives
\begin{equation}\label{eq:pair-weight}
 \chi_{we}(A)=\prod_{u\in T}p\big(d_u(A),\ell_u\big),\qquad
 p(b,\ell)=
 \begin{cases}
   \displaystyle\prod_{j=1}^{\ell}\frac1{b-2j+1}
                              & b\text{ even and } b\ge2\ell,\\[4pt]
   0 & \text{otherwise}.
 \end{cases}
\end{equation}
Indeed each departure at $u$ prescribes one pair. The pairs
are disjoint since no edge is used twice. On exposing them
successively, the number of possible partners decreases by
two each time. We prescribe no departure after traversing $e$.
If $A$ omits any edge of $we$ then $\chi_{we}(A)=0$.

Consequently only $A\cap E^*(T)$ matters. Summing over
the choices outside $E^*(T)$ in~\eqref{eq:trail-mass} restores
the ordinary interactions there. For an edge $e'\in E^*(T)$ define
\begin{equation}\label{eq:table-factors}
 f_{e'}=f_{e'}(A)=
 \begin{cases}
 K_{e'}^{\Od} & e'\in A,\\
 K_{e'}^{\Ev} & e'\notin A.
 \end{cases}
\end{equation}
We suppress the dependence of the edge factors on $A$.
In every product we use the root as the first argument of
$f_{e_*}$, including when $e_*$ is a chord.
For a set $B$ of edges write $\pairK_B(z)=\prod_{ux\in B}\pairK(z_u,z_x)$.

\begin{lemma}\label{lem:factors}
For $w\in\treeset$ with endpoint $v$ and an unused edge $e\ni v$
set $T=T_w$. Sample the auxiliary pair spins
$\sroot=(\sroot_u)_{u\in T}\sim\pairmarg^{\otimes T}$.
With $f_{ux}$ from~\eqref{eq:table-factors} and the sum over
$E(w)\cup\{e\}\subseteq A\subseteq E^*(T)$, we have
\begin{equation}\label{eq:density}
 j_w(e)(z)=
 \frac{\displaystyle\sum_A\chi_{we}(A)\,
 \E_{\sroot}\left[
   \prod_{ux\in E(G[T])}f_{ux}(\sroot_u,\sroot_x)
   \prod_{ux\in\partial T,\ u\in T}f_{ux}(\sroot_u,z_x)\right]}
      {\pairK_{\chord_T\cup\partial T}(z)} .
\end{equation}
\end{lemma}
\begin{proof}
Use~\eqref{eq:replace} in~\eqref{eq:inout}. Every edge disjoint
from $T$ has its original pair interaction, so it cancels on
dividing by $\pairmu$. The tree interactions of $\widehat\pi_T$ cancel
as well. The remaining vertex weights of the old pair spins give
the expectation under $\pairmarg^{\otimes T}$.
\end{proof}

\begin{lemma}\label{lem:order}
Let $T=T_w$ be the first-entrance tree of a trail $w$ with
root $r$ and endpoint $v$. Only $r,v$ can have degree one in
$G[T]$. Each return in $w$ uses a different chord of $T$.
\end{lemma}
\begin{proof}
At every vertex other than $r,v$ the trail enters and leaves
along distinct edges. Every return uses an edge outside $T$
with both ends in $T$, and no edge is used twice.
\end{proof}

\section{Averaging the contributions of a trail}\label{sec:transfer}

\subsection{From individual departures to the current}\label{sec:stages}

The reciprocal interactions in~\eqref{eq:density} can be as large
as $n^4$. For each tree $T$ we will average the pair spins on a
set $U_T$ under $\pairmu$ conditional on the spins off $U_T$ to
control these factors. For a trail $w$ let $T_w$ be the
tree of first visits. Recall that $j_w(e)$ is the contribution
sent along $e$ at the endpoint of $w$, with value zero if $e$
has already been taken. Define
\begin{equation}\label{eq:projected}
 \flowcoef{w}{e}=\pairavg{U_{T_w}}[j_w(e)],\qquad
 \bar I_w=\pairavg{U_{T_{w'}}}[I_w],
\end{equation}
where $w'$ drops the last vertex of $w$. For a singleton the
previous tree and its averaging set are empty, so the input is
unchanged. Otherwise, if the last edge of $w$ is $e'$, then
$\bar I_w=\flowcoef{w'}{e'}$.

Let $D=d-1$. For $\rv X_m\sim\mathrm{Bin}(m,1/d)$ write
$p_m(h)=\Prb(\rv X_m=h)=\binom{m}{h}D^{m-h}/d^m$ for $0\le h\le m$
and $p_m(h)=0$ otherwise. Thus $h$ counts successes in $m$
independent trials, each with success probability $1/d$. For each
directed edge $vu$ set
\begin{equation}\label{eq:averaged-sums}
 c_m(v,u)=\sum_{h=0}^m p_m(h)
         \sum_{\substack{w=(v_0,\ldots,v_h)\in\treeset\\v_h=v}}
                    \flowcoef{w}{vu}.
\end{equation}
Here $h$ counts all traversed edges, including returns. Each
trail includes the choice of distinguished edge at its root.
The weights are used only in the proof.

For $c$ on $\vec E$ write $(\outgoing c)_v=\sum_{u\sim v}c(v,u)$
and $(\incoming c)_v=\sum_{u\sim v}c(u,v)$. Fix a positive integer
$M$. We send a fraction $1/d$ of the amount available at each
trial and retain the rest. Thus the net current is
\begin{equation}\label{eq:g-flow}
 \current(v,u)=\frac1d\sum_{m=0}^{M-1}\big(c_m(v,u)-c_m(u,v)\big).
\end{equation}

\begin{lemma}\label{lem:telescope}
Recall that $B'(v)=B_{R'}(v)$ is the update ball at $v$.
Suppose that for every trail $w$ of length at most $M$ ending
at $v$,
\begin{equation}\label{eq:centred-projection}
 \pairavg{B'(v)}\left[\bar I_w-\sum_{u\sim v}\flowcoef{w}{vu}\right]=0.
\end{equation}
Let $a$ be as in~\eqref{eq:source} and take $c_m,\current$ from
\eqref{eq:averaged-sums} and~\eqref{eq:g-flow}. Then, for each
vertex $v$,
\begin{equation}\label{eq:net-current}
 \pairavg{B'(v)}[a_v-(\operatorname{div}\current)_v]
                 =\pairavg{B'(v)}[(\outgoing c_M)_v].
\end{equation}
\end{lemma}
\begin{proof}
At $h=0$ the inputs sum to $a_v$ by~\eqref{eq:star}. Hence
$\pairavg{B'(v)}[(\outgoing c_0)_v]=\pairavg{B'(v)}[a_v]$.
In the next trial the amount at $v$ is unchanged with weight
$D/d$. With weight $1/d$ we extend each trail by an edge.
Every extension has a unique prefix and receives its last
departure as input. Thus the new inputs at $v$ sum to
$(\incoming c_m)_v$.
By~\eqref{eq:centred-projection} the new departures have the
same sum after conditioning. Since
$d p_{m+1}(h)=D p_m(h)+p_m(h-1)$, we obtain
\[
 \pairavg{B'(v)}[(\outgoing c_{m+1})_v]
  =\pairavg{B'(v)}\!\left[\frac Dd(\outgoing c_m)_v+
                                   \frac1d(\incoming c_m)_v\right].
\]
Subtract $\pairavg{B'(v)}[(\outgoing c_m)_v]$ from both sides
and sum over $0\le m<M$. By~\eqref{eq:g-flow} the right side
sums to $-\pairavg{B'(v)}[(\operatorname{div}\current)_v]$,
as required.
\end{proof}

\paragraph{A criterion for the averaging sets.}
The input at $v$ was averaged on the set for the previous tree,
whereas the departures use the set for the current tree.
To prove~\eqref{eq:centred-projection} we will show that the
components affected by this change lie inside $B'(v)$.

\begin{lemma}\label{lem:criterion}
Let $v\in V$ and let $h^-,h^+$ be functions of the
pair spins satisfying $\pairavg{\{v\}}[h^--h^+]=0$.
Suppose that every connected component of $G[U^-\cup U^+]$
meeting $U^-\triangle U^+$ or $B_1(v)$ is contained in $B'(v)$.
Then
\[
            \pairavg{B'(v)}\big[\pairavg{U^-}[h^-] - \pairavg{U^+}[h^+]\big]=0.
\]
\end{lemma}
\begin{proof}
We write $\pairavg{A}\pairavg{C}$ for the composition of the two
averaging operators, applying $\pairavg{C}$ first.
For disjoint $A,C$ with no edge between them, the conditional
distribution $\pairmu^{A\cup C,z}$ factors over $A$ and $C$ for
every exterior $z_{V\setminus(A\cup C)}$. Thus
$\pairavg{A}\pairavg{C}=\pairavg{C}\pairavg{A}=\pairavg{A\cup C}$.
Let $V_0$ be the union of the components disjoint from both
$U^-\triangle U^+$ and $B_1(v)$. For $U=U^-$ or $U^+$ we have
$V_0\subseteq U$, no edge from $V_0$ to $U\setminus V_0$
or to $v$, and $U\setminus V_0\subseteq B'(v)$. Hence
\[
 \pairavg{B'(v)}\pairavg{U}
  =\pairavg{B'(v)}\pairavg{U\setminus V_0}\pairavg{V_0}
  =\pairavg{B'(v)}\pairavg{V_0}
  =\pairavg{B'(v)}\pairavg{V_0}\pairavg{\{v\}} .
\]
For the last equality use $\pairavg{B'(v)}\pairavg{\{v\}}=\pairavg{B'(v)}$
and the fact that $\pairavg{V_0}$ commutes with
$\pairavg{\{v\}}$. Apply this equation to $h^-$ and $h^+$ and
subtract.
\end{proof}

\subsection{The averaging sets}\label{sec:averaging}

Recall that $B(v)=B_R(v)$. For a tree $T$ write
$B(T)=\bigcup_{v\in V(T)}B(v)$ for its radius-$R$ neighbourhood.
The surplus of a graph $H$ is
$\exc(H)=|E(H)|-|V(H)|+c(H)$, where $c(H)$ is its number
of connected components. Recall the update radius $R'=10R$ from
Section~\ref{sec:algorithm}. We will average over trees of depth
at most $R$. The parameters we use are
\begin{equation}\label{eq:aux}
\begin{gathered}
 L=\log n,\qquad R=\lceil\kappa\log L\rceil,
       \qquad H=\left\lfloor\frac{L}{20\log d}\right\rfloor,\\
 k_0=\lceil R^{1/3}\rceil,\qquad M=k_0H,\qquad K_{\max}=1+k_0^2 .
\end{gathered}
\end{equation}
Here $H$ is the length up to which we can work inside a ball
with at most one cycle, and $k_0$ is the number of such pieces
needed to cover a trail of length $M$. The choice gives
$L=o(M)$, $K_{\max}=o(R)$, and $\log M=O(R)$.
For $\kappa\le\lceil\log L\rceil$ every fixed power of $R$ is $o(L)$.

We define the averaging set for every nonempty tree $T$ with
at most $M$ edges. In the estimates we use the fact that
$G[T]$ has at most two vertices of degree one whenever $T$
is the first-entrance tree $T_w$ of a trail, by Lemma~\ref{lem:order}.

Fix $T$. Expose all edges incident to
$B(T)$ and their endpoints, obtaining a graph $\Gamma_T$.
Here $\Gamma_T$ includes all vertices at distance $R+1$,
but no edge with both endpoints at that distance.
When the neighbourhood of $T$ contains no further connections,
it suffices to average in $B(T)\setminus T$. In general we also
want to average the spins at the endpoints of the chords and of
the exits leading back to $T$ or to a cycle. We describe how to
do this while keeping the components of the averaging set small.

Since $\theta<1$ by \REC, we have
$\matP^h(i,j)\to\spinmarg(j)>0$ as $h\to\infty$ for all $i,j\in[q]$.
We can therefore fix an integer $b\ge1$ such that
\begin{equation}\label{eq:buffer}
         (\matP\otimes\matP)^{b+1}>0\quad\text{entrywise}.
\end{equation}
Thus any two prescribed pair spins can be joined by a supported
path of length $b+1$ even at $t=1$.

\begin{definition}\label{def:avg}
For $\Gamma_T$ as above perform the following steps.
\begin{enumerate}
\item Repeatedly delete leaves outside $T$ until none remains.
Denote the remaining graph by $\mathcal Z_T$. Write $\badexit_T$ for
the exits of $T$ in $\mathcal Z_T$, called \emph{exceptional}, and set
$\delset_T=\chord_T\cup\badexit_T$. All other exits are \emph{regular}.
\item In $\mathcal Z_T$ mark the endpoints of $\delset_T$ and all vertices
of degree different from two. Take the union of the radius-$b$
balls about these marks in $\mathcal Z_T$ and consider the subgraph
of $\mathcal Z_T$ induced by this union. Let $W_T$ be the union of
the vertex sets of its components containing an endpoint of $\delset_T$. In particular $W_T=\varnothing$ if $\delset_T=\varnothing$.
\item Set
\begin{equation}\label{eq:average-set}
              U_T=\big(B(T)\setminus V(\mathcal Z_T)\big)\cup W_T .
\end{equation}
\end{enumerate}
\end{definition}
The first step gives the largest subgraph of $\Gamma_T$ containing
$T$ in which every vertex outside $T$ has degree at least two.
Indeed deleting a leaf outside $T$ preserves every such subgraph
and leaves a connected graph containing $T$. This also proves
independence of the deletion order.

\newcommand{\statepeel}{%
For any tree $T$ in $G$ such that $G[T]$ has at most two
vertices of degree one, let $j=\exc(\Gamma_T)$. Then
\[
          |\delset_T|\le 2j,\qquad |W_T|=O(1+j).
\]
Each component of $\Gamma_T-V(\mathcal Z_T)$ is a tree attached
by one edge to a vertex $u\in\mathcal Z_T$. Rooted at the other endpoint it
is a complete $D$-ary tree of depth $R-\operatorname{dist}(u,T)$,
where $D=d-1$. In particular at a regular exit its depth is $R$.
If $j<K_{\max}$, every tree attached to $W_T$ has depth at least $R/2$
for large $n$.%
}
We prove the next lemma in \proofloc{lem:peel}{Appendix}{app:geometry-size}.
\begin{lemma}\label{lem:peel}
\statepeel
\end{lemma}

The bounds follow by counting the edges that create cycles.
In particular, a component outside $T$ with surplus $a$ and
$c$ edges to $T$ contributes $a+c-1$ to $j$. The only components
that contribute zero are trees attached by a single edge.

\subsection{Checking the local criterion}\label{sec:projection}

For a sufficiently small fixed $\varepsilon>0$ with
$2\sqrt D+\varepsilon<d$, let $\graphset$
consist of the simple $d$-regular graphs on $[n]$ with these properties.
\begin{enumerate}
\item Every ball of radius $4H$ induces a graph with at most one cycle.
\item The adjacency matrix restricted to the orthogonal complement of
the constants has norm at most $2\sqrt D+\varepsilon$.
\end{enumerate}
We use the second property in Section~\ref{sec:weights} and Appendix~\ref{app:covariance}.

\newcommand{\statesparse}{%
For $\rG\sim\cG_{n,d}$ we have $\Prb(\rG\in\graphset)=1-o(1)$.
For every $G\in\graphset$ and every trail $w$ of length at
most $M$, its first-entrance tree $T$ satisfies
$\exc(\Gamma_T)<K_{\max}$. If the length is at most $H$ then
$\exc(\Gamma_T)\le1$.%
}
\filbreak
We give the proof of the next lemma in \proofloc{lem:sparse}{Appendix}{app:geometry-size}.
\begin{lemma}\label{lem:sparse}
\statesparse
\end{lemma}

To see why the surplus stays small, split the trail into at most
$k_0$ pieces of length at most $H$. Any two of their exposed
neighbourhoods that meet lie together in a ball with at most
one cycle. Their intersection therefore has at most two
components. Summing over pairs gives the quadratic bound
in~\eqref{eq:aux}.

The remaining question is how much the averaging set can change
when we extend a trail. Adding $v$ exposes new edges only near
$v$. A previously deleted branch can survive pruning only
if it meets this new neighbourhood. Each such tree has diameter
at most $2R$, and the marked neighbourhoods together have
$o(R)$ vertices. We prove the following bounds in
\proofloc{lem:project}{Appendix}{app:geometry-change}.

\newcommand{\statechange}{%
Let $G\in\graphset$ and let $w$ be a trail of length at most
$M$ ending at $v$. Set $T=T_w$ and let $T^-$ be the tree of
the preceding prefix, empty for a trail of length zero.
For $U^-=U_{T^-}$ and $U^+=U_T$, with $U_\varnothing=\varnothing$,
we have
\[
             U^-\triangle U^+\subseteq B_{4R}(v).
\]
Every component of $G[U^-]$ or $G[U^+]$ has diameter at most $3R$.%
}
\begin{lemma}\label{lem:project}
\statechange
\end{lemma}

We can now verify~\eqref{eq:centred-projection}. Consider a path
in $G[U^-\cup U^+]$ starting in $B_{4R}(v)$. After its last
visit to this ball, the rest of the path lies in $U^-\cap U^+$,
hence in one component of $G[U^+]$. By Lemma~\ref{lem:project}
the endpoint lies in $B_{7R+1}(v)\subseteq B'(v)$ since $R'=10R$. This covers every
component meeting $U^-\triangle U^+$ or $B_1(v)$.
Apply Lemma~\ref{lem:criterion} to
$h^-=I_w$ and $h^+=\sum_{e\ni v}j_w(e)$, using~\eqref{eq:one-zero}.
Thus Lemma~\ref{lem:telescope} gives~\eqref{eq:net-current} for
every $G\in\graphset$.

\section{Averaging at the boundary of a tree}\label{sec:local}

The construction in Section~\ref{sec:transfer} is exact for every pair
of configurations on $G\in\graphset$. For the estimates we will fix a pair
for which conditioning on the observed frontier spins changes the root
distribution $\pairmarg$ only slightly under the pair broadcast on each
regular exit tree and on each tree attached to $W_T$. These trees have
depth at least $R/2$. We first justify this restriction and then
compute the averages.

\subsection{Simultaneous control of the frontiers}\label{sec:forward-tree}

Although there may be many trails, the trees at their exits
are determined by just a directed edge and a depth. This lets us
check all the boundaries we will encounter at once.

For a directed edge $e=uv$, explore from $v$ to depth $h$.
At each internal vertex follow all half-edges except the
incoming one, initially the half-edge of $uv$ at $v$.
Require every edge explored to reach a new vertex different from $u$. A successful search gives a
\emph{forward tree} rooted at $v$ with $D=d-1$ children at every
internal vertex. Its vertices at depth $h$ form its frontier.

Fix $0\le t<1$ and $\delta>0$. For the forward tree $T_e$ of depth $h$ rooted at $v$
with frontier $F$, recall from~\eqref{eq:replace} that
$\widehat\pi_{T_e}=\mu_{T_e,t}\otimes\mu_{T_e,t}$ is the pair broadcast
on $T_e$ with root distribution $\pairmarg=\spinmarg\otimes\spinmarg$
and transition matrix $\pairP=\matP_t\otimes\matP_t$. For frontier
spins $\xi\in\pairs^F$ define the root posterior by
\[
 p_\xi(i)=\Prb_{\rv z\sim\widehat\pi_{T_e}}
      \big(\rv z_v=i\mid\rv z_F=\xi\big)\qquad(i\in\pairs).
\]
Call a pair $z=(\sigma,\tau)$ \emph{good} for $G,t$ if, for every
forward tree of depth $h$ with $R/2\le h\le R$, its observed spins
$\xi=z_F$ satisfy
\begin{equation}\label{eq:good}
                 \|p_\xi/\pairmarg-1\|_\infty\le\emm^{-\delta R}.
\end{equation}
Write $\bad_{G,t}$ for the set of pairs failing this condition.

\newcommand{\statefrontiers}{%
Assume \REC, \MAX\ and \SUP. Take $L,R,\kappa$ as in
Theorem~\ref{th:energy}.
Let $I\subset[0,1)$ be a deterministic set of at most
$\exp(2L^2)$ parameters, for example the annealing schedule.
For $\delta>0$ sufficiently small and $\kappa_0$ sufficiently
large, whp over $\rG\sim\cG_{n,d}$ we have, conditional on
$\rG=G$, simultaneously for every $t\in I$,
\[
              (\mu_{G,t}\otimes\mu_{G,t})(\bad_{G,t})\le\exp(-L^5).
\]%
}
\filbreak
We prove the next lemma in \proofloc{lem:pruned}{Appendix}{app:allfrontiers}.
\begin{lemma}\label{lem:pruned}
\statefrontiers
\end{lemma}

For $\rsigma\sim\mu_{T_e,t}$ on a forward tree of depth $h$, \REC\ first gives
exponential decay of the mean squared deviation of the root posterior
from $\spinmarg$. Conditioning on the spins at an intermediate level
makes the branches below it independent. This gives a failure
probability at most $\exp(-\emm^{ch})$ for some $c>0$. To transfer
the bound, sample a pairing and a configuration
$(\rPair,\rsigma)\sim\Prb_{\pl,t}$ from the planted distribution
in~\eqref{eq:planted}. Counting embeddings of a forward tree bounds
the failure probability under $\Prb_{\pl,t}$ by a constant times
the one under $\mu_{T_e,t}$. We can sum
over all $dn$ directed edges and at most $R+1$ depths. The lower bound
in Lemma~\ref{lem:normal} lets us remove the weighting by
$Z_{\rPair}(t)$.

\subsection{Averaging the reciprocal interactions}\label{sec:one-tree}

Fix $G\in\graphset$, a scheduled $t$, a trail
$w=(v_0,\ldots,v_h)\in\treeset$ with $h\le M$ and an unused
edge at $v_h$. Set $T=T_w$ and fix the choice of marked edges
$A$ in~\eqref{eq:table-factors}. We compute the average in
\eqref{eq:projected} separately for each choice of $A$.

The denominator of~\eqref{eq:density} contains one interaction
for every chord and exit of $T$. Recall that $U_T$ consists of
the interiors of the trees attached to $\mathcal Z_T$ and a set
$W=W_T$ of vertices of $\mathcal Z_T$. We average under
$\pairmu^{U_T,z}$ in that order, where $\pairmu=\mu_t\otimes\mu_t$.
The first average takes care of every regular exit. This leaves
only the chords and exceptional exits, all of whose endpoints
are in $W$. We will handle all of them with a single bound on
a ratio of partition functions on $W$.

Let $T_e$ be a tree attached at $u\in\mathcal Z_T$ by $e=ux$,
with root $x$ and frontier $F$. Write $p_e=p_{z_F}$ for the posterior
at $x$ under $\widehat\pi_{T_e}$ given the frontier spins $z_F$.
For an actual spin $z_u$ at
$u$, let $\ell_e(z_u)$ be the expected interaction across $e$
when the spin at $x$ has distribution $p_e$. At a regular exit,
where $u\in T$, let $Y_e(a,z_u)$ be the averaged ratio for auxiliary
spin $a$ at $u$. Thus
\begin{equation}\label{eq:single-tree}
 \ell_e(z_u)=\sum_i p_e(i)\pairK(z_u,i),\qquad
 Y_e(a,z_u)=\frac{\sum_i p_e(i)f_e(a,i)}{\ell_e(z_u)} .
\end{equation}

\begin{lemma}\label{lem:local-product}
Let $\partial_{\rm reg}T=\partial T\setminus\badexit_T$ and
$\delset=\chord_T\cup\badexit_T$. Under $\pairmu^{U_T,z}$, condition
further on the actual spins $z_W$. To average~\eqref{eq:density}
over the tree interiors under $\pairmu^{U_T\setminus W,z}$, make the
replacements
\begin{equation}\label{eq:project-product}
       \frac{f_e(\sroot_u,z_x)}{\pairK(z_u,z_x)}
          \quad\longmapsto\quad Y_e(\sroot_u,z_u)
                       \qquad(e=ux\in\partial_{\rm reg}T).
\end{equation}
All other factors stay unchanged. The remaining denominator is
$\pairK_{\delset}(z)$.
\end{lemma}
\begin{proof}
By Lemma~\ref{lem:peel} the tree frontiers are at distance
$R+1$ from $T$, hence fixed. All edges incident to an interior
vertex are exposed in $\Gamma_T$, so there are no edges between
distinct interiors. The spin configurations on distinct interiors
are therefore independent under $\pairmu^{U_T\setminus W,z}$. At a regular exit $e=ux$ we have
\[
 \Prb_{\rv z\sim\pairmu^{U_T\setminus W,z}}(\rv z_x=i)
     =\frac{p_e(i)\pairK(z_u,i)}{\ell_e(z_u)}\qquad(i\in\pairs).
\]
Multiplying by the ratio in~\eqref{eq:project-product} and summing
over $i$ proves the rule.
The other factors involve no interior spin of an attached tree.
\end{proof}

It remains to average over the actual spins on $W$. Write $I$
for the edges of $\mathcal Z_T$ meeting $W$, so $\delset\subseteq I$.
The marginal of $\pairmu^{U_T,z}$ on $W$ has weights proportional to
\[
     \prod_{u\in W}\pairmarg(z_u)\ \pairK_I(z)
          \prod_{e=ux:\,u\in W}\ell_e(z_u),
\]
where the last product is over attaching edges. Indeed summing each
attached tree gives $\ell_e(z_u)$ times a constant independent
of $z_u$. Thus the frontier of a regular exit with $u\notin W$
appears only in its factor $Y_e$. This will give the path matrix
in Section~\ref{sec:weights}.

\subsection{A lower bound from the support}\label{sec:ratio}

By Lemma~\ref{lem:peel}, $|W|+|I|=O(1+j)$, where
$j=\exc(\Gamma_T)$. We need just one
assignment to these spins with all interactions on $I$ positive
at $t=1$. Call such an assignment \emph{supported}.

\begin{lemma}\label{lem:ratio}
If $G\in\graphset$, $T$ is the first-entrance tree of a trail of length at most $M$
and $W=W_T$, every assignment off $W$ admits a supported extension
to $W$.
\end{lemma}
\begin{proof}
Consider an edge $xy$ of $\mathcal Z_T$ with $x\notin W$,
$y\in W$. The distances of $x,y$ to the nearest marks are
$b+1,b$, respectively. Otherwise $x$ would belong to the same
selected component as $y$. Extend $xy$ by a shortest path from
$y$ to a mark. All $b$ internal vertices lie in $W$ and have
degree two. Two such paths cannot share an internal vertex.
At their first meeting there would be two neighbours farther
from the marks and another nearer to them.

Remove the interiors of these paths. Each remaining component
in $W$ has $O(K_{\max})=o(R)$ vertices, so it lies in a single
radius-$R'$ ball and has at most one cycle. It is therefore
$3$-colourable. Use the loop or triangle from \SUP\ to give
each component a supported assignment, the same in both
coordinates. Finally fill in the paths of length $b+1$ with
their endpoints fixed, using~\eqref{eq:buffer}.
\end{proof}

\paragraph{Consequences for the averaged weights.}
Assume $z$ is good. For every tree attached at a vertex of $W$,
or at a regular exit, Lemma~\ref{lem:peel} and~\eqref{eq:good} give
$\ell_e(z_u)=1+O(\emm^{-\delta R})$ for every $z_u$. For an ordinary
regular exit, using the even and odd factors in~\eqref{eq:single-tree}
gives, uniformly in $a,z_u$,
\[
 Y_e^{\Ev}(a,z_u)=1+O(\emm^{-\delta R}),\qquad
 Y_e^{\Od}(a,z_u)=O(\emm^{-\delta R}).
\]
This follows because the two factors have means $1$ and $0$
under $\pairmarg$. All other $Y_e$ are bounded by a constant.

The marginal of $\pairmu^{U_T,z}$ on $W$ factors over the components
of $\mathcal Z_T[W]$. Let $W_0$ be any union of these components and
$\delset(W_0)$ the edges of $\delset$ meeting $W_0$. Both ends
of each such edge lie in $W_0$. We claim that
\begin{equation}\label{eq:component-ratio}
       \pairmu^{U_T,z}\!\left[\frac{1}{\pairK_{\delset(W_0)}}\right]
                     \le C^{|W_0|}.
\end{equation}
Indeed in the sum over $W_0$ the reciprocal interactions cancel
against the corresponding factors of the conditional weight.
The numerator is then at most $C_1^{|W_0|}$ since there are at most
$|\pairs|^{|W_0|}$ assignments and $O(|W_0|)$ bounded factors.
For the denominator use the restriction to $W_0$ of the supported
extension in Lemma~\ref{lem:ratio}. Its interactions are bounded
below uniformly along the interpolation, its vertex weights are
positive, and the attaching likelihoods are $1+o(1)$. Thus its
weight is at least $C_2^{-|W_0|}$. Taking $W_0=W$ gives the bound
$C^{O(1+j)}$ for all exceptional edges together.

For arbitrary $z$ we will only use the crude bound
\begin{equation}\label{eq:raw}
 \sum_{m=0}^M\|c_m(z)\|_2\le\exp(O(ML)).
\end{equation}
Indeed $\matK_t\ge n^{-2}$ entrywise for $t\le t_N$.
Each term in~\eqref{eq:density} uses $O(M+1)$ edges and
bounded numerator factors. The number of choices of $A$ is
at most $2^{d(M+1)}$ and there are at most $nd^{h+1}$ trails
at length $h$ including their distinguished edges.
Conditional averaging cannot increase a maximum norm.

\section{A matrix estimate for the trail sums}\label{sec:ordinary}

Fix $G\in\graphset$, a scheduled $t$ and a good pair
$z=(\sigma,\tau)$ as in~\eqref{eq:good}. We use Euclidean norms and
the associated operator norms throughout Sections~\ref{sec:ordinary}
and~\ref{sec:joint}, unless specified otherwise.

\subsection{Separating the starting vertices}\label{sec:matrix-start}

Recall that $c_m(v,u)$ sums the contributions sent from $v$
to $u$ after $m$ trials. Keep the starting vertex $r$ as a
row index and the directed edge $vu$ as a column index. Thus
we obtain the $n$-by-$nd$ matrix
\begin{equation}\label{eq:direct-matrix}
 B_m(r,vu)=\sum_{h=0}^m p_m(h)
       \sum_{\substack{w=(v_0,\ldots,v_h)\in\treeset\\v_0=r,\ v_h=v}}
              \flowcoef{w}{vu}(z),\qquad
 p_m(h)=\binom{m}{h}\frac{D^{m-h}}{d^m}.
\end{equation}
Each trail includes a choice of distinguished edge at $r$.
Summing the rows gives $c_m=B_m^{\mathsf T}\one$, so
$\|c_m\|_2\le\sqrt n\,\|B_m\|$. It therefore suffices to
prove the following estimate.

\newcommand{\matrixStatement}{%
Assume \MAX, \REC\ and \SUP. There exist constants $C<\infty$
and $0<\rho_*<1$ such that for every $G\in\graphset$, every
scheduled $t$ and every good pair $z$ the matrices
in~\eqref{eq:direct-matrix} satisfy
\[
                      \|B_m\|\le C\rho_*^m
                         \qquad (0\le m\le M).
\]%
}
We give the proof in \proofloc{prop:matrix}{Section}{sec:combine}.
\begin{proposition}\label{prop:matrix}
\matrixStatement
\end{proposition}

We first deduce Proposition~\ref{prop:decomposition} from
Proposition~\ref{prop:matrix}. Recall from Section~\ref{sec:stages}
that $c_m$ is the vector of departures after $m$ trials.
\again{Proposition}{prop:decomposition}{\decompositionStatement}
\begin{proof}
Condition on $\rG=G$ satisfying Lemmas~\ref{lem:sparse}
and~\ref{lem:pruned}. Fix a scheduled $t$ and recall that
$\rv z=(\rsigma,\rtau)\sim\pairmu=\mu_{G,t}\otimes\mu_{G,t}$.
Take the vectors
in~\eqref{eq:averaged-sums} with $M$ from~\eqref{eq:aux}.
Use the current in~\eqref{eq:g-flow}. By its definition and
the identity~\eqref{eq:net-current} proved in
Section~\ref{sec:projection},
\[
 \|\current\|_2\le\frac2d\sum_{m<M}\|c_m\|_2,\qquad
 \pairmu\!\left[\sum_v|\pairavg{B'(v)}[b_v]|\right]
 \le \pairmu\!\left[\sum_{vu\in\vec E}|c_M(v,u)|\right]
 \le \sqrt{nd}\,\pairmu[\|c_M\|_2].
\]
On good pairs, Proposition~\ref{prop:matrix}
gives
\[
   \sum_{m=0}^M\|c_m\|_2\le\frac{C\sqrt n}{1-\rho_*},
   \qquad
   \|c_M\|_2\le C\sqrt n\,\rho_*^M=n^{-\omega(1)}
\]
since $M/\log n\to\infty$. On the exceptional pairs
use~\eqref{eq:raw} and Lemma~\ref{lem:pruned}. Their contribution
is at most $\exp(O(ML)-L^5)=n^{-\omega(1)}$.
\end{proof}

\subsection{Cancellations in the sum over trails}\label{sec:weights}

Consider a single visit to $x\notin W_T$ along $ux,xy$.
Suppose all other edges at $x$ are regular exits and neither
the distinguished edge nor the proposed departure meets $x$.
We compute the factor at this turn in~\eqref{eq:density} and
extend the formula to every turn in $G$. This gives one matrix
for all trails. Section~\ref{sec:joint} accounts for visits
where the weight differs from this formula.

\paragraph{The factor at an ordinary turn.}
For a turn $u,x,y$ with $u\ne y$, let $L_{uxy}$ be the set
of edges at $x$ other than $ux,xy$. If $B\subseteq L_{uxy}$
is the set of additional marked edges, we must have $|B|$ even.
The probability of pairing $xu$ to $xy$ is then $1/(|B|+1)$
by~\eqref{eq:pair-weight}. For each $e\in L_{uxy}$ compute
$Y_e^{\Ev},Y_e^{\Od}$ from~\eqref{eq:single-tree} using the root
posterior $p_e$ under the pair broadcast $\widehat\pi_{T_e}$ on the
forward tree $T_e$ of depth $R$ from $x$ through $e$, with the
ordinary factors $\pairK^{\Ev},\pairK^{\Od}$.
Define
\begin{equation}\label{eq:turn}
 F_{uxy}(a)=
 \sum_{\substack{B\subseteq L_{uxy}\\ |B|\ {\rm even}}}
 \frac{1}{|B|+1}
 \prod_{e\in B}Y_e^{\Od}(a,z_x)
 \prod_{e\in L_{uxy}\setminus B}Y_e^{\Ev}(a,z_x)
 \qquad(a\in\pairs).
\end{equation}
Set $F_{uxy}=1$ if any required tree is absent. The empty subset
contributes $1+O(\emm^{-\delta R})$ and every other term contains
at least two odd factors. Thus, uniformly over all turns and spins,
\begin{equation}\label{eq:turn-close}
         F_{uxy}(a)=F_{uxy}(\bar a)=1+O(\emm^{-\delta R}).
\end{equation}

To sum over the auxiliary spins introduce the symmetric matrix
\begin{equation}\label{eq:U-odd}
           U(a,b)=\sqrt{\pairmarg(a)\pairmarg(b)}\,\pairK^{\Od}(a,b)
                      \quad (a,b\in\pairs).
\end{equation}
The two square roots incident to each internal position give
the required factor $\pairmarg$. At each end we supply the
missing square root separately.

\begin{lemma}\label{lem:U-spectrum}
For $0\le t\le1$ the matrix $U$ satisfies $\|U\|\le\theta$
and $D\lambda\le1-\varepsilon_0$ for every eigenvalue $\lambda$
of $U$, for some $\varepsilon_0>0$ independent of $t$.
\end{lemma}
\begin{proof}
On $L^2(\pairmarg)$ let $\swap f(a)=f(\bar a)$ and
$\oddproj=(\Id-\swap)/2$. The matrix $U$ represents
$(\matP_t\otimes\matP_t)\oddproj$ in the orthonormal basis of
normalised point indicators. The projection commutes with the
transition matrix.

By reversibility, choose an orthonormal eigenbasis
$\eig_1=1,\eig_2,\ldots,\eig_q$ of $\matP$ in $L^2(\spinmarg)$
with eigenvalues $1,\vartheta_2,\ldots,\vartheta_q$.
By~\eqref{eq:path}, $\matP_t\eig_j=t\vartheta_j\eig_j$ for $j\ge2$.
The functions $\eig_i\otimes\eig_j-\eig_j\otimes\eig_i$,
$1\le i<j\le q$, form an eigenbasis on the image of $\oddproj$.
The eigenvalues there are $t\vartheta_j$ for $i=1$ and
$t^2\vartheta_i\vartheta_j$ for $i\ge2$. Both have modulus at most
$\theta$. For the upper bound, use $D\vartheta_j<1$
by~\eqref{eq:path-spectrum} at $t=1$ and $D\theta^2<1$ by \REC.
\end{proof}

Recall that $\vec E$ contains both orientations of each edge of
$G$. Write $ux$ for the directed edge from $u$ to $x$. The
nonbacktracking matrix $B$ on $\vec E$ has entry one from
$ux$ to $xy$ for $y\ne u$ and zero otherwise. Define on
$\vec E\times\pairs$ the two matrices
\begin{equation}\label{eq:ordinary-q}
 Q_0=\frac{D\Id+B\otimes U}{d},\qquad
 Q=\frac Dd\Id+
 \left(\frac{F_{uxy}(a)U(a,b)}d\right)_{(ux,a),(xy,b):\,y\ne u},
\end{equation}
where the second summand is zero on all other entries.
These matrices act on edges and auxiliary spins, whereas
$\matQ_t$ in the sampler acts on configurations.

\begin{lemma}\label{lem:ordinary-power}
For $\varepsilon>0$ sufficiently small in the definition of
$\graphset$ there are $C<\infty$ and $\rho_0<1$ such that,
uniformly in $G\in\graphset$, $t$ and good $z$,
$\|Q^m\|\le C\rho_0^m$ for all integers $m\ge0$.
\end{lemma}
\begin{proof}
For $Q_0$ we can work separately with each eigenvalue $\lambda$
of $U$. On functions constant on directed edges the multiplier
is $(D+D\lambda)/d$, in $[0,1-\varepsilon_0/d]$ by
Lemma~\ref{lem:U-spectrum}.

Take an orthonormal eigenbasis of the adjacency matrix of $G$.
For each nonconstant eigenvector $f$ with eigenvalue $\xi$, let
$f_1(ux)=f(u)$ and $f_2(ux)=f(x)$. Then
\[
             B f_1=D f_2,\qquad B f_2=\xi f_2-f_1 .
\]
These planes are mutually orthogonal and orthogonal to constants,
by summing over the directed edges. On their joint orthogonal
complement with the constants removed, both the incoming and
outgoing sums vanish at every vertex. Hence $B$ there is minus
edge reversal. On each plane its eigenvalues solve
$s^2-\xi s+D=0$. Since $|\xi|\le2\sqrt D+\varepsilon$, their
moduli are at most $\sqrt D+O(\sqrt\varepsilon)$. Choose
$\varepsilon$ so small that this bound times $\theta$ is
strictly less than one, using \REC. Thus on all these blocks
\[
     \left|\frac{D+\lambda s}{d}\right|
     \le \frac{D+\theta(\sqrt D+O(\sqrt\varepsilon))}{d}<1 .
\]

All blocks of $Q_0$ have dimension at most two after diagonalising
edge reversal on the complement, and their norms are bounded
since $\|B\|\le D$ by the row and column sum bound. In an orthonormal triangularisation of a
two-dimensional block with both diagonal entries bounded in
modulus by $r<1$, the off-diagonal entry of its $m$th power
is $O(m r^{m-1})$. Consequently $\|Q_0^{m_0}\|\le1/4$ for
some fixed $m_0$ uniformly in $G,t$.

Finally~\eqref{eq:turn-close} gives $\|Q-Q_0\|=o(1)$, since each
row and column has bounded support. Thus $\|Q^{m_0}\|\le1/2$
for all sufficiently large $n$. Split $m$ into multiples of $m_0$
and a remainder to conclude.
\end{proof}

\section{Returns and extra connections}\label{sec:joint}

To apply Lemma~\ref{lem:ordinary-power} to $B_m$ we must account
for visits where the ordinary turn weight fails and exclude
walks which reuse an edge. Section~\ref{sec:trail-dependence}
uses a breadth-first search and inclusion--exclusion to isolate
the former visits. Section~\ref{sec:exclude-edges} tests for
repeated edges within and between short blocks. Both arguments leave
the intervening stretches free for matrix multiplication.
The two operations together cost a polynomial in $m$ for
$m\le H$ and $\exp(o(m))$ for $H<m\le M$, which the decay
in Lemma~\ref{lem:ordinary-power} absorbs.

\subsection{Factoring the contribution of a trail}\label{sec:trail-dependence}

Fix $G\in\graphset$, a scheduled $t$, a good pair $z$ and
$1\le m\le M$. Set $K=1$ if $m\le H$ and $K=K_{\max}$ otherwise,
with $H,M,K_{\max}$ as in~\eqref{eq:aux}. By Lemma~\ref{lem:sparse},
$\exc(\Gamma_{T_w})\le K$ and $\exc(\Gamma_{T_w})<K_{\max}$
for every trail of length at most $m$.
Fix a numbering of the $d$ half-edges at each vertex, and fix
the labels of the distinguished edge $e_*$ at the root and of the
proposed departure $e$ at the endpoint.

\paragraph{What is known at a visit?}
For a trail $w=(v_0,\ldots,v_h)$, $1\le h\le m$, write
\[
       \Lambda=\{0=s_0<s_1<\cdots<s_h\}
                         \subseteq\{0,\ldots,m\}.
\]
The positive times in $\Lambda$ are the successful trials.
The other trials are idle. A visit is indexed by its time
$s_i$. Sample the auxiliary pair spins
$\rv a=(\rv a_0,\ldots,\rv a_h)\sim\pairmarg^{\otimes(h+1)}$,
one for each visit. At a vertex visited more than once only the
first of these spins enters the weight. For fixed values $a_i\in\pairs$,
the record is $\xi_0=(v_0,a_0)$ at the root and
$\xi_{s_i}=(v_{i-1}v_i,a_i)$ for $i>0$.
The data of a visit consist of
\[
       (s_i,\xi_{s_i})\quad\text{and}\quad
       (s_{i+1},\xi_{s_{i+1}}),
\]
with a symbol $\bot$ in place of the second pair at the last
visit. Thus we know the incoming and outgoing edges when present.
The proposed departure $e$ is not part of this record.

\paragraph{Which visits need to be treated together?}
We link repeated visits and visits where two branches off the
trail meet. To recognise a link from just the two turns we
allow some additional links.

\begin{definition}\label{def:visit-groups}
An edge at $v_i$ is \emph{free at the visit} $s_i$ if it
is neither the incoming nor the outgoing edge at this visit.
It may be used at another visit. Let $\mathsf L(w)$ be the set
of pairs $\{s,s'\}$ of visits, called \emph{links}, for which
\begin{enumerate}
\item the visits are distinct and at the same vertex, or
\item a nonbacktracking walk of length between $1$ and $2R+2$
joins their vertices, leaving and arriving along edges free at the
respective visits. The visits may coincide. Successive edges
must differ, but on a closed walk we do not compare the last
edge with the first. Thus the walk may go out to a cycle and
return along its first edge.
\end{enumerate}

For $F\subseteq\mathsf L(w)$, select $0,s_h$ and the ends of
the links in $F$. Let $\mathcal I(F)$ consist of the visits
within $b+2$ steps of a selected visit in the order of $\Lambda$,
with $b$ from~\eqref{eq:buffer}. Join the ends of each link in
$F$ and join consecutive visits of $\Lambda$ that both belong
to $\mathcal I(F)$. Write $\mathcal Q(F)$ for the resulting
partition of $\Lambda$ into connected components, called
\emph{groups}. Visits outside $\mathcal I(F)$ form singleton groups.
\end{definition}

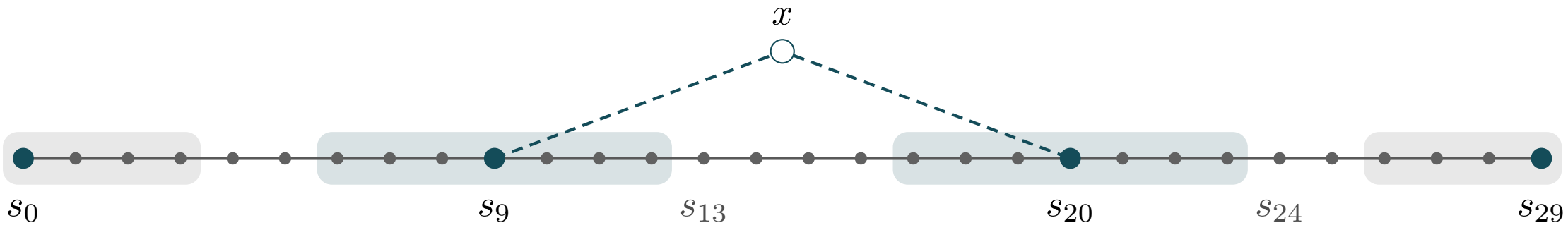
\begin{figure}[ht]
\centering
\begin{tikzpicture}[x=.49cm,y=.85cm,>=stealth,font=\small]
 \foreach \a/\c in {0/3,26/29}
    \fill[black!9,rounded corners=4pt] (\a-.39,-.29) rectangle (\c+.39,.29);
 \foreach \a/\c in {6/12,17/23}
    \fill[ink!16,rounded corners=4pt] (\a-.39,-.29) rectangle (\c+.39,.29);
 \draw[black!65,thick] (0,0)--(29,0);
 \draw[ink,thick,densely dashed] (9,0)--(14.5,1.18)--(20,0);
 \node[circle,draw=ink,fill=white,inner sep=2.2pt,label=above:$x$] at (14.5,1.18){};
 \foreach \i in {0,...,29} \fill[black!62] (\i,0) circle[radius=1.65pt];
 \foreach \i in {0,9,20,29}{
    \fill[ink] (\i,0) circle[radius=2.8pt];
    \node[below] at (\i,-.3) {$s_{\i}$};}
 \foreach \i in {13,24} \node[below,black!70] at (\i,-.3) {$s_{\i}$};
\end{tikzpicture}
\caption{One group can cover two separate stretches. Let $b=1$
and suppose the only link is the two-edge path through $x$
between visits $s_9$ and $s_{20}$. The visits with indices
$6$ to $12$ and $17$ to $23$ form one group. Its data include
the successor records at $s_{13}$ and $s_{24}$. The shaded
stretches at the two ends form two further groups. Each unshaded visit is a singleton.}
\label{fig:visit-groups}
\end{figure}

First take $F=\mathsf L=\mathsf L(w)$ as in Figure~\ref{fig:visit-groups}.
The $b+2$ steps allow us to cut the trail between groups
without touching the averaging set $U_T$.

\begin{lemma}\label{lem:visit-links}
For any trail $w$ of length $1\le h\le m$ we have
$|\mathcal I(\mathsf L(w))|=O(K)$. If a link has one end
at $x$, its other vertex is in $B_{2R+2}(x)$. For $m\le H$ there are at most $2m+1$
possibilities for the other vertex, uniformly over all trails.
\end{lemma}
\begin{proof}
Set $T=T_w$. A walk in Definition~\ref{def:visit-groups}(ii)
lies in $\Gamma_T$, since each edge has an endpoint within
distance $R$ of $T$. It cannot start along a regular exit,
which leads into a tree attached by a single edge. Thus a
vertex visited once can be an end of a link only if it is
incident to a chord or an exceptional exit. There are at most
$2K$ such edges by Lemma~\ref{lem:peel} and at most $K$ returns
by Lemma~\ref{lem:order}. Including first visits, repeated
vertices account for at most $2K$ visits. Thus at most $6K+2$
visits are selected and each contributes at most $2b+5$ visits
to $\mathcal I(\mathsf L)$.

Suppose $m\le H$ and the two vertices are distinct. Follow
the trail between the visits and return along the linking walk.
The resulting closed walk is nonbacktracking, even at the
two joins, by the free-edge condition. It lies in a ball of
radius $m+2R+2<4H$ about the given vertex. Since this ball
has at most one cycle, the walk stays on that cycle. The
other vertex is at most $m$ steps away along it in one of
the two directions.
\end{proof}

\paragraph{Where can we cut the trail?}
For an internal visit $s=s_i$ define the ordinary weight
\begin{equation}\label{eq:ordinary-move}
       O_s=F_{v_{i-1}v_iv_{i+1}}(a_i)\pairK^{\Od}(a_i,a_{i+1}).
\end{equation}
Both endpoints belong to nonsingleton groups since $h\ge1$.

\begin{lemma}\label{lem:local-dependence}
Let $w=(v_0,\ldots,v_h)$ be a trail with $1\le h\le m$ and
visit times $\Lambda$. For $\rv a=(\rv a_0,\ldots,\rv a_h)$
sampled from $\pairmarg^{\otimes(h+1)}$, with
$\pairmarg=\spinmarg\otimes\spinmarg$, we have
\[
   \flowcoef{w}{e}
      =\E_{\rv a}\left[\prod_{C\in\mathcal Q(\mathsf L(w))}\Psi_C\right],
   \qquad \Psi_{\{s\}}=O_s,\qquad |\Psi_C|\le C_0^K .
\]
With $G,t,z,m$ and the two half-edge labels fixed, $\Psi_C$
depends only on the data of the visits in $C$, by the same
rule for all trails. The constant $C_0$ depends only on $d$
and the model.
\end{lemma}
\begin{proof}
\emph{Assigning vertices to groups.}
Grow a breadth-first forest in $\Gamma_T$ from all vertices of
$T=T_w$ simultaneously, breaking ties arbitrarily. Assign
each vertex to the group of its root. All visits to that
root belong to the same group.

For an untraversed edge $xy$ of $\Gamma_T$ outside the forest, follow the
forest path from the root of $x$ to $x$, cross $xy$ and follow
the forest path from $y$ to its root. This nonbacktracking
walk has free first and last edges and length at most
$R+1+(R+1)=2R+2$, since one end of $xy$ is within distance
$R$ of $T$. Thus it gives a link, even if the roots coincide.
We deduce two facts.
\begin{enumerate}
\item Every edge of $\Gamma_T$ between groups is traversed.
Call these edges the \emph{cuts}.
\item At an unselected visit only the two trail edges remain
in $\mathcal Z_T$. Indeed, no edge $xy$ as above meets its
forest tree, so all its exits are regular.
\end{enumerate}

\emph{Averaging within each group.}
Both ends of a cut are at least $b+2$ steps along the trail
from any selected visit. Otherwise the two visits would be
consecutive in $\mathcal I(\mathsf L)$ and hence in the same
group. By (ii), the radius-$b$ ball in $\mathcal Z_T$ about
either end is an unmarked segment of the trail. Each visit
in the segment and its two neighbours are unselected, and
a traversed chord would end at a repeated vertex.
Thus no marked ball in Definition~\ref{def:avg} meets a cut.

Let $V_C$ be the vertices visited in $C$. The visit data in $C$,
including the successor records, give all cuts incident to $V_C$,
precisely the traversed edges with
one end in $V_C$ and the other outside. Delete these cuts
from $G$. Every path of length at most $R+1$ from $V_C$ in
the remaining graph lies in $\Gamma_T$ and hence, by (i), stays
in the part assigned to $C$. Conversely, each vertex of this
part retains its forest path to $V_C$, of length equal to its
distance to $T$. Thus exposing the edges incident to the
radius-$R$ ball about $V_C$ recovers exactly this part,
independently of the tie breaking.

First arrivals identify the tree edges. Apply
Definition~\ref{def:avg} in this part, counting cut half-edges
towards degrees, to obtain its portion $U_C$ of $U_T$.
Every edge meeting $U_T$ is exposed by Lemma~\ref{lem:peel}
and none is a cut. Thus no edge joins distinct $U_C$. Under
$\pairmu^{U_T,z}$ the pair spins in the different sets $U_C$ are
therefore independent.
It follows that
\begin{equation}\label{eq:cut-groups}
      U_T=\bigsqcup_{C\in\mathcal Q(\mathsf L)}U_C,
      \qquad \pairavg{U_T}=\prod_{C\in\mathcal Q(\mathsf L)}\pairavg{U_C}.
\end{equation}

\emph{Assigning the factors.}
In~\eqref{eq:density} use the auxiliary spin of the first visit
to each vertex throughout. The unused spins at later visits
contribute $\sum_a\pairmarg(a)=1$. Every traversed edge is
odd. Each cut is a tree edge between vertices visited once,
so it has no denominator. Count it in the pairing factor
\eqref{eq:pair-weight} at both ends, but include its odd edge
factor only in the departing group, which knows the successor spin.

All other edge factors are internal to a group. In particular,
no cut meets the root or the endpoint, so the root group handles
$e_*$ and the terminal group can check whether $e$ was used.
In $C$ sum over the choices of odd untraversed edges meeting
$V_C$, include the pairing factors at $V_C$ and average over
$U_C$. The terminal group requires $e$ to be odd and unused,
giving zero if it was traversed. This defines $\Psi_C$ and
proves the factorisation by~\eqref{eq:cut-groups}.
At a singleton all exits are regular and neither $e_*$ nor
$e$ meets its vertex, giving~\eqref{eq:ordinary-move}.

Each group has $O(K)$ visits by Lemma~\ref{lem:visit-links},
hence $O(K)$ factors and $2^{O(K)}$ choices of odd edges.
Use~\eqref{eq:project-product} at the regular exits and
\eqref{eq:component-ratio} on $W_T\cap U_C$, a union of whole
components of $\mathcal Z_T[W_T]$. The remaining factors are
bounded, giving $|\Psi_C|\le C_0^K$.
\end{proof}

\paragraph{How to avoid checking for missing links.}
We can test a link from its two visits, but ruling out further
links could require inspecting the entire trail. Instead we
use inclusion--exclusion. For $A\subseteq\mathsf L$ define
$\Psi(A)=\prod_{C\in\mathcal Q(A)}\Psi_C$.
Always use~\eqref{eq:ordinary-move} at a singleton, even if
it was created by omitting a link. For $|C|\ge2$ set $\Psi_C=0$
on data that never occur as a whole group with all links
present. Only $\Psi(\mathsf L)$ needs to give the correct weight.

\begin{lemma}\label{lem:group-expansion}
For a trail $w$ of length $1\le h\le m$ with link set
$\mathsf L=\mathsf L(w)$ and auxiliary pair spins
$\rv a=(\rv a_0,\ldots,\rv a_h)\sim\pairmarg^{\otimes(h+1)}$, we have
\begin{equation}\label{eq:group-expansion}
   \flowcoef{w}{e}=\E_{\rv a}
       \sum_{F\subseteq\mathsf L}\ \sum_{A\subseteq F}
                          (-1)^{|F\setminus A|}\Psi(A).
\end{equation}
Each summand requires testing only the links in $F$.
Up to its sign and the ordinary factors off $\mathcal I(F)$,
it is a product of functions $g_C$ of the data in the
nonsingleton groups $C\in\mathcal Q(F)$, including these tests,
with $\prod_C\|g_C\|_\infty\le\exp(O(K^2))$.
\end{lemma}
\begin{proof}
For $A\ne\mathsf L$ fix $\ell\in\mathsf L\setminus A$.
The terms with and without $\ell$ in $F$ have the same weight
$\Psi(A)$ and opposite signs. This cancellation holds pointwise
in the visit spins, even when omitting a link separates two
visits to the same vertex. Only $A=F=\mathsf L$ survives,
giving the identity by Lemma~\ref{lem:local-dependence}.

Since $A\subseteq F$, each group for $A$ lies in a group
for $F$. For each nonsingleton $C\in\mathcal Q(F)$ set
\[
   g_C=\prod_{\ell\in F:\,\ell\subseteq C}\one_{\{\ell\text{ is a link}\}}
               \prod_{B\in\mathcal Q(A):\,B\subseteq C}\Psi_B .
\]
Indeed the $b+2$ steps from each visit selected for $A$ stay
in its group for $F$ and are known from the recorded successor
times. Thus the factors in $g_C$ use only data in $C$.
There are $O(K)$ visits in $\mathcal I(F)$ by
Lemma~\ref{lem:visit-links}, each factor costing at most $C_0^K$.
\end{proof}

\subsection{Excluding repeated edges}\label{sec:exclude-edges}

Split the trials of $Q$ in~\eqref{eq:ordinary-q} into blocks of
length at most $H$. List the edges traversed on successes in
each block, in order. The initial incoming edge contributes
no entry, though a later move may traverse it. We require
each list to be a trail and different lists to be edge-disjoint.

\paragraph{Within a block.}
Fix a constant $C_{\rm turn}\ge1$. A restriction prescribes
an idle interval or a successful trial. At a prescribed success
we may replace the spin matrix at each allowed turn by any
matrix of norm at most $C_{\rm turn}$.

\begin{lemma}\label{lem:short-trail}
In $u\le H$ trials with $s$ restrictions as above, keep only
terms whose successful moves form a trail. The resulting
matrix has norm at most $C^{s+1}\rho^u$, with $C<\infty$ and
$D/d<\rho<1$ uniform in $G\in\graphset$, $t$ and good $z$.
The constant $C$ may depend on $C_{\rm turn}$.
\end{lemma}
\begin{proof}
First allow all walks. By Lemma~\ref{lem:ordinary-power} each
unrestricted interval of length $a$ costs at most $C\rho_0^a$.
Each idle trial costs $D/d$ and each prescribed success costs
at most $DC_{\rm turn}$ by the row and column sum bound on block norms.
This gives $C^{s+1}\max\{\rho_0,D/d\}^u$ after increasing $C$.
We bound the discarded walks individually.

Fix the times of the $h$ successes. A nonbacktracking walk
repeating an edge contains a cycle, the only one in the
radius-$H$ ball about either endpoint. Let $j$ be the index
among the $h$ successes of the first move on this cycle.
For fixed $j$ there are at most $2D^{h-j}$ walks from any
given initial edge and $2D^j$ to any given final edge.
Indeed, from either end the segment up to and including move
$j$ follows the unique path to the cycle and then one of its
two directions. Its length is fixed, even if it goes round
the cycle several times, since a nonbacktracking walk cannot
leave the cycle and return. This leaves $h-j$ moves to choose
forwards, or $j$ edges backwards including the initial incoming edge.

By~\eqref{eq:turn-close} and Lemma~\ref{lem:U-spectrum} the spin
matrix at any ordinary turn has norm at most $\theta'/d$ for
some $\theta<\theta'<1/\sqrt D$. Each walk contributes a spin
matrix of norm at most $C^s(\theta'/d)^h(D/d)^{u-h}$. For fixed
$j$ we multiply this by the geometric mean $2D^{h/2}$ of the
two count bounds. Indeed the triangle inequality bounds the
operator norm by that of the matrix of block norms, to which
we apply the row and column sum bound. Summing over
$j$ and the success times gives the upper bound
\[
     2u C^s\sum_{h=0}^u\binom uh
         (\sqrt D\,\theta'/d)^h(D/d)^{u-h}
       =2u C^s\left(\frac{D+\sqrt D\,\theta'}d\right)^u .
\]
Since $\sqrt D\,\theta'<1$, choose $\rho<1$ larger than both
this base and $\rho_0$ in Lemma~\ref{lem:ordinary-power}.
The strict inequality absorbs the factor $2u$.
\end{proof}

\paragraph{Between two blocks.}
For a trail $X$ let $E(X)$ be its set of unoriented edges
and $P(X)$ its set of turns, i.e., unordered pairs of
consecutive edges. A shared stretch of $k$ edges contributes
$k$ common edges and $k-1$ common turns in either direction.

\begin{lemma}\label{lem:list-disjoint}
Let $G\in\graphset$ and let $X,Y$ be trails in $G$ of at most $H$
edges each, possibly empty. Define
\[
            r=|E(X)\cap E(Y)|-|P(X)\cap P(Y)|.
\]
Then $0\le r\le3$ and
\begin{equation}\label{eq:disjoint}
 \one_{\{E(X)\cap E(Y)=\varnothing\}}
         =(1-r)(1-r/2)(1-r/3).
\end{equation}
\end{lemma}
\begin{proof}
The graph with common edges as vertices and common turns as
edges is a subgraph of the path listing the edges of $X$.
Thus $r$ counts its components and vanishes precisely when
the trails share no edge.

Suppose they share an edge. Their union $J$ is connected and
lies in a radius-$2H$ ball, so $|E(J)|\le|V(J)|$. Let $t_v$
count the distinct turns of either trail at $v$. Each trail
pairs incident edges in a matching. Thus $t_v\le\deg_J(v)$,
with equality only for two edge-disjoint perfect matchings on at
least four incident edges. This requires two visits to $v$
in $X$ and can occur at most once, since each return uses a
distinct edge outside the first-entrance tree of $X$.
Consequently
\[
  |P(X)\cup P(Y)|=\sum_{v\in V(J)}t_v
       \le 2|E(J)|-|V(J)|+1\le |E(J)|+1.
\]
Since $|P(X)|=|E(X)|-1$ and likewise for $Y$, we get
$r=2-|E(J)|+|P(X)\cup P(Y)|\le3$.
\end{proof}

For $d\ge4$ the value $r=3$ is possible. Consider the trails
$(x,v,a,b,v,y)$ and $(x,v,b,a,v,y)$ on five distinct vertices.
They share the first edge, the triangle in opposite directions
and the last edge. They have five common edges and just two
common turns.

\paragraph{Comparing labels.}
Both~\eqref{eq:disjoint} and the factors $g_C$ in
Lemma~\ref{lem:group-expansion} involve states at different
trials. We separate these states using independent signs.

\begin{lemma}\label{lem:compare-states}
Let $g$ be a function of a tuple of states from finite sets. Suppose that
fixing the first state leaves at most $L_g$ tuples on which
$g$ is nonzero. Then $g$ is a sum of at most $L_g$ expectations
of products of single-state functions, with the product of
their supremum norms at most $\|g\|_\infty$ in each term.
\end{lemma}
\begin{proof}
For each first state list the possible tuples, padding the
list with zero weights. For a fixed index use its weight at
the first state and compare each other state to the value
specified by the first. To make one comparison, sample a family
$\rv\epsilon=(\rv\epsilon_a)_a$ of independent signs indexed by the
possible labels, each uniform on $\{-1,+1\}$. For any two labels $x,y$,
\[
           \one_{\{x=y\}}=\E_{\rv\epsilon}[\rv\epsilon_x\rv\epsilon_y].
\]
Use an independent family of signs for each comparison.
\end{proof}

\begin{lemma}\label{lem:trail-restriction}
In $u\le m$ trials with $s$ restrictions as in
Lemma~\ref{lem:short-trail}, require the successful moves to
form a trail. Multiply each term by functions $g$ as in
Lemma~\ref{lem:compare-states} of the initial state and states
at prescribed successes. The resulting matrix has norm at most
\begin{equation}\label{eq:one-bound}
 C^{s+1}(m+2)^{O((1+u/H)^2)}\rho^u
                    \prod_g L_g\|g\|_\infty ,
\end{equation}
where $\rho$ is as in Lemma~\ref{lem:short-trail}.
\end{lemma}
\begin{proof}
Apply Lemma~\ref{lem:compare-states} to each $g$. After taking
out the displayed tuple factors it suffices to treat single-state
multipliers of modulus at most one. Absorb them into the
prescribed moves or a diagonal matrix at the start.

Split the trials into $p=\lceil u/H\rceil$ consecutive blocks
of at most $H$ trials. Require a trail in each block and
multiply~\eqref{eq:disjoint} over the pairs of blocks.
Expand each common-edge count by choosing a trial in each
block, requiring both to succeed and comparing their
unoriented edges. For a common turn, compare instead the
unordered pairs of incoming and outgoing edges at the two
trials, again ignoring orientation. An idle trial leaves the
state unchanged, so the incoming edge comes from the previous
success unless this is the first success in the block.
To exclude that case multiply at each of the two trials by
\[
          1-\one_{\{\text{all earlier trials in its block are idle}\}}.
\]
For each comparison use fresh signs as in
Lemma~\ref{lem:compare-states}, multiplying the two prescribed
moves by the corresponding signs. If several comparisons use
one trial, prescribe the move just once and multiply all their
signs into its spin matrix. This preserves the norm bound at
each turn.

Each of the three linear factors in~\eqref{eq:disjoint} thus costs
$O((m+2)^2)$ terms with $O(1)$ restrictions each. Discard
conflicts and merge overlapping idle intervals before splitting
at block boundaries. This leaves $O(s+p^2)$ restrictions.
For fixed signs we can now multiply the block matrices, at
cost $C^{O(s+p^2)}\rho^u$ by Lemma~\ref{lem:short-trail}.
Sum over the $(m+2)^{O(p^2)}$ choices and average the signs
to obtain~\eqref{eq:one-bound}.
\end{proof}

\subsection{Completing the matrix estimate}\label{sec:combine}

We are now ready to prove Proposition~\ref{prop:matrix}. Recall
that the rows of $B_m$ index roots and the columns index
proposed departures.

\again{Proposition}{prop:matrix}{\matrixStatement}
\begin{proof}
Fix the two half-edge labels as in Section~\ref{sec:trail-dependence}
and write $e(v)$ for the proposed departure at $v$. For $h=0$
the coefficients are bounded by~\eqref{eq:density}, \eqref{eq:project-product}
and~\eqref{eq:component-ratio} since $\exc(\Gamma_{\{v\}})\le1$.
The columns $e(v)$ are distinct, so this part has norm $O((D/d)^m)$.

\paragraph{Specifying the trials.}
For $h\ge1$ give each choice of the $h$ success times weight
$d^{-h}(D/d)^{m-h}$ as in~\eqref{eq:direct-matrix}.
For each summand of~\eqref{eq:group-expansion} record
$\mathcal I(F)$, the successor time of each listed visit
($\bot$ at the last visit), and $A\subseteq F$ as two sets
of unordered pairs of listed times, allowing self-links.
Sum once over each distinct such specification. There are
$O(K)$ listed times including $0$ and the last visit, and
three choices per pair, giving $(m+2)^{O(K)}3^{O(K^2)}$
specifications.

Write $S_F$ for the recorded successor times other than $\bot$.
Require successes at all positive times in $\mathcal I(F)\cup S_F$
and idle trials strictly between each listed time and its
successor and after the last visit. We sum over all completions
without prescribing $h$ separately. Every completion gives the
same list $\mathcal I(F)$. Indeed, from each selected visit,
the next $b+2$ steps in either direction, up to the ends of
the trail, are fixed by the recorded successors. These also
fix all adjacencies among listed visits, hence the nonsingleton
groups of $\mathcal Q(F)$. Conversely every schedule giving
this specification satisfies the restrictions. Thus, once
the $g_C$ test the links in $F$, each summand on each trail
is counted exactly once.

\paragraph{The matrix product.}
We use Lemma~\ref{lem:trail-restriction} with $u=m$, the
$s=O(K)$ restrictions above and the functions $g_C$ for
the nonsingleton groups of $\mathcal Q(F)$. To treat the
first move like every other move, start at $r$ with an
auxiliary incoming edge $xr$. We ignore this edge in the
visit data and in the trail test. For each first move $ry$
there are exactly $D$ choices $x\ne y$, so we divide by $D$.
The initial and final matrices have nonzero entries
\[
 M_{\rm in}(r,(xr,a))=\frac{\sqrt{\pairmarg(a)}}D
      \quad(x\sim r),\qquad
 M_{\rm out}((xv,a),e(v))=\sqrt{\pairmarg(a)}
      \quad(x\sim v).
\]
Their norms are $\sqrt d/D$ and $\sqrt d$, respectively,
by disjointness of the row supports of $M_{\rm in}$ and of
the column supports of $M_{\rm out}$.

At times in $S_F$, including the first success, the move
leaves a listed visit. Its group factor $g_C$ already supplies
the departure weight, so use the spin matrix with entries
$\sqrt{\pairmarg(a)\pairmarg(b)}/d$, of norm $1/d$.
At every other success, even a prescribed one, $Q$ supplies
the same entry times~\eqref{eq:ordinary-move}.
Including $M_{\rm in}$ and $M_{\rm out}$, each visit receives
two square roots. Hence after summing over $x$, the weight
apart from the sign, the $g_C$ and the ordinary factors is
\[
                 d^{-h}(D/d)^{m-h}\prod_{i=0}^h\pairmarg(a_i).
\]
Summing over the spins gives exactly the expectation under
$\pairmarg^{\otimes(h+1)}$ in~\eqref{eq:group-expansion}.

\paragraph{Counting the tuples.}
Extend $g_C$ by zero on tuples of records that cannot occur
at the indicated times, with the given successors, on any
trail in $m$ trials. This is a condition on the tuple alone
and changes no summand on a trail. Thus for any tuple in the
support, all its successor steps and the links of $F$ in $C$
occur together on some trail. In particular the short-trail
bound in Lemma~\ref{lem:visit-links} applies throughout the support.

The prescribed links and successor steps connect the at most
$2|C|$ records in $g_C$. List them along a spanning tree. Given either end
of a tree edge, there are $O(d^{2R+2})$ choices for the other
vertex, or $O(m+1)$ for $m\le H$, and at most $dq^2$ choices
of arrival and spin, including the auxiliary edge at the root.
Thus, over the nonsingleton groups,
$\prod_C L_{g_C}$ is $(m+2)^{O(1)}$ for $m\le H$ and
$\exp(O(KR))$ otherwise, since $\sum_C|C|=O(K)$.

\paragraph{Summing the estimates.}
By Lemma~\ref{lem:group-expansion} and~\eqref{eq:one-bound},
the contribution for each specification has norm at most
\[
  C^{O(K)}(m+2)^{O((1+m/H)^2)}\rho^m
                       \exp(O(K^2))\prod_C L_{g_C}.
\]
Use $(1+m/H)^2=O(K)$ and the tuple bounds above. Summing over
the $(m+2)^{O(K)}3^{O(K^2)}$ specifications and $d^2$ label choices gives
\[
 \|B_m\|\le \rho^m
 \begin{cases}
       (m+2)^{O(1)} & m\le H,\\
       \exp(O(KR)) & m>H,
 \end{cases}
\]
since $K=o(R)$ and $\log(m+2)=O(R)$. For $m>H$ we have
$KR=O(R^{5/3})=o(m)$ by~\eqref{eq:aux}. Taking any fixed
$\rho_*\in(\rho,1)$ proves the proposition.
\end{proof}

\clearpage
\pdfbookmark[1]{References}{references}
\begingroup\small
\let\originalthebibliography\thebibliography
\renewcommand{\thebibliography}[1]{%
  \originalthebibliography{#1}\raggedright\setlength{\itemsep}{.45pt}}
\bibliographystyle{alpha}
\bibliography{Sampling_intro}
\endgroup

\clearpage
\appendix

\section{The partition function and the planted distribution}\label{sec:partition}

We prove the partition function bounds in Lemma~\ref{lem:normal}
and the local estimate in Lemma~\ref{lem:local-prescription}
used to transfer tree estimates to the graph.

For the analysis we use the configuration model. At each vertex
$v$ attach $d$ half-edges $(v,1),\ldots,(v,d)$, with local labels
$1,\ldots,d$. Write $\rPair\sim\mathbb P_n$ for a uniform pairing
of the $dn$ half-edges. Each pair gives one edge, and we retain
loops and repeated edges. Conditional on simplicity, forgetting
the half-edge labels gives
$\cG_{n,d}$, since each simple graph has $(d!)^n$ representations.
Write $a_n(t)=\E_{\mathbb P_n}[Z_{\rPair}(t)]$ for the first moment.
For $t\in[0,1]$ define the planted distribution on pairings
and configurations by
\begin{equation}\label{eq:planted}
 \Prb_{\pl,t}(G,\sigma)=\mathbb P_n(G)w_{G,t}(\sigma)/a_n(t).
\end{equation}
Equivalently, sample $\rPair=G$ with probability
$\mathbb P_n(G)Z_G(t)/a_n(t)$ and then sample $\rsigma$ from
$\mu_{G,t}$. By Lemma~\ref{lem:part-moments} below, under \REC,
\MAX\ and \SUP, $a_n(t)>0$ for all $t\in[0,1]$ and all sufficiently
large $n$.

To evaluate local probabilities we compute the same first moment
twice, with and without the prescribed spins and edges. This gives
a relative estimate even when some interactions approach zero.
For one configuration we use \MAX\ for the global maximum and
$\theta<1$ for primitivity. For the lower bound on $Z_{\rPair}(t)$ we
analyse a restricted second moment near the product distribution
$\spinmarg\otimes\spinmarg$. Here \MAX\ controls perturbations of the
two marginals and $D\theta^2<1$ controls perturbations preserving both.
Together they make the quadratic term strictly negative.
We use \REC\ to show that the square root of the restricted sum
approximates $Z_{\rPair}(t)$ in mean and has a bounded derivative
in mean square up to $t_N$. Conditioning on the numbers of short
cycles gives a common lower bound on a fixed finite set of
temperatures. The derivative bound lets us pass to the whole interval.
In this appendix we need $\tr(\matP^3)>0$ only to ensure positivity
of the limiting factors for these cycles on simple graphs.

For completeness,~\eqref{eq:freeenergy} for the uniform simple graph
follows from Lemmas~\ref{lem:normal} and~\ref{lem:part-moments}.
The former gives $\E_{\cG_{n,d}}[Z_{\rG}(1)]\ge(1-o(1))/\log L$. The latter
gives $a_n(1)=O(1)$, so $\E_{\cG_{n,d}}[Z_{\rG}(1)]=O(1)$ since the probability
of simplicity is bounded away from zero~\cite{Janson}.
Use~\eqref{eq:normalisation} and \MAX\ to obtain the claimed limit.

\subsection{Properties of the interpolation}\label{sec:properties}

Recall from Section~\ref{sec:algorithm} that
$\matM_t(i,j)=(\spinmarg(i)\spinmarg(j))^{1/d}\matK_t(i,j)$
and that $\refmu_t$ is the broadcast distribution on $\TT$ with
root distribution $\spinmarg$ and transition matrix $\matP_t$
from~\eqref{eq:path}.

\begin{lemma}\label{lem:path}
For every $t\in[0,1]$, $\cavmarg$ is a cavity marginal for $\matM_t$
and the corresponding broadcast distribution is $\refmu_t$.
Each of \REC, \MAX\ and \SUP\ holds for $(\matM_t,\cavmarg)$
whenever it holds for $(\matM,\cavmarg)$.
\end{lemma}
\begin{proof}
Recall that $D=d-1$ and $p=d/(d-1)$. Since
$\cavmarg(j)\propto\spinmarg(j)^{1/p}$ and $\matP_t$ has row sums
one, $\sum_j\matM_t(i,j)\cavmarg(j)\propto\spinmarg(i)^{1/d}$.
Thus $\cavmarg$ satisfies~\eqref{eq:cavity-fixed-point} for
$\matM_t$, and~\eqref{eq:general-tree-data} gives $\spinmarg$
and $\matP_t$ as the root distribution and broadcasting matrix.
Every positive entry of $\matM$ remains positive in $\matM_t$,
so \SUP\ is preserved.

\emph{Preservation of \MAX.}
Write $\ip fg=\sum_i\spinmarg(i)f(i)g(i)$. For $x_i=\cavmarg(i)f(i)$
with $f\ge0$ nonzero, the quotient in~\eqref{eq:freeenergy} becomes
\begin{equation}\label{eq:path-quotient}
 \frac{x^{\mathsf T}\matM_t x}{\|x\|_p^2}
 =\frac{\ip f{\matP_t f}}{(\sum_i\spinmarg(i)f(i)^p)^{2/p}} .
\end{equation}
The right-hand side is affine in $t$ and equals one at $f=1$.
At $t=1$, $\matM_1$ is a scalar multiple of $\matM$ by
Footnote~\ref{fn:scaling}. Thus \MAX\ gives a unique maximum up
to scaling at $f=1$, with negative definite Hessian on the
subspace $\{g:\ip g1=0\}$. Indeed, the map $f\mapsto x/\|x\|_1$
has nonsingular derivative from this subspace to the tangent
space at $\cavmarg$. At $t=0$ the numerator is $\ip f1^2$, so
strict convexity of $z\mapsto z^p$ gives the same maximisers.
For $f=1+sg$ with $\ip g1=0$, the quotient expands as
\[
 1+s^2\big(\ip g{\matP_t g}-\ip gg/D\big)+O_g(s^3).
\]
Since $\matP_0g=0$, this gives strict curvature at $t=0$.
Affinity now gives \MAX\ throughout the interpolation, with
uniformly negative definite Hessian. Taking $g$ to be an
eigenfunction also gives
\begin{equation}\label{eq:path-spectrum}
 D\lambda<1\quad\text{for every eigenvalue $\lambda$ of $\matP_t$
 on the subspace of functions of mean zero under $\spinmarg$.}
\end{equation}

\emph{Preservation of \REC.}
For $\ip g1=0$ we have $\matP_t g=t\matP g$, so the strict spectral
inequality in \REC\ is preserved. We show separately that
non-reconstruction of $\refmu_1$ implies non-reconstruction of
$\refmu_t$, without any spectral assumption.

Sample $\rsigma^{(1)}\sim\refmu_1$ and cut each edge independently
with probability $1-t$. Retain the spins in the component of
$\varrho$. In every other component start an independent broadcast
with transition matrix $\matP$ and root distribution $\spinmarg$
at its vertex nearest $\varrho$. By~\eqref{eq:path}, the resulting
configuration $\rsigma^{(t)}$ has distribution $\refmu_t$.
Let $\rv p_{t,h}=\refmu_t(\rsigma^{(t)}_\varrho\in\cdot\mid
\rsigma^{(t)}_{\partial\TT_h})$ be the conditional
distribution of the root spin. The new level $h$ depends only on
the original level $h$, the cuts and independent randomness.
Write $\E_{\rm cpl}$ for expectation under this joint distribution
of $\rsigma^{(1)}$ and $\rsigma^{(t)}$. Since the root spin stays fixed,
\[
 \rv p_{t,h}=\E_{\rm cpl}\big[\rv p_{1,h}\mid\rsigma^{(t)}_{\partial\TT_h}\big].
\]
By Jensen's inequality and~\eqref{eq:non-reconstruction},
\begin{equation}\label{eq:path-posterior}
 \sup_{0\le t\le1}\E_{\refmu_t}\|\rv p_{t,h}-\spinmarg\|_{\TV}
    =\E_{\refmu_1}\|\rv p_{1,h}-\spinmarg\|_{\TV}\longrightarrow0
    \quad\text{as }h\to\infty .
\end{equation}
This proves non-reconstruction uniformly in $t$.
\end{proof}

\subsection{The first moment and a restricted second moment}

For the rest of Appendix~\ref{sec:partition} we assume \REC,
\MAX\ and \SUP. For fixed $\sigma,\tau\in[q]^n$, let $\nu_\sigma$
and $\nu_{\sigma,\tau}$ be the distributions of $\sigma_{\rv v}$
and $(\sigma_{\rv v},\tau_{\rv v})$, respectively, for $\rv v$ uniform
on $[n]$. These are the empirical distributions of the spins and
spin pairs. Fix a sufficiently small constant $\varepsilon>0$ and set
\[
 \mathcal O=\{(\sigma,\tau)\in[q]^n\times[q]^n:
           \norm{\nu_{\sigma,\tau}-\spinmarg\otimes\spinmarg}_\infty\le\varepsilon\}.
\]
This set is symmetric in $\sigma,\tau$. Define
\begin{equation}\label{eq:part-restricted}
 Z^{(2)}_G(s,t)=\sum_{(\sigma,\tau)\in\mathcal O}w_{G,s}(\sigma)w_{G,t}(\tau),
 \qquad F_G(t)=\sqrt{Z^{(2)}_G(t,t)}\le Z_G(t).
\end{equation}
Recall that $D=d-1$ and that $1,\vartheta_2,\ldots,\vartheta_q$ are
the eigenvalues of $\matP$. Write
\[
 a(t)=\prod_{i=2}^q(1-Dt\vartheta_i)^{-1/2},\qquad
 \lambda_j=\frac{D^j}{2j},\qquad
 \delta_j(t)=\tr(\matP_t^j)-1=\sum_{i=2}^q(t\vartheta_i)^j
 \quad(j\ge1).
\]
By~\eqref{eq:path-spectrum}, $a$ is positive and continuous on $[0,1]$.
Also $\sum_j\lambda_j\sup_t|\delta_j(t)|^2<\infty$ since $D\theta^2<1$.

\begin{lemma}\label{lem:part-moments}
Let $\rPair\sim\mathbb P_n$. For sufficiently small fixed
$\varepsilon>0$ and the restriction in~\eqref{eq:part-restricted},
uniformly in $s,t\in[0,1]$,
\begin{align*}
 a_n(t)&=a(t)+o(1),\qquad
 \big|\partial_s\partial_t\E_{\mathbb P_n} Z^{(2)}_{\rPair}(s,t)\big|=O(1),\\
 \E_{\mathbb P_n} Z^{(2)}_{\rPair}(s,t)
   &=a(s)a(t)\exp\left(\sum_{j\ge1}\lambda_j\delta_j(s)\delta_j(t)\right)+o(1).
\end{align*}
\end{lemma}
\begin{proof}
Use the single alphabet for $Z_G(t)$ and the product alphabet for
$Z^{(2)}_G(s,t)$. Their sizes, vertex distributions and transitions are
\[
 (m,\omega,\matT)=(q,\spinmarg,\matP_t)
 \quad\text{and}\quad
 (q^2,\spinmarg\otimes\spinmarg,\matP_s\otimes \matP_t).
\]
Write $\rho_{\matT}(i,j)=\omega_i\matT_{ij}$. For an integer $b\ge1$ let
$\rv N^{\rm v}_b$ be the count vector of $b$
independent samples from $\omega$. Let $\rv N^{\rm e}_{dn}$ count the
symbols at both ends of $dn/2$ independent ordered pairs sampled
from $\rho_{\matT}$. Denote probabilities for these independent
vertex samples and independent edge samples by $\Prb_\omega$
and $\Prb_{\rho_{\matT}}$, respectively.
Let $z$ be the empirical distribution $\nu_\sigma$ or $\nu_{\sigma,\tau}$,
respectively. Sum over all $z$ for the first moment and those
allowed by~\eqref{eq:part-restricted} for the second. Each such $z$
contributes
\begin{equation}\label{eq:part-mult}
 \Prb_\omega(\rv N^{\rm v}_n=nz)\,
 \frac{\Prb_{\rho_{\matT}}(\rv N^{\rm e}_{dn}=dnz)}{\Prb_\omega(\rv N^{\rm v}_{dn}=dnz)} .
\end{equation}
Indeed, order the half-edges uniformly and pair consecutive entries.
Their symbols have the distribution of independent samples from $\omega$
conditioned on their counts $dnz$. The edge factors change the
unconditioned distribution of each pair from $\omega\otimes\omega$ to $\rho_{\matT}$.

\emph{A single integral for both moments.}
Write $\operatorname{KL}(z\Vert\omega)=\sum_i z_i\log(z_i/\omega_i)$,
with $0\log0=0$, and take $g_i=(z_i/\omega_i)^{D/d}$.
For $\varphi\in[-\pi,\pi]^{m-1}$ set $\varphi_m=0$ and define
\[
 R(z,\varphi)=\sum_{ij}\rho_{\matT}(i,j)g_i g_j
     \exp\big(\mathrm i(\varphi_i+\varphi_j-2z^\top \varphi)\big).
\]
Integrating $R^{dn/2}$ over this cube against $d\varphi/(2\pi)^{m-1}$
selects exactly the terms with counts $dnz$. Their common multiplier
is $\prod_i g_i^{dnz_i}=\exp(nD\operatorname{KL}(z\Vert\omega))$,
using $0^0=1$.
Thus~\eqref{eq:part-mult} equals
\begin{equation}\label{eq:part-integral}
 b_n(z)\int R(z,\varphi)^{dn/2}\frac{d\varphi}{(2\pi)^{m-1}},
 \qquad
 b_n(z)=\frac{\Prb_\omega(\rv N^{\rm v}_n=nz)\emm^{n\operatorname{KL}(z\Vert\omega)}}
               {\Prb_\omega(\rv N^{\rm v}_{dn}=dnz)\emm^{dn\operatorname{KL}(z\Vert\omega)}}.
\end{equation}
By Stirling's formula $b_n$ is uniformly bounded, since each positive
count is multiplied by $d$ in the denominator. Near $\omega$ we have
$b_n(z)=d^{(m-1)/2}(1+O(n^{-1}))$.

\emph{The quadratic term.}
Let $L^2_0(\omega)$ be the subspace of $L^2(\omega)$ consisting of
functions of mean zero under $\omega$. Set $u=z/\omega-1$ coordinatewise,
$v=\varphi-(\omega^\top \varphi)1$ and $\mathcal R=\Id-D\matT$.
On $L^2_0(\omega)$ the eigenvalues of $\matT$ are uniformly in
$(-1,1/D)$ by~\eqref{eq:path-spectrum} and $D\theta^2<1$, since the additional
eigenvalues for the product are $st\vartheta_i\vartheta_k$ with
$i,k\ge2$. Expanding $g_i=(1+u_i)^{D/d}$ and the exponential gives
\begin{align*}
 R(z,\varphi)=1
  &-\frac{D}{d^2}\langle u,\mathcal R u\rangle_\omega
   -\langle v,(\Id+\matT)v\rangle_\omega
   -\frac{2\mathrm i}{d}\langle v,\mathcal R u\rangle_\omega
   +O((\norm u_2+\norm v_2)^3).
\end{align*}
Indeed, $\varphi_i+\varphi_j-2z^\top\varphi
=v_i+v_j-2\langle u,v\rangle_\omega$, so the last term contributes
$-2\mathrm i\langle u,v\rangle_\omega$ at second order.
Since $\mathcal R$ and $\Id+\matT$ are positive definite on $L^2_0(\omega)$, there is $c>0$ such that
\begin{equation}\label{eq:part-global}
             |R(z,\varphi)|\le\exp(-c(\norm u_2^2+\norm v_2^2)).
\end{equation}
This holds for every retained $z$ and the whole cube. To see this,
$|R(z,\varphi)|\le R(z,0)$, and on the single alphabet
$R(z,0)<1$ for $z\ne\omega$ by \MAX, Lemma~\ref{lem:path}
and~\eqref{eq:path-quotient}, since
$\sum_i\omega_i g_i^{d/D}=1$. On the product alphabet the expansion
at $\varphi=0$ suffices for small $\varepsilon$. At $z=\omega$, writing
$f_i=\emm^{\mathrm i \varphi_i}$ and $a=\sum_i\omega_i f_i$ gives
$|R(\omega,\varphi)|\le |a|^2+\theta(1-|a|^2)$ by applying
the spectral bound on $L^2_0(\omega)$ to $f-a$. Equality to one forces all phases
equal, hence $\varphi=0$. The retained simplex, the phase cube and the parameter square are
compact, so the bound extends uniformly away from $(\omega,0)$.

\emph{Summing the profiles.}
The set of retained $z$ is independent of $s,t$. The integrands are
polynomials in these parameters even at the endpoints. The first
and mixed parameter derivatives of $R$ are
$O(\norm u_2^2+\norm v_2^2)$ since its constant and linear terms
are independent of $s,t$. By~\eqref{eq:part-global}, $R^{dn/2}$
and its mixed derivative are therefore bounded by
$C\exp(-c'n(\norm u_2^2+\norm v_2^2))$, absorbing a quadratic
polynomial in $n(\norm u_2^2+\norm v_2^2)$ into the exponential.
In~\eqref{eq:part-integral} the sum over $z$ costs $O(n^{(m-1)/2})$
and the integral contributes $O(n^{-(m-1)/2})$. This proves the
derivative bound.

Each retained region contains a fixed neighbourhood of $\omega$.
Rescale $(u,v)$ by $\sqrt n$. Locally the first $m-1$ coordinates
of $\sqrt n(z-\omega)$ lie on a translate of
$n^{-1/2}\mathbb Z^{m-1}$, with the last coordinate determined
by their sum. The uniform Gaussian bound justifies
passing to the Riemann integral on $L^2_0(\omega)^2$ with integrand
\[
 \exp\left(-\frac D{2d}\langle u,\mathcal R u\rangle_\omega
  -\frac d2\langle v,(\Id+\matT)v\rangle_\omega
  -\mathrm i\langle v,\mathcal R u\rangle_\omega\right).
\]
The grid, Jacobians and limiting prefactor are independent of
$\matT$. Integrating first in $u$ gives a factor
$\det_{L^2_0(\omega)}(\mathcal R)^{-1/2}$ times a constant and leaves a
Gaussian in $v$ with matrix
$d(\Id+\matT)+(d/D)\mathcal R=(d^2/D)\Id$.
For $\matT_{ij}=\omega_j$ the total tends to one by multinomial
concentration and $\mathcal R=\Id$ on $L^2_0(\omega)$. Thus the desired limit is
$\det_{L^2_0(\omega)}(\mathcal R)^{-1/2}$ uniformly. For one configuration this
is $a(t)$. For two, the extra factor beyond $a(s)a(t)$ is
$\prod_{i,k\ge2}(1-Dst\vartheta_i\vartheta_k)^{-1/2}$, whose logarithm
expands absolutely to $\sum_{j\ge1}\lambda_j\delta_j(s)\delta_j(t)$.
\end{proof}

\subsection{Prescribing vertices and edges}\label{sec:counts}

Recall the planted distribution $\Prb_{\pl,t}$ in~\eqref{eq:planted}. The next
estimate applies to a prescribed subgraph even when some of its
interaction weights tend to zero.

\begin{lemma}\label{lem:local-prescription}
Assume \REC, \MAX\ and \SUP. For $(\rPair,\rsigma)\sim\Prb_{\pl,t}$
prescribe spins $\xi$ on $v$ distinct labelled vertices and
a set $\Gamma$ of $e$ disjoint pairs of their labelled half-edges.
Write $\Prb_{\pl,t}(\Gamma,\xi)$ for the probability of these
prescriptions. Uniformly for $0\le t\le1$ and $v+e\le n^{1/10}$,
\[
 \Prb_{\pl,t}(\Gamma,\xi)
  =(1+o(1))(dn)^{-e}\prod_{u\in V(\Gamma)}\spinmarg(\xi_u)
       \prod_{uw\in E(\Gamma)}\matK_t(\xi_u,\xi_w).
\]
Here $V(\Gamma)$ includes all $v$ vertices, even isolated ones.
The estimate remains valid after summation against any nonnegative
coefficients.
\end{lemma}
\begin{proof}
We prove the estimate simultaneously for the single alphabet and
for the joint symbols of a pair of configurations. In the latter
case use the distribution on pairings and pairs of configurations
\begin{equation}\label{eq:pair-distribution}
 \mathbb Q_t(G,\sigma,\tau)=
 \frac{\mathbb P_n(G)w_{G,t}(\sigma)w_{G,t}(\tau)\one_{\mathcal O}(\sigma,\tau)}
      {\E_{\mathbb P_n} Z^{(2)}_{\rPair}(t,t)} .
\end{equation}
Write $m$ for the alphabet size and $B_n$ for the normalising
constant, $a_n(t)$ or $\E_{\mathbb P_n} Z^{(2)}_{\rPair}(t,t)$, respectively. Use
\[
 (\omega,\matT)=(\spinmarg,\matP_t)
 \quad\text{or}\quad
 (\omega,\matT)=(\spinmarg\otimes\spinmarg,\matP_t\otimes\matP_t).
\]
Write $\Prb_\star$ for $\Prb_{\pl,t}$ on the single alphabet
and $\mathbb Q_t$ on the product alphabet. Set $K_{ij}=\matT_{ij}/\omega_j$ and
$w_\Gamma(\xi)=\prod_{u\in V(\Gamma)}\omega_{\xi_u}
\prod_{uw\in E(\Gamma)}K_{\xi_u\xi_w}$. We show that
\begin{equation}\label{eq:part-fixed}
 \Prb_\star(\Gamma,\xi)=(1+o(1))(dn)^{-e}w_\Gamma(\xi)
 \qquad (v+e\le n^{1/10}).
\end{equation}
In particular the probability is zero for a zero interaction.

First require that $\Gamma$ lists \emph{all} the edges within its
$v$ prescribed vertices. We do this calculation for $v+e=O(n^{1/10})$
so that it will also apply when we prescribe further internal pairs. Under $\mathbb P_n$ the probability of
this pairing event is
\[
 p_\Gamma=(1+o(1))(dn)^{-e}.
\]
Indeed prescribing the pairs gives a factor
$\prod_{j=0}^{e-1}(dn-2j-1)^{-1}$. The probability of a further
internal pair is then $O(v^2/n)$ by a union bound. There are
$\ell=dv-2e$ remaining half-edges on these vertices, with prescribed
symbols $i_1,\ldots,i_\ell$ in some fixed order. Conditional on the
pairing event, order the $dN$ outside half-edges uniformly, where
$N=n-v$. Match the first $\ell$ to the listed half-edges in order,
then pair the others consecutively.

Apply the counting argument of~\eqref{eq:part-mult} to the symbols
on the $N$ outside vertices. For a fixed empirical distribution $z$
the ordered symbols of their half-edges are independent samples from
$\omega$ conditioned on their counts $dNz$. For each listed half-edge
of symbol $i$, multiplying by $K_{ij}$ changes the unconditioned
distribution of its partner from $\omega_j$ to $\matT_{ij}$.
Thus, writing
\[
 R_i(z,\varphi)=\sum_j\matT_{ij} g_j
                  \emm^{\mathrm i(\varphi_j-z^\top\varphi)},
\]
the probability of the exact pairing event and the prescribed
spins under $\Prb_\star$ is
\[
 \frac{p_\Gamma w_\Gamma(\xi)}{B_n}
 \sum_z b_N(z)\int R^{(dN-\ell)/2}\prod_{a=1}^{\ell}R_{i_a}
                         \frac{d\varphi}{(2\pi)^{m-1}}.
\]
Indeed the integral selects the counts $dNz$ with the same multiplier
as in~\eqref{eq:part-integral}. On the product alphabet retain $z$
when the full profile, including the prescribed symbols, satisfies
$\mathcal O$. The two profiles differ by at most $v/n$ in maximum
norm, so the region contains a fixed neighbourhood of $\omega$ and
\eqref{eq:part-global} still holds, taking $\varepsilon$ small enough
for that estimate to hold with $2\varepsilon$.

For $r=\|z-\omega\|_2+\|\varphi\|_2$ each $R_i$ equals $1+O(r)$
near $(\omega,0)$ and is bounded everywhere. Hence the integrand
has modulus at most
$\exp(-cNr^2+C\ell r)\le C'\exp(-cNr^2/2)$.
On rescaling by $\sqrt N$, the extra product tends to one uniformly
on compact sets since $\ell=o(\sqrt N)$. The same Gaussian calculation
as in Lemma~\ref{lem:part-moments} therefore gives $B_n+o(1)$ for
the sum of integrals. The estimate is uniform in the prescribed
symbols since $\ell=O(n^{1/10})$, and $B_n$ is bounded away from
zero. The factor $w_\Gamma(\xi)$ was kept outside the integral.
Thus~\eqref{eq:part-fixed} with the additional requirement has a
relative error $o(1)$ even for arbitrarily small positive prescribed
weights. Zero prescribed weights give probability zero.

Finally sum over all possible extra internal pairs. There are at
most $(dv)^{2j}/j!$ choices of $j$ pairs and each additional edge
contributes at most $\max_{i,j}K_{ij}/(dn)$. The same calculation
applies to the enlarged prescriptions since $e+j\le dv/2$.
Thus the upper bound changes by a factor at most
$\exp(O(v^2/n))=1+o(1)$, as required.
\end{proof}

We also record the corresponding estimate for the empirical symbol
distribution $\rv z$. Under $\Prb_\star=\Prb_{\pl,t}$ set
$\rv z=\nu_{\rsigma}$ and $\omega=\spinmarg$, and under
$\Prb_\star=\mathbb Q_t$ set $\rv z=\nu_{\rsigma,\rtau}$ and
$\omega=\spinmarg\otimes\spinmarg$. In both cases,
\eqref{eq:part-integral} and~\eqref{eq:part-global} give
\begin{equation}\label{eq:part-concentration}
 \Prb_\star(\norm{\rv z-\omega}_\infty>b)\le C\exp(-cnb^2)
 \qquad(b>0).
\end{equation}
Indeed on this event half of the Gaussian exponent gives the stated
decay and the other half bounds the sum of integrals by a constant.

\subsection{Testing the overlap}

We use \REC\ on a small sample of vertices. We first show that
most of these vertices have disjoint tree neighbourhoods with
little information at the boundary about their spins. We then
resample the interiors, keeping the second configuration fixed.

\begin{lemma}\label{lem:part-test}
Let $\mathcal O$ be as in~\eqref{eq:part-restricted}. Let $\Prb_\star$
be either $\Prb_{\pl,t}$ in~\eqref{eq:planted} or $\mathbb Q_t$
in~\eqref{eq:pair-distribution}. Sample $\rPair$ from the pairing
marginal of $\Prb_\star$. Given $\rPair=G$, take two independent
samples from the conditional distribution of the spins under
$\Prb_\star$. More precisely,
\begin{itemize}
\item for $\Prb_{\pl,t}$, sample $\rsigma,\rtau$ independently from $\mu_{G,t}$,
\item for $\mathbb Q_t$, sample two pairs independently from
$\mu_{G,t}^{\otimes 2}(\cdot\mid\mathcal O)$ and let $\rsigma,\rtau$
be their respective first coordinates.
\end{itemize}
Write $\Prb_\star^{\rm test}$ for the joint distribution of the pairing
and both samples. In both cases, uniformly in $t\in[0,1]$,
\[
             \Prb_\star^{\rm test}((\rsigma,\rtau)\notin\mathcal O)\le n^{-\omega(1)} .
\]
\end{lemma}
\begin{proof}
Fix $a,b\in[q]$ and sample $k=\lceil\log^2 n\rceil$ independent
uniform vertices $\rv v_1,\dots,\rv v_k$ from $[n]$, independently
of the pairing and both samples under $\Prb_\star^{\rm test}$. Define
$f(v)=\one_{\{\rtau_v=b\}}(\one_{\{\rsigma_v=a\}}-\spinmarg(a))$.
By Hoeffding's inequality given the configurations, and by
\eqref{eq:part-concentration} for the marginal of $\rtau$,
\[
 \left|\nu_{\rsigma,\rtau}(a,b)-\spinmarg(a)\spinmarg(b)
               -\frac1k\sum_{\ell=1}^k f(\rv v_\ell)\right|
             \le\varepsilon/2
\]
except with probability $n^{-\omega(1)}$.

Explore to fixed depth $h$ from each test vertex in turn.
Use breadth-first order, breaking ties by half-edge labels
independently of the spins. At each vertex of depth less
than $h$, query the half-edges whose
partners have not yet been exposed. Reveal the full symbol of
the first sample at each new vertex. Stop and reject the current
search if any vertex, including the test vertex itself, has already
been seen. If the search from $\rv v_\ell$ is accepted, let $p_\ell$ be the root
posterior under $\refmu_t$ given the level-$h$ spins of
$\rsigma$, using $\spinmarg$ for impossible data. Set
$\Delta_\ell=\|p_\ell-\spinmarg\|_\infty$ on acceptance and
$\Delta_\ell=1$ on rejection.

By~\eqref{eq:path-posterior} we can fix $h$ so that the expected
deviation under $\refmu_t$ is at most $\varepsilon/16$ for all $t$. Conditional on the
preceding searches, without revealing the second sample,
the probability of acceptance with any specified symbols is $1+o(1)$
times their probability under $\refmu_t$ or $\refmu_t^{\otimes 2}$ on
$\TT_h$, respectively. Indeed the
record so far prescribes only $O_h(k)$ vertices, spins and pairs.
These prescriptions determine the searches, including any
rejections, once the previous test vertices are fixed. Divide
\eqref{eq:part-fixed} for the enlarged record by the same formula
for the old one. We condition on records of positive probability.
An extension with a zero interaction has probability zero and
the relative estimate is uniform for the others. There are
$n-O_h(k)$ choices for a new test vertex
and $dn-O_h(k)$ for each new vertex and its entering half-edge.
These cancel the factors $1/n$ and $(dn)^{-1}$ up to $1+o(1)$,
leaving $\omega$ at the root and $\omega_j K_{ij}=\matT_{ij}$ along
each edge. In either case the chosen coordinate has transition
$\matP_t$. Hence rejection has conditional probability $o(1)$ and
the conditional mean of $\Delta_\ell$ is at most $\varepsilon/8$.
Azuma's inequality gives $\sum_\ell\Delta_\ell\le k\varepsilon/4$
except with probability $n^{-\omega(1)}$.

Now condition only on the pairing, the test vertices, the second
sample and the first sample except for $\rsigma$ inside the accepted
trees, keeping their frontiers fixed. The interiors are determined
by the graph and test vertices, have no edges between them and
contain $O_h(k)$ vertices. In the pair case, except on an exterior
of probability $n^{-\omega(1)}$, some filling satisfies the overlap
restriction with tolerance $\varepsilon/2$ by~\eqref{eq:part-concentration}.
Changing the filling alters each empirical frequency by at most
$O_h(k/n)<\varepsilon/2$, so every filling satisfies the restriction
with tolerance $\varepsilon$. Thus the accepted root spins are conditionally independent with
distributions $p_\ell$, since $\refmu_t$ on $\TT_h$ and $\mu_{G,t}$
use the same vertex and edge factors. Their contributions to the test sum deviate
from their conditional mean by at most $k\varepsilon/4$ except with
probability $n^{-\omega(1)}$, by Hoeffding's inequality. The mean
itself and the rejected contributions together have modulus at most
$\sum_\ell\Delta_\ell$. Combining the bounds and taking a union
bound over $a,b$ proves the lemma.
\end{proof}

\subsection{Controlling the derivative}

Without the overlap restriction, differentiating each copy of the
partition function once would give $Z_G'(t)^2$. We show that for
the restricted sum this calculation still gives $F_G'(t)^2$ up to
a small error in expectation.

\begin{lemma}\label{lem:part-deriv}
Let $F_G(t)=\sqrt{Z^{(2)}_G(t,t)}$ as in~\eqref{eq:part-restricted}.
For $\rPair\sim\mathbb P_n$ and $t_N=1-n^{-2}$,
\[
 \sup_{0\le t\le1}\E_{\mathbb P_n}[Z_{\rPair}(t)-F_{\rPair}(t)]\le n^{-\omega(1)},
 \qquad \sup_{0\le t\le t_N}\E_{\mathbb P_n}[F_{\rPair}'(t)^2]=O(1).
\]
\end{lemma}
\begin{proof}
For the first assertion use
$Z_G(t)-F_G(t)\le Z_G(t)\mu_{G,t}^{\otimes2}(\mathcal O^c)$
and take expectation over $\rPair\sim\mathbb P_n$, interpreting
the right side as zero when $Z_G(t)=0$. By~\eqref{eq:planted}, the
expectation of the right side is $a_n(t)$ times the probability
in Lemma~\ref{lem:part-test} with $\Prb_\star=\Prb_{\pl,t}$.

Fix $0\le t\le t_N$. All weights are positive and the set
$\mathcal O$ is nonempty for large $n$. Write $A=Z^{(2)}_G(t,t)$ and
$h(\sigma)=\partial_t\log w_{G,t}(\sigma)=-\HH_t(\sigma)/(1-t)$, so
$\|h\|_\infty=O(n^3)$ by~\eqref{eq:energy}.
Given $\rPair=G$, take two independent pairs $(\rsigma,\rtau)$ and
$(\rsigma',\rtau')$ from $\mu_{G,t}^{\otimes 2}(\cdot\mid\mathcal O)$,
the conditional distribution under $\mathbb Q_t$.
Write $\E_G$ for expectation over these two pairs. By symmetry of $\mathcal O$,
\begin{align*}
 F_G'(t)^2&=A\big(\E_G h(\rsigma)\big)^2=A\,\E_G[h(\rsigma)h(\rsigma')],\\
 \left.\partial_s\partial_t Z^{(2)}_G(s,t)\right|_{s=t}
          &=A\,\E_G[h(\rsigma)h(\rtau)].
\end{align*}
On the event $\mathcal D=\{(\rsigma,\rsigma'),(\rtau,\rtau')\in\mathcal O\}$
the two expectations of products agree after inserting $\one_{\mathcal D}$.
Indeed exchanging $\rtau$ and $\rsigma'$ preserves the four restrictions
and the product of the four weights. The error is therefore bounded
by $2A\|h\|_\infty^2\E_G[\one_{\mathcal D^c}]$. By
\eqref{eq:pair-distribution} and Lemma~\ref{lem:part-test}
with $\Prb_\star=\mathbb Q_t$,
\[
 \E_{\mathbb P_n}\!\left[A\,\E_G[\one_{\mathcal D^c}]\right]
 \le \E_{\mathbb P_n}[A]\,n^{-\omega(1)}=n^{-\omega(1)}.
\]
Here both coordinates satisfy the same estimate by symmetry.
In particular,
\[
 \E_{\mathbb P_n}\!\left[
 \left|F_{\rPair}'(t)^2-
  \left.\partial_s\partial_t Z^{(2)}_{\rPair}(s,t)\right|_{s=t}\right|
 \right]\le n^{-\omega(1)}.
\]
It now suffices to bound the expectation of the mixed derivative,
which is precisely the estimate in Lemma~\ref{lem:part-moments}.
\end{proof}

\subsection{Conditioning on short cycles}\label{sec:cycle-conditioning}

The same short cycles contribute at every temperature.
We use them to bound the partition function from below on any
fixed finite grid, then apply the derivative estimate between
grid points.

We are now ready to prove Lemma~\ref{lem:normal}. Recall that the
uniform pairing conditioned on simplicity gives $\cG_{n,d}$.

\again{Lemma}{lem:normal}{\normalStatement}
\begin{proof}
Let $\rPair\sim\mathbb P_n$. Write $\mathcal S$ for simplicity
and $\rv F_n(t)=F_{\rPair}(t)$.
We first bound the probability that $\rv F_n$ is small somewhere
on a fixed finite grid. The bound will be independent of the
number of grid points, since the same short cycles control all
temperatures.

\paragraph{Cycle counts.}
Let $\rv C_{j,n}$ count cycles of length $j$ in the pairing,
including loops for $j=1$ and unordered pairs of parallel edges
for $j=2$. Longer cycles use distinct vertices and specified edges,
up to rotation and reversal. For fixed $m\ge2$ write
$\rv C_n=(\rv C_{j,n})_{j\le m}$. Under $\mathbb P_n$ these counts
converge jointly to independent Poisson variables
$\rv\xi^{(m)}=(\rv\xi_j)_{j\le m}$ of means $\lambda_j$. Under
$\Prb_{\pl,t}$ the same holds with means $\lambda_j(1+\delta_j(t))$.

Write $(a)_k=\prod_{i=0}^{k-1}(a-i)$. For a factorial product $\prod_{j\le m}(\rv C_{j,n})_{k_j}$
let $\ell=\sum_{j\le m}jk_j$. There are
$(n)_\ell[d(d-1)]^\ell\prod_{j\le m}(2j)^{-k_j}$
ordered lists of vertex-disjoint cycles. At each vertex we choose
incoming and outgoing half-edges and divide by the $2j$ representations
per cycle, also for $j=1,2$. By~\eqref{eq:part-fixed} the spin sum
for a cycle of length $j$ is $\tr(\matP_t^j)=1+\delta_j(t)$.
Thus the disjoint lists contribute
$\prod_{j\le m}[\lambda_j(1+\delta_j(t))]^{k_j}+o(1)$ under
$\Prb_{\pl,t}$. Overlapping lists have finitely many union types,
each with more edges than vertices, and contribute $O(1/n)$
by~\eqref{eq:part-fixed}. Take $t=0$ for the ordinary pairing.
The factorial moment criterion gives both limits. In particular
$\mathbb P_n(\mathcal S)\to\emm^{-\lambda_1-\lambda_2}>0$.

\paragraph{How much of the second moment the cycles explain.}
Let $\Prb_{\rm Pois}=\bigotimes_{j\ge1}\mathrm{Pois}(\lambda_j)$ be
the distribution of the independent Poisson variables
$(\rv\xi_j)_{j\ge1}$, and write $\E_{\rm Pois}$ for expectation
under $\Prb_{\rm Pois}$. For
$c=(c_j)_{j\le m}$ the density of the limiting planted counts
relative to the ordinary counts is
\[
 U_{m,t}(c)=\prod_{j\le m}(1+\delta_j(t))^{c_j}
              \emm^{-\lambda_j\delta_j(t)},\qquad 0^0=1 .
\]
Set $\rv Y_n(t)=\rv F_n(t)/a(t)$ and
$s_m(t)=\sum_{j\le m}\lambda_j\delta_j(t)^2$,
$s_\infty(t)=\lim_m s_m(t)$. For fixed $t,m$ and any bounded
function $f$ of the first $m$ counts, Lemma~\ref{lem:part-deriv}
and the cycle limits give
\[
 \E_{\mathbb P_n}[\rv Y_n(t) f(\rv C_n)]
 =\frac{a_n(t)}{a(t)}\E_{\pl,t}[f(\rv C_n)]+o(1)
 \longrightarrow \E_{\rm Pois}[U_{m,t}(\rv\xi^{(m)}) f(\rv\xi^{(m)})].
\]
Indeed we can replace $\rv F_n(t)$ by $Z_{\rPair}(t)$ in this
expectation with error $o(1)$, and the counts take values in a
discrete space. By the Poisson formula,
$\E_{\rm Pois}[U_{m,t}(\rv\xi^{(m)})^2]=\emm^{s_m(t)}$.
For $f=\min\{U_{m,t},K\}$ expand the square and apply
Lemma~\ref{lem:part-moments} to obtain
\[
 \lim_{K\to\infty}\lim_{n\to\infty}
 \E_{\mathbb P_n}[(\rv Y_n(t)-f(\rv C_n))^2]
       =\emm^{s_\infty(t)}-\emm^{s_m(t)}.
\]
Here the truncation lets us take the limit in $n$ using only
bounded functions of the counts. The right side tends to zero
as $m\to\infty$.

\paragraph{A common lower bound on a finite grid.}
On $\mathcal S_\infty=\{\rv\xi_1=\rv\xi_2=0\}$ the first two
factors of $U_{m,t}(\rv\xi^{(m)})$ are bounded away from zero
even if the planted loop mean vanishes. For $j\ge3$ write the
logarithm of the $j$th factor, with $\delta=\delta_j(t)$, as
\[
  (\rv\xi_j-\lambda_j)\log(1+\delta)
           +\lambda_j(\log(1+\delta)-\delta).
\]
For every $j\ge3$, the loop or triangle in \SUP\ supports a
closed walk of length $j$. Hence $1+\delta_j(t)=\tr(\matP_t^j)>0$
throughout $[0,1]$. The lower bound is uniform in $j$ and $t$,
since $|\delta_j(t)|\le(q-1)\theta^j$ tends to zero uniformly
and the finitely many remaining traces are continuous in $t$.
Thus on $\mathcal S_\infty$ we have
\[
 \sup_{m\ge2,\,0\le t\le1}
    |\log U_{m,t}(\rv\xi^{(m)})|
 \le \rv T:=C+C\sum_{j\ge3}
       \big(|\rv\xi_j-\lambda_j|\theta^j+\lambda_j\theta^{2j}\big).
\]
We have $\E_{\rm Pois}\rv T<\infty$ since
$\E_{\rm Pois}|\rv\xi_j-\lambda_j|\le\sqrt{\lambda_j}$ and $D\theta^2<1$.

Fix $u>0$ and a nonempty finite set $I\subset[0,1]$.
Set $a_0=\min_{0\le t\le1}a(t)>0$ and $b=2u/a_0$.
For $K>2b$, if $\min_{t\in I}\rv F_n(t)\le2u$, then either
\[
 \min_{t\in I} U_{m,t}(\rv C_n)\le 2b
 \quad\text{or}\quad
 \max_{t\in I}|\rv Y_n(t)-\min\{U_{m,t}(\rv C_n),K\}|\ge b .
\]
Together with $\mathcal S$, the first event has limiting probability
$\Prb_{\rm Pois}(\mathcal S_\infty,\min_{t\in I} U_{m,t}(\rv\xi^{(m)})\le2b)$,
at most $\Prb_{\rm Pois}(\rv T\ge\log(1/(2b)))$. For the second event use
Markov's inequality and sum the mean square errors over the
fixed set $I$. Taking limits first in $n$, then in $K$ and finally
in $m$ gives
\[
 \limsup_n\mathbb P_n\big(\mathcal S,\ \min_{t\in I}\rv F_n(t)\le2u\big)
 \le \Prb_{\rm Pois}\big(\rv T\ge\log(a_0/(4u))\big).
\]

\paragraph{From a fixed grid to the whole interval.}
For an arbitrary fixed integer $r\ge1$ take
$I=\{j/r:0\le j\le r\}$. Lemma~\ref{lem:part-deriv} gives
$\E_{\mathbb P_n}\int_0^{t_N}|\rv F_n'(t)|^2\,dt=O(1)$.
Except with probability at most $C/(ru^2)$, the integral is at
most $ru^2$. Cauchy--Schwarz then bounds the change from any
$t\le t_N$ to the grid point immediately to its left by $u$.
For $t_N\le t\le1$ use $\matK_t\ge t\matK$ entrywise, so
$Z_{\rPair}(t)\ge t_N^{dn/2} Z_{\rPair}(1)$.
Since $1\in I$, $t_N^{dn/2}\to1$ and $Z_{\rPair}(t)\ge\rv F_n(t)$,
we conclude that
\[
 \limsup_n\mathbb P_n\!\left(
  \mathcal S,\ \inf_{0\le t\le1} Z_{\rPair}(t)<u\right)
 \le \Prb_{\rm Pois}\big(\rv T\ge\log(a_0/(4u))\big)+\frac{C}{ru^2}.
\]
Let $r\to\infty$ and then $u\downarrow0$. As
$\mathbb P_n(\mathcal S)$ stays bounded away from zero and
$1/\log L<u$ eventually for each fixed $u>0$, this gives the
claimed lower bound conditional on simplicity.
For the upper bound use Lemma~\ref{lem:part-moments} and Markov's
inequality to obtain
$\mathbb P_n(Z_{\rPair}(t_N)>(\log L)/\emm^2\mid\mathcal S)
\le \emm^2 a_n(t_N)/(\mathbb P_n(\mathcal S)\log L)=o(1)$.
\end{proof}

\section{Posterior estimates on trees}\label{sec:posterior-appendix}

We prove Lemma~\ref{lem:pruned}. We first work with a single
coordinate on a tree and then transfer the estimate to the graph. Non-reconstruction makes the mean squared error
small. The strict inequality in \REC\ then gives exponential
decay. We use independence below an intermediate level to
obtain the stronger tail bound needed here.

\subsection{From non-reconstruction to a tail bound}

Recall $D=d-1$. On the complete $D$-ary tree $T$ of height $h$
rooted at $\varrho_T$, the distribution $\mu_{T,t}$ of
\eqref{eq:interp-weights} is the broadcast with root distribution
$\spinmarg$ and transition matrix $\matP_t$. Write $\partial_h T$
for the vertices at distance $h$ from $\varrho_T$. For spins $\xi$
on this level set
\[
 p_{T,t}(i\mid\xi)=\Prb_{\rsigma\sim\mu_{T,t}}
    (\rsigma_{\varrho_T}=i\mid\rsigma_{\partial_h T}=\xi)
\]
and
\[
 z_{T,t}(i\mid\xi)=p_{T,t}(i\mid\xi)/\spinmarg(i)-1,\qquad
 \norm z_{2,\spinmarg}^2=\sum_i\spinmarg(i) z(i)^2 .
\]
Use $p_{T,t}=\spinmarg$ for an impossible observation or an empty level.

\begin{lemma}\label{lem:treeposterior}
Assume \REC. There are $c,\delta>0$ such that for large $h$,
uniformly in $t\in[0,1]$ and with $T$ the complete $D$-ary tree of height $h$,
\[
 \Prb_{\rsigma\sim\mu_{T,t}}\!\left(\norm{z_{T,t}(\cdot\mid\rsigma_{\partial_h T})}_{2,\spinmarg}
                  >\emm^{-\delta h}\right)\le\exp(-\emm^{ch}).
\]
\end{lemma}
\begin{proof}
Write $\norm{\cdot}=\norm{\cdot}_{2,\spinmarg}$ and set
\[
 m_h=\sup_{0\le t\le1}\E_{\rsigma\sim\mu_{T,t}}
           \norm{z_{T,t}(\cdot\mid\rsigma_{\partial_h T})}^2.
\]
The level of the $D$-ary tree is a subset of level $h$ of the
$d$-regular tree. Its root posterior is therefore a conditional
average of $\rv p_{t,h}$ from~\eqref{eq:path-posterior}. By Jensen's
inequality and $|\rv p_{t,h}(i)-\spinmarg(i)|\le1$,
\[
 m_h\le \frac{2}{\min_i\spinmarg(i)}
       \sup_{0\le t\le1}\E_{\refmu_t}\|\rv p_{t,h}-\spinmarg\|_{\TV}
       \longrightarrow0.
\]

\emph{Mean-square decay.} Let $T^+$ be the complete $D$-ary tree of
height $h+1$ with child trees $T_1,\ldots,T_D$. We compare the
distribution of the observations at level $h+1$ under $\mu_{T^+,t}$
with that obtained by sampling independently on the child trees.
For the latter, set
\[
 \widetilde\mu_t=\bigotimes_{j=1}^D\mu_{T_j,t},\qquad
 \rv z_j=z_{T_j,t}(\cdot\mid\rsigma_{\partial_h T_j})
       \quad(\rsigma\sim\widetilde\mu_t).
\]
For given values $z_j$ define
\[
 W(i)=\prod_{j=1}^D(1+(\matP_t z_j)(i)),\qquad Z=\ip W1,\qquad F=W/Z-1
\]
with $F=0$ at $Z=0$. Each factor in $W(i)$ is the likelihood ratio
of the corresponding observation given parent spin $i$ relative to
its marginal. Hence the observations under $\mu_{T^+,t}$ have density
$Z$ relative to their distribution under $\widetilde\mu_t$, and $F$
is the parent deviation.

For $V=\sum_j\matP_t z_j$ and $H=\sum_{j<k}\norm{z_j}\norm{z_k}$ we have
\begin{equation}\label{eq:tree-expansion}
 |Z-1|+\norm{F-V}\le C H .
\end{equation}
Indeed $\norm{W-1-V}\le CH$ by expansion and boundedness of all
deviations. We have $\ip V1=0$. If $Z=0$ then $W=0$ by
nonnegativity and $\min_i\spinmarg(i)>0$. Otherwise
$W(i)/Z\le1/\spinmarg(i)$. Thus $W=Z(1+F)$ always and $F$
is uniformly bounded. Use
$F-V=(W-1-V)+(1-Z)(1+F)$ for the first estimate and
$|\sqrt Z-1|\le |Z-1|$ to get $\norm{\sqrt Z F-V}\le CH$ as well.
Evaluate these functions at the child deviations $\rv z_j$.
Under $\widetilde\mu_t$ these deviations are independent with
$\E_{\widetilde\mu_t}\rv z_j=0$, so
$\E_{\widetilde\mu_t}\norm V^2\le D\theta^2m_h$ and
$\E_{\widetilde\mu_t}H^2=O(m_h^2)$. The expected squared deviation
at the parent under $\mu_{T^+,t}$ is $\E_{\widetilde\mu_t}[Z\norm F^2]$.
Thus the triangle inequality in $L^2(\widetilde\mu_t)$ gives
\[
 \sqrt{m_{h+1}}\le\sqrt D\,\theta\sqrt{m_h}+O(m_h).
\]
Since $D\theta^2<1$ by \REC, $m_h\le C\emm^{-\gamma h}$ for some $\gamma>0$.

\emph{The tail bound.} Exponential decay of the second moment
alone does not suffice for the union bound over possible trees.
We claim that for some $0<a\le1$ and
$0<\lambda<1$,
\[
                 \norm F^a\le\lambda\sum_j\norm{z_j}^a.
\]
Indeed, if $M_1\ge M_2$ are the largest two child norms,
\eqref{eq:tree-expansion} gives $\norm F\le\theta M_1+C M_2$.
Choose $b>0$ with $\theta+Cb<1$. For $M_2\le b M_1$ the claim
holds with factor $(\theta+Cb)^a$. Otherwise it holds with factor
$(\theta+C)^a/(1+b^a)$, which tends to $1/2$ as $a\downarrow0$.

Now take $\rsigma\sim\mu_{T,t}$ and set $s=\lfloor\varepsilon h\rfloor$.
For $v\in\partial_s T$ write $T_v$ for the descendant tree rooted at $v$.
Iterating the claim through the first $s$ levels gives
\[
 \norm{z_{T,t}(\cdot\mid\rsigma_{\partial_h T})}^a
 \le\lambda^s\rY,\qquad
 \rY=\sum_{v\in\partial_s T}
          \norm{z_{T_v,t}(\cdot\mid\rsigma_{\partial_{h-s}T_v})}^a .
\]
Conditional on $\rsigma_{\partial_s T}$, the configurations
$\rsigma_{T_v}$ are independent with respective distributions
$\mu_{T_v,t}$ conditioned on the specified root spins $\rsigma_v$.
Thus, given this level, the summands are independent
and bounded, each with conditional mean at most
$m_{h-s}^{a/2}/\min_i\spinmarg(i)$, since fixing its root spin costs
at most $1/\min_i\spinmarg(i)$. Hence
\[
        \E_{\mu_{T,t}}\emm^{\rY}\le\exp(C D^s m_{h-s}^{a/2})\le2
\]
for $\varepsilon>0$ sufficiently small and large $h$, using
$\emm^y\le1+Cy$ on the bounded range of each summand.
For $0<a\delta<\varepsilon\log(1/\lambda)$, Markov's inequality applied to $\emm^{\rY}$
bounds the probability by $2\exp(-\lambda^{-s}\emm^{-a\delta h})$, as required.
\end{proof}

\subsection{From one tree to all the frontiers}\label{app:allfrontiers}

We now prove Lemma~\ref{lem:pruned}. Recall from
Section~\ref{sec:forward-tree} that a pair belongs to $\bad_{G,t}$
if, on some forward tree $T$ of depth $h\in[R/2,R]$, the root
posterior given the frontier under $\widehat\pi_T=\mu_{T,t}\otimes\mu_{T,t}$
differs from the prior $\pairmarg$ by more than $\emm^{-\delta R}$
in relative error in some entry.
We use the uniform pairing $\rPair\sim\mathbb P_n$ and the planted
distribution~\eqref{eq:planted} from Appendix~\ref{sec:partition}.

\again{Lemma}{lem:pruned}{\statefrontiers}
\begin{proof}
First use just one coordinate. Recall that
$a_n(t)=\E_{\mathbb P_n} Z_{\rPair}(t)=\Theta(1)$ uniformly in $t$ by
Lemma~\ref{lem:part-moments}. Take $(\rPair,\rsigma)\sim\Prb_{\pl,t}$.
Fix a vertex $v$, an excluded half-edge at $v$ and a depth $h$.
In the pairing, follow all half-edges except
the incoming one at each internal vertex. A loop, a repeated
vertex or a visit to the excluded parent makes the search
unsuccessful. Prescribe a forward tree, ordered by the local
half-edge labels, and all its spins. If the tree has $e$ edges, there are
at most $(dn)^e$ choices of the new vertex labels and their
incoming half-edges. We may omit the condition on the partner
of the excluded half-edge for an upper bound. There are $e+1$
vertices, so $(e+1)+e=O(D^R)=n^{o(1)}\le n^{1/10}$.
For $T$ the complete $D$-ary tree of height $h$,
Lemma~\ref{lem:local-prescription} therefore bounds the probability of
success and any frontier event under $\Prb_{\pl,t}$ by $1+o(1)$
times the probability of this event under $\mu_{T,t}$.
Indeed $(dn)^{-e}$ cancels the count, and the remaining product
is exactly the broadcast probability.

By Lemma~\ref{lem:treeposterior}, under $\mu_{T,t}$ the posterior
$p_{T,t}(\cdot\mid\rsigma_{\partial_h T})$ divided by $\spinmarg$
differs from one in maximum norm by at most $\emm^{-\delta R}/3$
except with probability at most $\exp(-\emm^{cR})$, for suitable
$c,\delta>0$. We used $h\ge R/2$ and $\min_i\spinmarg(i)>0$.
For a pairing $G$, let $\bad^{(1)}_{G,t}$ be the set of configurations
violating this bound on some forward tree of depth $h\in[R/2,R]$.
There are at most $dn(R+1)$ choices of root, excluded half-edge and
depth. Fix $\kappa_0$ with $c\kappa_0>7$. Then
$\emm^{cR}\ge L^{c\kappa_0}$, so for large $n$
\[
 \Prb_{\pl,t}(\rsigma\in\bad^{(1)}_{\rPair,t})
 \le (1+o(1))\,dn(R+1)\exp(-\emm^{cR})\le\exp(-L^7).
\]

Write $\mathcal S$ for simplicity and
$\mathcal N=\{\inf_{s\in[0,1]}Z_{\rPair}(s)\ge 1/\log L\}$.
By~\eqref{eq:planted},
\[
 \E_{\mathbb P_n}[Z_{\rPair}(t)\mu_{\rPair,t}(\bad^{(1)}_{\rPair,t})]
   =a_n(t)\Prb_{\pl,t}(\rsigma\in\bad^{(1)}_{\rPair,t}).
\]
Markov's inequality and the union bound give
\[
 \begin{aligned}
 &\mathbb P_n\!\left(\mathcal N,\
  \max_{t\in I}\mu_{\rPair,t}(\bad^{(1)}_{\rPair,t})>\tfrac12\emm^{-L^5}
      \ \middle|\ \mathcal S\right)\\
 &\qquad\le\frac{2\emm^{L^5}\log L}{\mathbb P_n(\mathcal S)}
      \sum_{t\in I}a_n(t)\Prb_{\pl,t}(\rsigma\in\bad^{(1)}_{\rPair,t})=o(1).
 \end{aligned}
\]
Lemma~\ref{lem:normal} gives $\mathbb P_n(\mathcal N\mid\mathcal S)=1-o(1)$.
Under $\widehat\pi_T$ the pair posterior is the product of the two
single-coordinate posteriors. With $x=\emm^{-\delta R}$, if each
relative error is at most $x/3$, the product has relative error at
most $2x/3+x^2/9\le x$. Thus, for each fixed simple graph $G$,
\[
 (\mu_{G,t}\otimes\mu_{G,t})(\bad_{G,t})
       \le 2\mu_{G,t}(\bad^{(1)}_{G,t}).
\]
Since the graph of $\rPair$ conditional on $\mathcal S$ has
distribution $\cG_{n,d}$, this proves the claim.
\end{proof}

\section{Proofs of the applications}\label{sec:verification}

We prove the results of Section~\ref{sec:applications}. Throughout,
$\TT$ is the infinite $d$-regular tree rooted at $\varrho$, $D=d-1$
and $p=d/(d-1)$. The random graph $\rG\sim\cG_{n,d}$ is simple.
We use the notation of Section~\ref{sec:general} for the cavity
marginal $\cavmarg$, the root marginal $\spinmarg$ and the
broadcasting matrix $\matP$.

\subsection{The tree and the first moment}\label{app:tree}

\paragraph{The number of children at the root.}
By deleting one branch at the root $\varrho$ of $\TT$ we obtain
the rooted $D$-ary tree $\TT'$. Write $\refmu'$ for the restriction
of $\refmu$ to $\TT'$, with the same root distribution $\spinmarg$
and transition matrix $\matP$. Non-reconstruction is equivalent for
$\refmu$ and $\refmu'$. Indeed, for a positive root distribution,
\eqref{eq:non-reconstruction} is equivalent by Bayes' rule to the level distributions given
any two root spins approaching one another in total variation.
Deleting a branch removes observations. Conversely, if the level
distributions on $\TT'$ approach one another, so do their mixtures
given the spin of the parent. Given this spin the $d$ branches are
independent, and the total variation distance between two products
is at most the sum of the distances for their factors.

\paragraph{The Kesten--Stigum bound.}
To see why non-reconstruction implies $D\theta^2\le1$, let $\eig$ be an
eigenfunction of $\matP$ with eigenvalue $\vartheta\ne0$
satisfying $\ip{\eig}1=0$ and $\ip{\eig}{\eig}=1$.
For $\rsigma\sim\refmu'$ on $\TT'$ set
\[
 \rv M_h=(D\vartheta)^{-h}
         \sum_{v\in\partial_h\TT'}\eig(\rsigma_v),
\]
where $\partial_h\TT'$ is the level at distance $h$ from $\varrho$.
This is a martingale with initial value $\eig(\rsigma_\varrho)$.
At level $j$ the $D^j$ children are conditionally independent given
the preceding levels. Each contributes expected conditional variance
$1-\vartheta^2$ before scaling, by stationarity. Thus
\[
 \E_{\refmu'}[\rv M_h^2]=1+(1-\vartheta^2)\sum_{j=1}^h(D\vartheta^2)^{-j},
 \qquad
 1=\E_{\refmu'}\!\left[\rv M_h\,\E_{\refmu'}[\eig(\rsigma_\varrho)\mid\rsigma_{\partial_h\TT'}]\right].
\]
By~\eqref{eq:non-reconstruction} and boundedness of $\eig$, the inner
conditional mean converges to zero in $L^2$. Cauchy--Schwarz therefore rules out $D\vartheta^2>1$.

\paragraph{The first moment condition.}
In all three models $\vartheta_a\le0$ for $a\ge2$. In this case
\MAX\ follows directly. Substitute $x_i=\cavmarg(i)f(i)$ into
the quotient in~\eqref{eq:freeenergy} and divide by its value at
$\cavmarg$. By~\eqref{eq:general-tree-data} this gives, for $f\ge0$
nonzero,
\begin{equation}\label{eq:normalised-Phi}
 \frac{\ip f{\matP f}}{(\sum_i\spinmarg(i) f(i)^p)^{2/p}}
 \le\frac{\ip f1^2}{(\sum_i\spinmarg(i) f(i)^p)^{2/p}}
 \le1 .
\end{equation}
The first inequality uses the signs of the eigenvalues and the
second is strict for nonconstant $f$. For $\ip g1=0$,
the coefficient of $s^2$ at $f=1+sg$ in the left-hand side is
$\ip g{\matP g}-\ip gg/D<0$ for $g\ne0$.
The quotient is homogeneous, so this verifies the required Hessian
condition after normalising $x$ to have sum one.

\subsection{The Ising antiferromagnet}\label{app:ising}

We first prove Theorem~\ref{th:ising}. Recall that
$\beta_{\rec}(d)=\log((\sqrt D+1)/(\sqrt D-1))$.

\again{Theorem}{th:ising}{\stateising}
\begin{proof}
Take $\matM_{ii}=\emm^{-\beta}$ and $\matM_{ij}=1$ for $i\ne j$.
Choose $\cavmarg=(1/2,1/2)$, so $\spinmarg=(1/2,1/2)$
by~\eqref{eq:general-tree-data}. The second eigenvalue
of $\matP$ is $-\theta$ with
$\theta=(\emm^\beta-1)/(\emm^\beta+1)$. Thus \MAX\ follows from
\eqref{eq:normalised-Phi} and \SUP\ holds since the entries are positive.
Multiplying the spin at $v$ by $(-1)^{\operatorname{dist}_{\TT}(\varrho,v)}$
preserves the information in each level and gives the symmetric binary
broadcast with flip probability $(1-\theta)/2$. By the binary
reconstruction criterion~\cite{EKPS,Martin}, the threshold is
given by $D\theta^2=1$. Solving for $\beta$ gives
\eqref{eq:ising-rec}. For $\beta<\beta_{\rec}(d)$ the broadcast
is non-reconstructible and $D\theta^2<1$, so \REC\ holds and
Theorem~\ref{th:main} applies.
\end{proof}

\subsection{The hard-core model}\label{app:hc}

We next prove Theorem~\ref{th:hc}. Recall that $\lambda_{\rec}(d)$ is
the reconstruction threshold of the hard-core broadcast on $\TT$.

\again{Theorem}{th:hc}{\statehc}
\begin{proof}
Use spins $0,1$ for unoccupied and occupied vertices and set
\[
 \matM=\begin{pmatrix}1&\lambda^{1/d}\\ \lambda^{1/d}&0\end{pmatrix},
 \qquad
 \matP=\begin{pmatrix}1-a&a\\1&0\end{pmatrix}.
\]
Indeed, each occupied vertex contributes $\lambda^{1/d}$ on
each incident edge. From~\eqref{eq:cavity-fixed-point} and
\eqref{eq:general-tree-data} we obtain
\[
 \frac{a}{1-a}=\lambda^{1/d}\frac{\cavmarg(1)}{\cavmarg(0)}
               =\lambda(1-a)^{d-1}.
\]
This gives~\eqref{eq:hc-parameters}, with a unique $a\in(0,1)$
increasing strictly with $\lambda$. Under $\refmu$, given parent spin
$i$, the child has distribution $a\delta_{1-i}+(1-a)\delta_0$,
where $\delta_j$ is the point mass at $j$.
Thus~\cite[Proposition~12]{Mos01} gives monotonicity of
reconstruction in $a$. As noted in Appendix~\ref{app:tree},
the criterion in terms of the level distributions given the
root spin is independent of the positive root marginal.
The nonconstant eigenvalue is $-a$,
so~\eqref{eq:normalised-Phi} gives \MAX. The loop at $0$ gives \SUP.
For $\lambda<\lambda_{\rec}(d)$ take $\lambda'$ strictly between
$\lambda$ and $\lambda_{\rec}(d)$ and let $a'$ correspond to $\lambda'$.
By non-reconstruction at $\lambda'$ and Appendix~\ref{app:tree},
$Da^2<D(a')^2\le1$. Together with non-reconstruction at $\lambda$
this verifies \REC, so Theorem~\ref{th:main} applies.
\end{proof}

The bounds on $\lambda_{\rec}(d)$ in Section~\ref{sec:applications}
now give Corollary~\ref{cor:hc-explicit}.

\again{Corollary}{cor:hc-explicit}{\statehcexplicit}
\begin{proof}
For any fixed $\varepsilon\in(0,1)$, the lower bound of Bhatnagar,
Sly and Tetali~\cite[Theorem~2]{BST} in~\eqref{eq:hc-bounds}
exceeds $(1-\varepsilon)(\log d)^2/(2\log_2\log d)$ for all
sufficiently large $d$. For all $d\ge3$, Martin~\cite[Theorem~2]{Martin}
gives $\lambda_{\rec}(d)>\emm-1$. Apply Theorem~\ref{th:hc} in both cases.
\end{proof}

\paragraph{From activity to density.}
Write $\lambda=c(\log d)^2$, where $c$ ranges from a positive
constant times $1/\log\log d$ to a fixed positive constant.
We claim that, uniformly in this range,
\begin{equation}\label{eq:alphaasympt}
  \spinmarg(1)=\frac{\log d+\log\log d+\log c+o_d(1)}{d}.
\end{equation}
Indeed, set $y=d\spinmarg(1)$ and recall from~\eqref{eq:hc-parameters}
that $a=y/(d-y)$ and $\lambda=a(1-a)^{-d}$. Hence
$\lambda\ge(y/d)\emm^y$ and $y=O(\log d)$. Expanding the logarithm gives
\[
  \log\lambda=\log y-\log d+y+O((\log d)^2/d).
\]
First this gives $y\sim\log d$. Substituting
$\log y=\log\log d+o_d(1)$ gives~\eqref{eq:alphaasympt}.
The logarithms of the two values of $c$ in~\eqref{eq:hc-bounds}
differ by $\log\log\log d+O(1)$, as claimed.

Now fix $d$ and $0<\lambda<\lambda_{\rec}(d)$ as in
Theorem~\ref{th:hc}. To relate $\spinmarg(1)$ to the density of
$\rsigma\sim\mu_G$, define
\[
 \mathcal B=\Big\{\sigma\in\{0,1\}^n:
      \Big|n^{-1}\sum_{v=1}^n\sigma_v-\spinmarg(1)\Big|>n^{-2/5}\Big\}.
\]
Recall the uniform pairing $\rPair\sim\mathbb P_n$ and the planted
distribution $\Prb_{\pl,1}$ in~\eqref{eq:planted}. Set $L=\log n$ and
$\mathcal N=\{\inf_{0\le t\le1} Z_{\rPair}(t)\ge1/\log L\}$.
Since $a_n(1)=\E_{\mathbb P_n} Z_{\rPair}(1)=O(1)$,~\eqref{eq:part-concentration}
gives
\[
 \int_{\mathcal N}\mu_{\rPair,1}(\mathcal B)\,d\mathbb P_n
 \le (\log L)a_n(1)\Prb_{\pl,1}(\mathcal B)
 \le \exp(-\Omega(n^{1/5})).
\]
Condition on simplicity and use Lemma~\ref{lem:normal} and Markov's
inequality. Thus whp over $\rG\sim\cG_{n,d}$, conditional on
$\rG=G$, we have $\mu_G(\mathcal B)\le n^{-\omega(1)}$.
The same bound holds for the output of $\alg$ by Theorem~\ref{th:hc}.

\subsection{The Potts antiferromagnet and proper colourings}\label{app:potts}

\paragraph{Monotonicity in the inverse temperature.}
Let $\matP(\beta)$ be the broadcasting matrix on $[q]$ at inverse
temperature $\beta$, let $\matJ$ have all entries $1/q$, and
recall $\theta_q$ from~\eqref{eq:potts-eigenvalue}. The identity
$\matP(\beta)=\matJ-\theta_q(\beta)(\Id-\matJ)$ gives, for
$0\le\beta'<\beta\le\infty$,
\[
 \matP(\beta')=(1-t)\matJ+t\matP(\beta),\qquad
 t=\frac{\theta_q(\beta')}{\theta_q(\beta)}\in[0,1).
\]
This is exactly the interpolation in~\eqref{eq:path} with uniform
root distribution. By~\eqref{eq:path-posterior}, non-reconstruction
at $\beta$ implies non-reconstruction at $\beta'$. In particular
the finite inverse temperatures with non-reconstruction form an
interval containing $0$, whose supremum is $\beta_{\rec}(d,q)$.
The same identity allows us to pass from proper colourings to
any finite inverse temperature.

We are now ready to prove Theorem~\ref{th:potts}.

\again{Theorem}{th:potts}{\statepotts}
\begin{proof}
As for Ising, take $\matM_{ii}=\emm^{-\beta}$ and $\matM_{ij}=1$
for $i\ne j$, with $\emm^{-\infty}=0$. Both $\cavmarg$ and
$\spinmarg$ are uniform and $\matP=\matM/(q-1+\emm^{-\beta})$.
For $\ip g1=0$ we have $\matP g=-\theta_q(\beta)g$, where
$\theta_q(\beta)=(\emm^\beta-1)/((q-1)\emm^\beta+1)$ and
$\theta_q(\infty)=1/(q-1)$. Thus \MAX\ holds
by~\eqref{eq:normalised-Phi}, and three distinct colours give \SUP.

For $\beta<\beta_{\rec}(d,q)$ choose a finite $\beta'$ with
$\beta<\beta'<\beta_{\rec}(d,q)$. Non-reconstruction at $\beta'$
and the bound in Appendix~\ref{app:tree} give
$D\theta_q(\beta)^2<D\theta_q(\beta')^2\le1$. Together with
non-reconstruction at $\beta$ this gives \REC.
For proper colourings, \REC\ holds by assumption.
In both cases the conclusion follows from Theorem~\ref{th:main}.
\end{proof}

We next derive the explicit bound in
Corollary~\ref{cor:potts-explicit}.

\again{Corollary}{cor:potts-explicit}{\statepottsexplicit}
\begin{proof}
Each strict inequality in the corollary persists at some finite
$\beta'>\beta$. It therefore suffices to show that it implies
non-reconstruction, since then $\beta<\beta_{\rec}(d,q)$.

For $q=3$, non-reconstruction when $D\theta_q(\beta)^2<1$ follows
from~\cite{Three}. For $q=4$ and sufficiently large $D$
it follows from~\cite[Theorem~1.12]{MSS} with deterministic offspring
number $D$. This proves the last assertion.

For general $q$ we prove the slightly stronger sufficient condition
\begin{equation}\label{eq:potts-explicit}
 D\theta_q(\beta)^2(q-1)^2\log\frac{q}{q-1}<\log q.
\end{equation}
This implies the stated result since $\log(q/(q-1))\le 1/(q-1)$.
Let $b=1/q$ and define, with $0\log0=0$,
\[
 I_b(x)=x\log(qx)+(1-x)\log\frac{q(1-x)}{q-1},
 \qquad
 \eta(\theta)=\sup_{0<u\le1-b}
                 \frac{I_b(b-\theta u)}{I_b(b+u)} .
\]
By Gu and Polyanskiy~\cite[Theorem~6 and (14)]{GP},
$D\eta(\theta_q(\beta))<1$ implies non-reconstruction.
Their Proposition~32 gives
$\eta(1/(q-1))=\log(q/(q-1))/\log q$. For each fixed $u$,
\[
 \frac{I_b(b-\theta u)}{\theta^2}
   =u^2\int_0^1(1-s)I_b''(b-s\theta u)\,ds
\]
is nondecreasing for $0<\theta<1/(q-1)$, since
$I_b''(x)=1/(x(1-x))$ decreases on $(0,b]$.
By continuity of $I_b$ at zero, comparing each numerator with
its value at $\theta=1/(q-1)$ gives
\[
 \theta^2\le\eta(\theta)\le
        (q-1)^2\theta^2\frac{\log(q/(q-1))}{\log q}.
\]
The lower bound follows by taking $u\downarrow0$. Thus
\eqref{eq:potts-explicit} gives $D\theta_q(\beta)^2\le
D\eta(\theta_q(\beta))<1$ and hence \REC. As in the proof of
Theorem~\ref{th:potts}, \MAX\ and \SUP\ hold throughout.
\end{proof}

Finally we use Sly's non-reconstruction bound for colourings
to prove Corollary~\ref{cor:colourings}.

\again{Corollary}{cor:colourings}{\statecolourings}
\begin{proof}
Fix $\varepsilon>0$. For $q$ sufficiently large, the colouring
broadcast on the $D$-ary tree is non-reconstructible
by Sly~\cite[Theorem~1]{SlyColourings} whenever
\begin{equation}\label{eq:colour-range}
 D\le q(\log q+\log\log q+1-\log 2-\varepsilon).
\end{equation}
In this range $D/(q-1)^2=o_q(1)$, so we have \REC\ for proper
colourings. Monotonicity and $\theta_q(\beta)<1/(q-1)$ give
\REC\ at every finite inverse temperature as well.
Theorem~\ref{th:main} now applies throughout~\eqref{eq:colour-range}.

To obtain the simpler range in the statement, take
$0<\varepsilon<1-\log 2$. At $q=d/\log d$ the right-hand side
of~\eqref{eq:colour-range} equals
$d+(1-\log 2-\varepsilon+o_d(1))d/\log d$. This exceeds $d-1$
for large $d$ and the expression is increasing in $q$ in this range.
\end{proof}

\paragraph{Comparison with earlier sampling bounds.}
We give the details of the deduction from
Schiller~\cite[Theorem~3.6]{Schiller} used in
Section~\ref{sec:applications}. His application to the Potts
model is stated for $G(n,d/n)$, but the criterion is deterministic.
On a $d$-regular graph take every vertex as a singleton, with
$\eta=3/8$, $A=\log d$ and $\Delta=d+d^{7/8}$ in his notation.
Every vertex has degree at most $\Delta$, so all the vertex
weights in~\cite[Definition~3.1]{Schiller} are $1/2$ and this is
a valid partition. The boundary adjacency matrix is then the
adjacency matrix of $G$ itself. By Friedman's theorem~\cite{Friedman},
its least eigenvalue has absolute value at most $3\sqrt d$ whp.

Take $\chi=1/(40\sqrt d)$ and $0\le\beta\le\chi$. As in the
proof of~\cite[Corollary~5.8]{Schiller}, the weighted marginal
bound follows from $1-\emm^{-\beta}\le\chi$. If $n_i$ neighbours
of a vertex have colour $i$, the sum of the conditional weights is
$\sum_i\emm^{-\beta n_i}\ge q\emm^{-\beta\Delta/q}$ by the
arithmetic--geometric mean inequality. Since
$\chi/(1-\chi)\le1/\sqrt\Delta$ and
$3\sqrt d+\sqrt\Delta\le1/(8\chi)$ for large $d$, the two numerical
conditions of the criterion hold. All configurations have positive
weight, so single-site updates are irreducible. The criterion gives
a positive lower bound on the spectral gap of the rate-one dynamics
for fixed $d,q,\beta$, which implies polynomial mixing time.

\section{Neighbourhoods of trails}\label{app:trail-geometry}

We verify the properties of the averaging sets from
Section~\ref{sec:transfer}.

\subsection{The size and shape of the neighbourhoods}\label{app:geometry-size}

Recall the parameters in~\eqref{eq:aux} and write $B(T)$ for the
radius-$R$ neighbourhood of $T$. The graph $\Gamma_T$ consists
of all edges incident to $B(T)$ and their endpoints.
Deleting leaves outside $T$ gives $\mathcal Z_T$.
The set $\delset_T$ contains the chords of $T$ and the exits
remaining in $\mathcal Z_T$, and $W_T$ consists of the selected
components in Definition~\ref{def:avg}.

We first prove Lemma~\ref{lem:peel}. Recall that $\exc$ denotes
the number of edges in excess of a spanning forest.

\again{Lemma}{lem:peel}{\statepeel}
\begin{proof}
A component of $\Gamma_T-T$ of surplus $a$ with $c$ edges to
$T$ contributes $a+c-1$ to $j$ in addition to the chords.
If $a=0,c=1$, all its vertices are removed. Otherwise
$a+c-1\ge c/2$. This proves the first bound. Leaf removal
preserves the surplus. Each leaf of $\mathcal Z_T$ belongs to $T$, so for
$|T|\ge2$ it has degree one in $G[T]$. There are at most
two such leaves, also for a singleton. Hence the degree sum gives
$O(1+j)$ marks. Their radius-$b$ balls together contain
$O(1+j)$ vertices since $b,d$ are fixed.

In reverse order each deleted vertex is added by a single edge,
giving the attached trees. Distances to $T$ agree in $G$ and
$\Gamma_T$, since the latter contains a shortest path to $T$
from each of its vertices. In an attached tree the distance
therefore increases by one at each step away from the attachment.
Every vertex of this tree at distance at most $R$ from $T$ has
all $d$ edges exposed and so has $D$ children. The leaves are exactly at
distance $R+1$, proving the depth assertion.
Finally each vertex of $W_T$ is within $|W_T|+1$ steps of $T$,
since every retained component contains an endpoint of
$\delset_T$. Use $K_{\max}=o(R)$.
\end{proof}

We now prove Lemma~\ref{lem:sparse}. Recall that $\graphset$ is
the class of simple $d$-regular graphs with at most one cycle
in each radius-$4H$ ball and adjacency norm at most
$2\sqrt D+\varepsilon$ on the complement of the constants.

\again{Lemma}{lem:sparse}{\statesparse}
\begin{proof}
Fix a vertex $v$ and expose all pairs incident to $B_{4H}(v)$
in the uniform pairing $\rPair\sim\mathbb P_n$ of Appendix~\ref{sec:partition}.
At each fresh query the partner is uniform among the other unpaired
half-edges. There are $O(d^{4H})$ queries, so each hits a discovered vertex with
conditional probability $O(d^{4H}/n)$. Two cycles require two
hits. A union bound over query pairs and all $v$ gives failure
probability $O(d^{16H}/n)=o(1)$. Simplicity has probability
bounded away from zero~\cite{Janson}. The spectral assertion
is Friedman's theorem~\cite[Theorem~1]{Bordenave}.

Split $w$ into at most $k_0$ successive pieces of length at most
$H$, counting the singleton as one piece. For each piece expose
the edges incident to its radius-$R$ neighbourhood and their
endpoints. The resulting graphs are connected, have union
$\Gamma_T$, and each lies in a ball of radius $H+R+1$.
Two meeting graphs have union in a ball of radius
$2(H+R+1)<4H$ about a common vertex. Their intersection has
at most two components. Indeed, for connected graphs $A,B$
with nonempty intersection, Euler's formula gives
\[
 \exc(A\cup B)=\exc(A)+\exc(B)-\exc(A\cap B)+c(A\cap B)-1.
\]
Since $\exc(A\cap B)\le\exc(A)$ the assertion follows.
When we adjoin the $i$th piece to the union so far, the
intersection has at most $2(i-1)$ components. The increase
in surplus is therefore at most $1+2(i-1)$. Summing gives
at most $k_0^2$, or one for a single piece.
\end{proof}

\subsection{Adding one vertex to the tree}\label{app:geometry-change}

We now prove Lemma~\ref{lem:project}. Recall from
Definition~\ref{def:avg} that $U_T$ consists of the vertices
deleted inside $B(T)$ together with $W_T$.

\again{Lemma}{lem:project}{\statechange}
\begin{proof}
By Lemmas~\ref{lem:order}, \ref{lem:peel} and~\ref{lem:sparse},
the marked neighbourhoods for each nonempty tree under
consideration together have $O(K_{\max})$ vertices. Their
selected components lie within $O(K_{\max})$ steps of the tree.
For a singleton $T=\{v\}$ we have $U^-=\varnothing$ and
$U^+\subseteq B(v)$. On a return $T=T^-$, so $U^+=U^-$.
To bound the change in the remaining case, suppose that we add
$v$ as a leaf to a nonempty tree. Set $Z^-=\mathcal Z_{T^-}$
and $Z^+=\mathcal Z_T$.
We have $\Gamma_{T^-}\subseteq\Gamma_T$, and $Z^-\cup T$
is a subgraph of $\Gamma_T$ in which each vertex outside $T$
has degree at least two. Hence $Z^-\subseteq Z^+$.

All new edges of the exposure lie in $B_{R+1}(v)$.
A tree removed from $\Gamma_{T^-}$ disjoint from this ball
is still attached by only one edge and contains no new vertex
of $T$, so is removed again. Any other removed tree has diameter
at most $2R$. Thus $Z^+$ and $Z^-$ agree outside $B_{3R+3}(v)$,
including all incident edges. So do their marks and the sets
of edges $\delset_T,\delset_{T^-}$, since the only change to
the tree itself is a leaf at $v$.

Let $N^-,N^+$ be the two induced subgraphs on the radius-$b$
neighbourhoods of the marks in Definition~\ref{def:avg}. Outside
$B_{3R+b+4}(v)$ their vertices and incident edges agree, by
testing paths of length at most $b$ to a mark. Each component
of $N^-\cup N^+$ disjoint from this ball is therefore a component
of both graphs and is selected in both or in neither. All other
components lie within a further $O(K_{\max})$ steps of this ball
since $|V(N^-)|+|V(N^+)|=O(K_{\max})$. As $K_{\max}=o(R)$ and
$B(T)\setminus B(T^-)\subseteq B(v)$, we obtain
$U^-\triangle U^+\subseteq B_{4R}(v)$.

In all cases each component of $G[U^-]$ or $G[U^+]$ has diameter at most
$2R+2+O(K_{\max})\le3R$. Indeed, all edges within either
averaging set are exposed since $W_T\subseteq B(T)$, and
similarly for $T^-$. A component lies in one of the removed
trees or consists of $O(K_{\max})$ retained vertices with trees attached.
\end{proof}

\section{Covariances of single-site observables}\label{app:covariance}

This appendix gives a separate consequence of the matrix estimate.
To avoid a loss depending on the size of the update balls we
multiply by the test spin \emph{before} averaging the contribution
of a trail. We can then apply~\eqref{eq:one-zero} at the endpoint of the trail.

\newcommand{\covarianceStatement}{%
Assume \MAX, \REC\ and \SUP. There are constants $C,c>0$ such
that whp over $\rG\sim\cG_{n,d}$ the following holds. Condition
on $\rG=G$. For $0\le t\le1$ let $\mathcal C_t$ be the covariance
matrix under $\rsigma\sim\mu_{G,t}$ of the spin indicators
$(\one_{\{\rsigma_v=i\}})_{v\in V,i\in[q]}$.
For nonempty $A,B\subseteq V$ write $\mathcal C_t[A,B]$ for
the submatrix with rows from $A\times[q]$ and columns from
$B\times[q]$. In the Euclidean operator norm we have,
simultaneously for all $t,A,B$,
\[
        \|\mathcal C_t[A,B]\|
             \le C\exp(-c\,\operatorname{dist}_G(A,B)).
\]
In particular $\|\mathcal C_1\|\le C$ for the target Gibbs distribution $\mu_G$.%
}
We prove the following theorem in \proofloc{th:spin-covariance}{Appendix}{app:cov-complete}.
\begin{theorem}\label{th:spin-covariance}
\covarianceStatement
\end{theorem}

The estimate concerns the distributions $\mu_{G,t}$ on the original graph.
It does not assert a uniform bound after arbitrary pinnings.

\subsection{Testing the contributions at a single vertex}

Take $L=\log n$, $\kappa=\lceil\log L\rceil$ and $R,H,M$ as
in~\eqref{eq:aux}. For this proof use the grid
\[
    I_n=\{j/J_n:j=0,\ldots,J_n-1\},\qquad J_n=\lceil\emm^{L^2}\rceil .
\]
We omit $t=1$ so that all weights are positive. Whp over
$\rG\sim\cG_{n,d}$ we have $\rG\in\graphset$ and, conditionally
on $\rG=G$,
\begin{equation}\label{eq:cov-grid}
  \inf_{0\le t\le1}Z_G(t)\ge1/\log L,\qquad
  (\mu_t\otimes\mu_t)(\bad_{G,t})\le\emm^{-L^5}
                \quad(t\in I_n).
\end{equation}
This follows from Lemmas~\ref{lem:sparse}, \ref{lem:normal}
and~\ref{lem:pruned}, since the grid has at most $\exp(2L^2)$
points.

Fix such a graph $G$ and $t\in I_n$. The identities
in Section~\ref{sec:trees} require only $t<1$. For good pairs
the estimates in Sections~\ref{sec:local}--\ref{sec:joint} use
only~\eqref{eq:good} and bounds uniform in $t$. On arbitrary
pairs we use $\matK_t\ge J_n^{-1}$ entrywise in place of
$\matK_t\ge n^{-2}$ in~\eqref{eq:raw}.

Choose arbitrary $f_v:[q]\to[-1,1]$,
$v\in V$, and set
\[
 \zeta_v(a)=f_v(a_1)-f_v(a_2)\quad(a\in\pairs),\qquad
 \Sigma(r,v)=\pairmu[\zeta_r(z_r)\zeta_v(z_v)]
       =2\Cov_{\mu_t}(f_r(\rsigma_r),f_v(\rsigma_v)).
\]
In the last expression $\rsigma\sim\mu_t$ and
$\pairmu=\mu_t\otimes\mu_t$. We will show that $\|\Sigma\|=O(1)$
uniformly in these choices.

Use the construction of Section~\ref{sec:trees} starting at $r$
with input $\zeta_r(z_r)$. There is no distinguished edge.
In all sums in this appendix count each rooted trail just once,
omitting the choice of $e_*$ in $\treeset$.
In~\eqref{eq:odd-mass} use the ordinary pair interaction on every
edge and multiply the mass by $\zeta_r(z_r)$. Since this factor
changes sign when we exchange the coordinates at $r$,
\eqref{eq:parity} is unchanged. Thus the pairing rule, the
definition of $j_w(e)$ in~\eqref{eq:inout} and the conditional
mean identity~\eqref{eq:one-zero} all apply. In~\eqref{eq:density}
the only additional factor inside the expectation over
$\sroot\sim\pairmarg^{\otimes T_w}$ is $\zeta_r(\sroot_r)$.
In particular the ordinary moves are unchanged.

For any trail $w$ from $r$ to $u$ and $e\ni u$,
\begin{equation}\label{eq:sender-zero}
                 \pairmu[j_w(e)\zeta_u(z_u)]=0.
\end{equation}
Indeed, by~\eqref{eq:replace} and~\eqref{eq:inout}, for any
function $g$ of the spins on $T=T_w$,
\[
      \pairmu[j_w(e)g(z_T)]=\widehat\pi_T[g]\sum_z m_{we}(z)=0.
\]
To see the last equality, exchange the coordinates at every
vertex. All edge factors in~\eqref{eq:odd-mass} are unchanged
and $\zeta_r$ changes sign. Thus $m_{we}$ has total mass zero.
In particular $\pairmu[j_w(e)]=0$. For $v\ne u$ we can test
\eqref{eq:one-zero} against $\zeta_v(z_v)$ since this function
does not depend on $z_u$.

Write $B_m[K]$ for~\eqref{eq:direct-matrix} using the new input,
with $K_w(ux)$ as coefficient in place of $\flowcoef{w}{ux}$.
In particular $B_m[j]$ uses the contributions from the new input
before averaging. Define
\[
 \begin{split}
 D_m(r,v)&=\sum_{u\sim v}\pairmu[B_m[j](r,uv)\zeta_v(z_v)],\\
 R_m(r,v)&=\sum_{ux\in\vec E}\pairmu[B_m[j](r,ux)\zeta_v(z_v)].
 \end{split}
\]
Thus $D_m$ counts just the contributions sent to the tested
vertex and $R_m$ counts all contributions.

\begin{lemma}\label{lem:cov-identity}
For the matrices above,
\[
       \Sigma=\operatorname{diag}\big(\pairmu[\zeta_v(z_v)^2]\big)_{v\in V}
              +\frac1d\sum_{m=0}^{M-1} D_m+R_M .
\]
\end{lemma}
\begin{proof}
At the root, \eqref{eq:one-zero} gives $R_0(r,v)=\Sigma(r,v)$ for
$v\ne r$, while~\eqref{eq:sender-zero} gives $R_0(r,r)=0$.
Now add one trial. An idle trial leaves all contributions
unchanged. On a success each departure becomes the input of
the extended trail. When the new endpoint differs from $v$,
its tested output sum equals its tested input by~\eqref{eq:one-zero}.
At $v$ the tested output is zero by~\eqref{eq:sender-zero}.
The total tested input there is $D_m(r,v)$. Hence
\[
                R_{m+1}=\frac Dd R_m+\frac1d(R_m-D_m).
\]
Sum over $m$.
\end{proof}

\subsection{Averaging after inserting the test}

For a trail $w$ from $r$ to $u$, let $T=T_w$ and recall the
averaging set $U_T$ of Definition~\ref{def:avg}. In $D_m$ the
test vertex is the head $x$ of the proposed departure $ux$.
We include the test in the conditional average by setting
\[
 J_w^{\rm end}(ux)=\pairavg{U_T}[j_w(ux)\zeta_x(z_x)] .
\]
For $R_M$ the test vertex $v$ is fixed and may be far from the
trail. Change the weight at this vertex by setting
\[
 h_v(a)=1+\zeta_v(a)/n,\qquad
 \nu^{[v]}(z)=h_v(z_v)\pairmu(z),\qquad
 J_w^{[v]}(ux)=(\nu^{[v]})^{U_T,\missingarg}[j_w(ux)],
\]
where the last average conditions on the pair spins off $U_T$
under $\nu^{[v]}$. Since $|\zeta_v|\le2$ and
$\pairmu[\zeta_v(z_v)]=0$, $\nu^{[v]}$ is a probability distribution.
We use $\nu^{[v]}$ only for averaging. The functions $j_w(ux)$ and
the identities in Lemma~\ref{lem:cov-identity} still refer to $\pairmu$.
Since $\pairmu[j_w(ux)]=0$,
\begin{equation}\label{eq:cov-tilt}
  \pairmu[j_w(ux)\zeta_v(z_v)]
    = n\,\nu^{[v]}[j_w(ux)]
    = n\,\nu^{[v]}[J_w^{[v]}(ux)] .
\end{equation}
The factor $1/n$ keeps the change in a local average small.
We can afford the factor $n$ in~\eqref{eq:cov-tilt} when
bounding the last term, since it decays exponentially in $M$.

\begin{lemma}\label{lem:cov-matrices}
There are constants $C_0<\infty$ and $0<\rho<1$ such that for
every good pair $z$, uniformly in $v\in V$, the choice of functions
$f_u:[q]\to[-1,1]$ for $u\in V$ and $0\le m\le M$,
\[
       \|B_m[J^{\rm end}]\|+\|B_m[J^{[v]}]\|
                         \le C_0\rho^m .
\]
\end{lemma}
\begin{proof}
For $h=0$ the bound in Section~\ref{sec:combine} still holds,
since $|\zeta_v|\le2$ and $h_v$ is bounded above and away from
zero. For $h\ge1$ we verify that the factorisation of
Lemma~\ref{lem:local-dependence} still holds, with the same
groups $C\in\mathcal Q(\mathsf L(w))$ and the same estimates on the factors.
In both calculations $\zeta_r(\sroot_r)$ in~\eqref{eq:density}
goes into the function $\Psi_C$ of the group containing the root.
It costs at most two and there is no distinguished edge.

\paragraph{Testing at the proposed departure.}
For $J^{\rm end}$ we may assume $e=ux$ is unused. If $e$ is
a regular exit, replace the numerator in~\eqref{eq:single-tree} by
$\sum_a p_e(a) f_e(\sroot_u,a)\zeta_x(a)$. Its absolute value
is bounded and the denominator is unchanged. For a chord or
exceptional exit, $x\in W_T$ and we insert $\zeta_x(z_x)$
in the average over $W_T$. The cancellation of reciprocal
interactions in Section~\ref{sec:ratio} still applies. In either
case $ux$ is untraversed, so by the proof of
Lemma~\ref{lem:local-dependence} it belongs to the group
containing the terminal visit. The terminal record and the fixed
half-edge label determine $x$ and hence $f_x$. Thus every
ordinary move is unchanged.

\paragraph{Testing at a fixed vertex.}
For $J^{[v]}$ the factor $h_v$ cancels if $v\notin U_T$.
If $v\in W_T$, multiply the vertex weight at $v$ in the
conditional distribution on $W_T$ by $h_v(z_v)$. If
$v\in U_T\setminus W_T$, it lies in the interior of a unique tree attached to
$\mathcal Z_T$. Denote its attaching edge by $e=xy$, with root
$y$ outside $\mathcal Z_T$. As in Section~\ref{sec:one-tree}, let
$T_e$ be the attached tree and $F$ its frontier. For the fixed pair
$z$ define $\pi_e=\widehat\pi_{T_e}(\,\cdot\mid\rv z_F=z_F)$.
Its marginal at $y$ is $p_e$. Set
\[
 H_e(a)=\pi_e[h_v(\rv z_v)\mid\rv z_y=a],\qquad
 p_e^{[v]}(a)=\frac{p_e(a)H_e(a)}{\sum_b p_e(b)H_e(b)}.
\]
For all other attached trees use $p_e^{[v]}=p_e$.
In~\eqref{eq:single-tree} replace $p_e$ by $p_e^{[v]}$ in
both $\ell_e$ and $Y_e$. Indeed the conditional weight at
$y$ given $z_x$ is proportional to
$p_e(a)H_e(a)\pairK(z_x,a)$. The omitted normalising factor
$\sum_b p_e(b)H_e(b)$ is independent of $z_x$ and cancels
also in the subsequent average over $W_T$. A tree attached
outside $T\cup W_T$ has fixed attachment spin and contributes
no factor to the final ratio.

Since $1-2/n\le H_e(a)\le1+2/n$, the modified posterior equals
$p_e(a)(1+O(1/n))$ entrywise. The likelihood $\ell_e$ changes
by a relative $O(1/n)$ by nonnegativity. At regular exits
$\ell_e$ is bounded away from zero by~\eqref{eq:good}, so the
change in $Y_e$ is $O(1/n)$ in absolute value even for a signed
numerator. The lower bound on the conditional normalising
constant in Section~\ref{sec:ratio} still holds up to a constant
factor, since at most one vertex weight or one attaching
likelihood is changed.

For every turn $u,x,y$ define $F^{[v]}_{uxy}$ by~\eqref{eq:turn}
applying the tilt separately to each forward tree of depth $R$
whose interior contains $v$, leaving the other posteriors unchanged,
with value one if a required tree is absent. This uses only the
turn, $G,z$ and the fixed $v$. On any actual ordinary move these
are precisely the regular exit trees and the prescription agrees
with the conditional average. On other turns it simply defines
the entries of a matrix. In~\eqref{eq:cut-groups} the tilt affects
only the conditional average in the part $C$ with $v\in U_C$,
if any. This is determined from the data of $C$ alone.

Uniformly over all turns,
\[
       F^{[v]}_{uxy}(a)=1+O(\emm^{-\delta R}+1/n).
\]
The matrix $U$ of~\eqref{eq:U-odd} is unchanged. Thus the
perturbation argument in Lemma~\ref{lem:ordinary-power} gives
the same power bound for the modified ordinary matrix. In
both cases the functions $\Psi_C$ depend on the same data
and are bounded by $C_0^K$ after increasing $C_0$. The single-turn
norm is still at most $\theta'/d$ with $\theta<\theta'<1/\sqrt D$,
so Lemma~\ref{lem:short-trail} applies as well. The inclusion--exclusion formula
in~\eqref{eq:group-expansion} and the calculation in
Section~\ref{sec:combine} now apply with no further specified
times. This proves the lemma.
\end{proof}

\subsection{Completing the covariance bound}\label{app:cov-complete}

We are now ready to prove Theorem~\ref{th:spin-covariance}.
Recall that $D_m$ counts departures to the tested vertex,
whereas $R_m$ counts all departures.
\again{Theorem}{th:spin-covariance}{\covarianceStatement}
\begin{proof}
The estimates of Lemma~\ref{lem:cov-matrices} hold also in mean
under $\pairmu$ or $\nu^{[v]}$, increasing $C_0$ if needed.
Indeed each matrix norm is at most the sum of the absolute
values of its entries. The counting argument of~\eqref{eq:raw}
with $\matK_t\ge J_n^{-1}$ gives the bound $\exp(O(ML^2))$
on all pairs, since neither conditional average increases
the supremum of its integrand. By~\eqref{eq:cov-grid} and
$\nu^{[v]}\le2\pairmu$, the contribution of bad pairs is at most
$2\exp(O(ML^2)-L^5)=o(\rho^M)$.

Let $P(ux,v)=\one_{\{x=v\}}$, so $P^{\mathsf T}P=d\Id$.
Writing $\one_{\vec E}$ for the all-ones vector on directed edges,
conditional averaging and~\eqref{eq:cov-tilt} give
\[
 D_m=\pairmu[B_m[J^{\rm end}]]P,\qquad
 R_M(\cdot,v)=n\,\nu^{[v]}[B_M[J^{[v]}]]\one_{\vec E}.
\]
Thus $\|D_m\|\le C\rho^m$. Each column of $R_M$ has Euclidean
norm at most $Cn\sqrt{nd}\rho^M$, so
\[
 \|R_M\|\le\Big(\sum_v\|R_M(\cdot,v)\|_2^2\Big)^{1/2}
           \le Cn^2\rho^M=n^{-\omega(1)}
\]
since $M/\log n\to\infty$. The diagonal term of
Lemma~\ref{lem:cov-identity} has norm at most four. Summing
the geometric series gives $\|\Sigma\|=O(1)$ uniformly in the
functions $f_v$.

\paragraph{Separation of the supports.}
In $D_m(r,v)$, the trail has at most $m$ moves and the proposed
departure is an edge to $v$. Thus $D_m(r,v)=0$ if
$\operatorname{dist}_G(r,v)>m+1$. For disjoint $A,B$ at
distance $\ell$ the diagonal term in Lemma~\ref{lem:cov-identity}
vanishes on $A\times B$. Summing the geometric series from
$m=\ell-1$ yields
\[
                  \|\Sigma[A,B]\|\le C\rho^\ell+n^{-\omega(1)} .
\]
To pass to the indicators take any real coefficients
$b=(b_{v,i})_{v\in V,i\in[q]}$. Set $s_v=(\sum_i b_{v,i}^2)^{1/2}$
and $f_v(i)=b_{v,i}/s_v$ if $s_v>0$, zero otherwise. Then
\[
 b^{\mathsf T}\mathcal C_t b
 =\Var_{\mu_t}\!\left(\sum_v b_{v,\rsigma_v}\right)
 =\tfrac12s^{\mathsf T}\Sigma s\le C\|b\|_2^2 .
\]
Since $\mathcal C_t$ is positive semidefinite this bounds its
operator norm, which suffices when $A\cap B\ne\varnothing$.
For disjoint $A,B$ we may choose $b_A$ and $b_B$ independently
and take $b$ to be zero elsewhere. The same choice of $f_v$
then gives
\[
 |b_A^{\mathsf T}\mathcal C_t[A,B]b_B|
 =\tfrac12|s_A^{\mathsf T}\Sigma[A,B]s_B|
 \le (C\rho^\ell+n^{-\omega(1)})\|b_A\|_2\|b_B\|_2 .
\]
Taking the supremum over unit vectors proves the grid estimate.

\paragraph{Passing from the grid to the whole interval.}
Write $m=dn/2$. For a configuration $\sigma$ and $0\le k\le m$ set
\[
 a_k(\sigma)=\binom{m}{k}^{-1}\prod_{v\in V}\spinmarg(\sigma_v)
       \sum_{\substack{F\subseteq E\\|F|=k}}
             \prod_{uv\in F}\matK_{\sigma_u,\sigma_v}\ge0 .
\]
By expanding the edge factors in~\eqref{eq:interp-weights},
\[
  w_{G,t}(\sigma)=\sum_{k=0}^m\binom{m}{k} t^k(1-t)^{m-k}a_k(\sigma),
  \qquad
  \sum_{k,\sigma}a_k(\sigma)=(m+1)\int_0^1 Z_G(t)\,dt ,
\]
where the last identity uses
$\int_0^1\binom{m}{k} t^k(1-t)^{m-k}\,dt=1/(m+1)$.
For $\rG\sim\cG_{n,d}$, the right-hand side with $G=\rG$ has
expectation $O(n)$ by Lemma~\ref{lem:part-moments} and the positive
limiting probability of simplicity. Thus, with high probability,
$\sum_{k,\sigma}a_k(\sigma)\le n^2$. Condition on $\rG=G$ with
$G\in\graphset$ satisfying this bound and~\eqref{eq:cov-grid}.

Sample $\rv U=(\rv U_1,\ldots,\rv U_m)$ uniformly from $[0,1]^m$.
For $r\in\{s,t\}$ set
$\rv N_r=\sum_{i=1}^m\one_{\{\rv U_i\le r\}}\sim\mathrm{Bin}(m,r)$.
This coupling gives $\Prb_{\rv U}(\rv N_s\ne\rv N_t)\le m|s-t|$.
Since $w_{G,t}(\sigma)=\E_{\rv U}[a_{\rv N_t}(\sigma)]$ and all
$a_k(\sigma)$ are nonnegative,
\[
 \sum_\sigma|w_{G,t}(\sigma)-w_{G,s}(\sigma)|
 \le\Prb_{\rv U}(\rv N_s\ne\rv N_t)\sum_\sigma\max_k a_k(\sigma)
 \le mn^2|s-t|.
\]
For each $t\in[0,1]$ choose $s\in I_n$ with
$|s-t|\le1/J_n$. By~\eqref{eq:cov-grid} and the triangle inequality,
\[
 \|\mu_t-\mu_s\|_{\TV}
 \le \frac{\sum_\sigma|w_{G,t}(\sigma)-w_{G,s}(\sigma)|}{Z_G(t)}
 \le mn^2(\log L)/J_n=n^{-\omega(1)} .
\]

Each covariance entry therefore changes by at most $n^{-\omega(1)}$
and the operator norm changes by at most $nq$ times this amount.
Finally, the diameter of $G$ is $O(\log n)$ since the normalised
adjacency matrix on the complement of constants has norm bounded
strictly below one. Indeed a power of order $\log n$ has every
entry within $1/(2n)$ of $1/n$. Thus $\rho^\ell$ absorbs the
additive error uniformly in $A,B$.
\end{proof}
\end{document}